\documentclass[aps,pra,twocolumn,nofootinbib,superscriptaddress,shortbibliography]{revtex4-2}

\usepackage{graphicx}
\usepackage{amsmath,amssymb,amsfonts}
\usepackage{braket}
\usepackage{booktabs}
\usepackage{multirow}
\usepackage{xcolor}
\usepackage{bm}
\usepackage{hyperref}
\usepackage{tikz}
\usetikzlibrary{arrows.meta,positioning,fit,backgrounds}
\usepackage{subcaption}
\usepackage{placeins}

\graphicspath{{figures/}}

\newcommand{\Tr}{\operatorname{Tr}}

\begin{document}

\title{Spectral Recovery Learning for Measurement-Free Quantum Error Correction}

\author{Chia-Tso Lai}
\email{chia-tso.lai@ipa.fraunhofer.de}
\affiliation{Fraunhofer Institute for Manufacturing Engineering and Automation IPA, Stuttgart, Germany}

\author{Andreas Sturm}
\affiliation{Fraunhofer Institute for Industrial Engineering IAO, Stuttgart, Germany}

\author{Jan Schnabel}
\affiliation{Fraunhofer Institute for Manufacturing Engineering and Automation IPA, Stuttgart, Germany}

\date{\today}

\begin{abstract}
We introduce Spectral Recovery Learning (SRL), a framework for measurement-free quantum error correction (QEC) using quantum autoencoders (QAEs). Instead of viewing QEC as a state-recovery problem, SRL reframes it in the Pauli transfer matrix (PTM) representation, where noise attenuates and redistributes information across Pauli modes; recovery then becomes spectral reconstruction -- filtering and mixing noisy modes to restore the noise-free spectrum. This perspective motivates a parameterized-quantum-circuit (PQC)-based QAE architecture for efficient Pauli-mode mixing, together with a spectral loss function that directly targets code-space restoration and logical-information preservation rather than global fidelity. The resulting loss is predominantly local, dominated by stabilizer observables, and requires only three fixed measurement settings for CSS codes, yielding a markedly
more favorable optimization landscape than global fidelity objectives. Across repetition, perfect, Steane, and LNCY codes, SRL matches or exceeds conventional QEC under diverse noise models, including correlated dephasing, amplitude damping, and combined noise processes, and generalizes across error rates without retraining. We further derive a closed-form break-even error rate quantifying SRL's advantage under realistic gate noise, and validate the approach on an IBM Heron r3 device, where the offline-trained recovery outperforms a syndrome-based QEC implementation for the longer storage times sampled.
\end{abstract}

\maketitle

\section{Introduction}

Quantum error correction (QEC) is a central ingredient for protecting quantum information against noise and enabling scalable quantum computation~\cite{Gottesman2009,Terhal2015}. Conventional QEC protocols typically alternate between syndrome extraction, measurement, classical decoding, and conditional recovery operations~\cite{Terhal2015,Acharya2025,Gottesman1997}. While this measurement-based paradigm provides a powerful and well-established route toward fault-tolerant quantum computation, the measurement and classical-processing stages introduce additional hardware and control requirements: repeated mid-circuit measurements must be performed with high fidelity and without disturbing unmeasured qubits, and the resulting syndrome data must be processed and fed back with sufficiently low latency. In trapped-ion and neutral-atom processors, fluorescence-based readout can be slow relative to coherent gates and may require additional cooling or reset operations, increasing idle-time decoherence and recovery overhead~\cite{Moses2023,Graham2023}. Recent experiments have further highlighted the error channels associated with mid-circuit measurements and the latency constraints imposed by real-time decoding and classical feed-forward~\cite{Hothem2025,Acharya2025,Harper2026}. These considerations motivate complementary approaches in which error recovery is performed coherently, without explicit syndrome measurements or classical feed-forward.

A broad class of quantum machine learning (QML) methods uses parameterized quantum circuits (PQCs) as trainable models, with architectures and task-level objectives that need not derive from a physically meaningful representation of the underlying quantum information~\cite{Benedetti2019,Cerezo2021VQA}. Physically informed variational algorithms such as the variational
quantum eigensolver (VQE)~\cite{Peruzzo2014} and the quantum approximate optimization
algorithm (QAOA)~\cite{Farhi2014} illustrate a complementary principle: their objectives
and ans\"atze can be guided by the structure of the problem or by
physical insight~\cite{Cerezo2021VQA}. Examples include
unitary coupled-cluster ans\"atze based on electronic excitations in
VQE~\cite{Romero2019UCC} and the alternating structure of QAOA inspired
by discretized adiabatic evolution~\cite{Farhi2014}. This suggests
extending the same physically informed principle to QML tasks that operate
directly on quantum information, using a physically meaningful
representation to guide both model design and optimization. 

An intriguing candidate for such a representation is the spectral one. Recent work has proposed spectral methods as a principled direction for QML, arguing that quantum computers may be particularly well suited to learning and manipulating spectral structure~\cite{Belis2026}. This raises a broader question: can a spectral representation of quantum information be used not only to design QML models, but also to reframe and address quantum-information processing tasks themselves? We explore this question in the context of QEC. Rather than treating recovery solely as the optimization of state fidelity, our approach is motivated by the spectral structure of the logical quantum state. Specifically, by characterizing how noise modifies the Pauli spectrum of the encoded state, we formulate recovery as restoring its physically relevant spectral components, and use this perspective to guide both the design of the variational recovery channel and its training objective.

%\begin{figure*}[t]
%    \centering
%    \includegraphics[width=0.9\linewidth]{figures/QAE_Schematic.pdf}
%    \caption{Schematic of Spectral Recovery Learning (SRL): a
%    PQC-based quantum autoencoder realizes the learnable spectral
%    reconstruction channel. The encoder applies the parameterized
%    unitary $V(\boldsymbol{\theta})$ to the noisy code state and an
%    initialized ancilla, coherently recovering and compressing the
%    logical information into the ancilla before the code register is
%    traced out. The decoder applies $V^\dagger(\boldsymbol{\theta})$ to
%    the ancilla and a freshly initialized code register, mapping the
%    recovered logical state back into the code space before the
%    ancilla is traced out.}
    %\label{fig:qae_structure}
%\end{figure*}

\begin{figure*}[t]
    \centering

    \begin{subfigure}{\textwidth}
        \centering
        \includegraphics[width=0.9\linewidth]{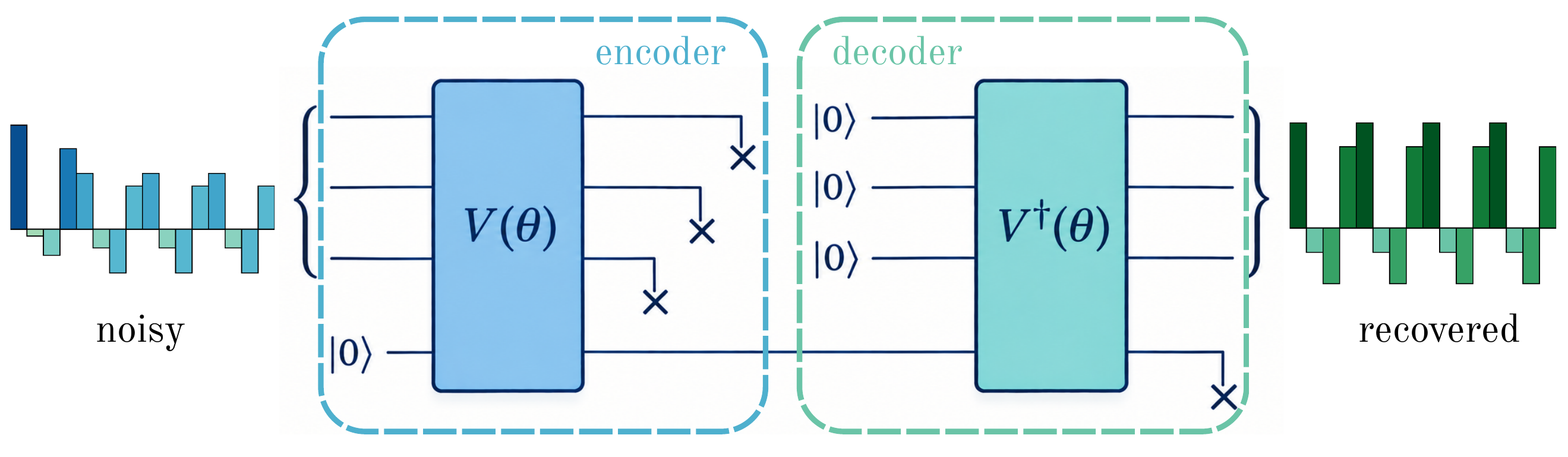}
        \caption{}
        \label{fig:qae_schematic_panel}
    \end{subfigure}

    \vspace{0.5em}

    \begin{subfigure}{0.85\textwidth}
        \centering
        \resizebox{\linewidth}{!}{%
            \begin{tikzpicture}[
    x=1cm,
    y=1cm
]

% ============================================================
% Qubit positions
% ============================================================

\def\yA{3}
\def\yB{2}
\def\yC{1}
\def\yD{0}

% ============================================================
% Horizontal geometry
% ============================================================

% Qubit labels
\def\xlabel{0.05}

% Left rotation layer
\def\xRY{0.85}
\def\xRZ{1.60}

% Entangling-layer columns (adjusted for symmetry)
\def\xone{2.60}
\def\xtwo{3.40}
\def\xthree{4.20}
\def\xfour{5.00}
\def\xfive{5.80}
\def\xx{6.60}
\def\xseven{7.40}
\def\xeight{8.20}
\def\xnine{9.00}
\def\xten{9.80}
\def\xeleven{10.60}
\def\xtwelve{11.40}

% Right rotation layer (adjusted for symmetry)
\def\xRYfinal{12.40}
\def\xRZfinal{13.15}

% ============================================================
% Qubit labels
% ============================================================

\node[anchor=east] at (\xlabel,\yA) {$c_1$};
\node[anchor=east] at (\xlabel,\yB) {$c_2$};
\node[anchor=east] at (\xlabel,\yC) {$c_3$};
\node[anchor=east] at (\xlabel,\yD) {$a_1$};

% ============================================================
% COMPLETE HORIZONTAL WIRES
%
% Equal overhang before the first gate and after the last gate.
% ============================================================

\draw[line width=0.8pt]
    (0.35,\yA) -- (13.65,\yA);

\draw[line width=0.8pt]
    (0.35,\yB) -- (13.65,\yB);

\draw[line width=0.8pt]
    (0.35,\yC) -- (13.65,\yC);

\draw[line width=0.8pt]
    (0.35,\yD) -- (13.65,\yD);

% ============================================================
% LEFT SINGLE-QUBIT ROTATION LAYER
% ============================================================

% c1
\node[
    draw,
    fill=white,
    minimum width=0.55cm,
    minimum height=0.48cm,
    inner sep=1pt
] at (\xRY,\yA) {$R_y$};

\node[
    draw,
    fill=white,
    minimum width=0.55cm,
    minimum height=0.48cm,
    inner sep=1pt
] at (\xRZ,\yA) {$R_z$};

% c2
\node[
    draw,
    fill=white,
    minimum width=0.55cm,
    minimum height=0.48cm,
    inner sep=1pt
] at (\xRY,\yB) {$R_y$};

\node[
    draw,
    fill=white,
    minimum width=0.55cm,
    minimum height=0.48cm,
    inner sep=1pt
] at (\xRZ,\yB) {$R_z$};

% c3
\node[
    draw,
    fill=white,
    minimum width=0.55cm,
    minimum height=0.48cm,
    inner sep=1pt
] at (\xRY,\yC) {$R_y$};

\node[
    draw,
    fill=white,
    minimum width=0.55cm,
    minimum height=0.48cm,
    inner sep=1pt
] at (\xRZ,\yC) {$R_z$};

% a1
\node[
    draw,
    fill=white,
    minimum width=0.55cm,
    minimum height=0.48cm,
    inner sep=1pt
] at (\xRY,\yD) {$R_y$};

\node[
    draw,
    fill=white,
    minimum width=0.55cm,
    minimum height=0.48cm,
    inner sep=1pt
] at (\xRZ,\yD) {$R_z$};

% ============================================================
% ALL-TO-ALL ENTANGLING LAYER
% ============================================================

% c1 -> c2
\fill (\xone,\yA) circle (0.055);

\node[
    draw,
    fill=white,
    minimum width=0.72cm,
    minimum height=0.50cm,
    inner sep=1pt
] (g1) at (\xone,\yB) {$R_{xyz}$};

\draw[line width=0.8pt]
    (\xone,\yA) -- (g1.north);

% c1 -> c3
\fill (\xtwo,\yA) circle (0.055);

\node[
    draw,
    fill=white,
    minimum width=0.72cm,
    minimum height=0.50cm,
    inner sep=1pt
] (g2) at (\xtwo,\yC) {$R_{xyz}$};

\draw[line width=0.8pt]
    (\xtwo,\yA) -- (g2.north);

% c1 -> a1
\fill (\xthree,\yA) circle (0.055);

\node[
    draw,
    fill=white,
    minimum width=0.72cm,
    minimum height=0.50cm,
    inner sep=1pt
] (g3) at (\xthree,\yD) {$R_{xyz}$};

\draw[line width=0.8pt]
    (\xthree,\yA) -- (g3.north);

% c2 -> c1
\fill (\xfour,\yB) circle (0.055);

\node[
    draw,
    fill=white,
    minimum width=0.72cm,
    minimum height=0.50cm,
    inner sep=1pt
] (g4) at (\xfour,\yA) {$R_{xyz}$};

\draw[line width=0.8pt]
    (\xfour,\yB) -- (g4.south);

% c2 -> c3
\fill (\xfive,\yB) circle (0.055);

\node[
    draw,
    fill=white,
    minimum width=0.72cm,
    minimum height=0.50cm,
    inner sep=1pt
] (g5) at (\xfive,\yC) {$R_{xyz}$};

\draw[line width=0.8pt]
    (\xfive,\yB) -- (g5.north);

% c2 -> a1
\fill (\xx,\yB) circle (0.055);

\node[
    draw,
    fill=white,
    minimum width=0.72cm,
    minimum height=0.50cm,
    inner sep=1pt
] (g6) at (\xx,\yD) {$R_{xyz}$};

\draw[line width=0.8pt]
    (\xx,\yB) -- (g6.north);

% c3 -> c1
\fill (\xseven,\yC) circle (0.055);

\node[
    draw,
    fill=white,
    minimum width=0.72cm,
    minimum height=0.50cm,
    inner sep=1pt
] (g7) at (\xseven,\yA) {$R_{xyz}$};

\draw[line width=0.8pt]
    (\xseven,\yC) -- (g7.south);

% c3 -> c2
\fill (\xeight,\yC) circle (0.055);

\node[
    draw,
    fill=white,
    minimum width=0.72cm,
    minimum height=0.50cm,
    inner sep=1pt
] (g8) at (\xeight,\yB) {$R_{xyz}$};

\draw[line width=0.8pt]
    (\xeight,\yC) -- (g8.south);

% c3 -> a1
\fill (\xnine,\yC) circle (0.055);

\node[
    draw,
    fill=white,
    minimum width=0.72cm,
    minimum height=0.50cm,
    inner sep=1pt
] (g9) at (\xnine,\yD) {$R_{xyz}$};

\draw[line width=0.8pt]
    (\xnine,\yC) -- (g9.north);

% a1 -> c1
\fill (\xten,\yD) circle (0.055);

\node[
    draw,
    fill=white,
    minimum width=0.72cm,
    minimum height=0.50cm,
    inner sep=1pt
] (g10) at (\xten,\yA) {$R_{xyz}$};

\draw[line width=0.8pt]
    (\xten,\yD) -- (g10.south);

% a1 -> c2
\fill (\xeleven,\yD) circle (0.055);

\node[
    draw,
    fill=white,
    minimum width=0.72cm,
    minimum height=0.50cm,
    inner sep=1pt
] (g11) at (\xeleven,\yB) {$R_{xyz}$};

\draw[line width=0.8pt]
    (\xeleven,\yD) -- (g11.south);

% a1 -> c3
\fill (\xtwelve,\yD) circle (0.055);

\node[
    draw,
    fill=white,
    minimum width=0.72cm,
    minimum height=0.50cm,
    inner sep=1pt
] (g12) at (\xtwelve,\yC) {$R_{xyz}$};

\draw[line width=0.8pt]
    (\xtwelve,\yD) -- (g12.south);

% ============================================================
% RIGHT SINGLE-QUBIT ROTATION LAYER
% ============================================================

% c1
\node[
    draw,
    fill=white,
    minimum width=0.55cm,
    minimum height=0.48cm,
    inner sep=1pt
] at (\xRYfinal,\yA) {$R_y$};

\node[
    draw,
    fill=white,
    minimum width=0.55cm,
    minimum height=0.48cm,
    inner sep=1pt
] at (\xRZfinal,\yA) {$R_z$};

% c2
\node[
    draw,
    fill=white,
    minimum width=0.55cm,
    minimum height=0.48cm,
    inner sep=1pt
] at (\xRYfinal,\yB) {$R_y$};

\node[
    draw,
    fill=white,
    minimum width=0.55cm,
    minimum height=0.48cm,
    inner sep=1pt
] at (\xRZfinal,\yB) {$R_z$};

% c3
\node[
    draw,
    fill=white,
    minimum width=0.55cm,
    minimum height=0.48cm,
    inner sep=1pt
] at (\xRYfinal,\yC) {$R_y$};

\node[
    draw,
    fill=white,
    minimum width=0.55cm,
    minimum height=0.48cm,
    inner sep=1pt
] at (\xRZfinal,\yC) {$R_z$};

% a1
\node[
    draw,
    fill=white,
    minimum width=0.55cm,
    minimum height=0.48cm,
    inner sep=1pt
] at (\xRYfinal,\yD) {$R_y$};

\node[
    draw,
    fill=white,
    minimum width=0.55cm,
    minimum height=0.48cm,
    inner sep=1pt
] at (\xRZfinal,\yD) {$R_z$};

% ============================================================
% ALL-TO-ALL BOX
% ============================================================

\draw[
    rounded corners=4pt,
    line width=0.9pt
]
(2.00,-0.55) rectangle (12.00,3.55);

\node[
    fill=white,
    inner sep=3pt
] at (7.00,3.55)
{\small all-to-all entangling layer};

\end{tikzpicture}%
        }
        \caption{}
        \label{fig:qae_encoder_unitary}
    \end{subfigure}

    \caption{
    Spectral Recovery Learning (SRL): a
    PQC-based quantum autoencoder (QAE) realizes the learnable spectral
    reconstruction channel.  (a) The encoder applies the parameterized unitary
    $V(\boldsymbol{\theta})$ to the noisy code state and an initialized
    ancilla, coherently recovering and compressing the logical information into the
    ancilla before the code register is traced out. The decoder applies
    $V^\dagger(\boldsymbol{\theta})$ to the ancilla and a freshly
    initialized code register, mapping the logical state back to the
    code register before the ancilla is traced out.
    (b) One layer of the parameterized encoder unitary
$V(\boldsymbol{\theta})$ used within the QAE architecture. The layer
consists of a single-qubit $R_y$--$R_z$ rotation layer, an all-to-all
entangling layer containing parameterized controlled $R_x$, $R_y$, and
$R_z$ operations for every ordered pair of qubits, and a final
$R_y$--$R_z$ rotation layer.
    }
    \label{fig:qae_structure}
\end{figure*}
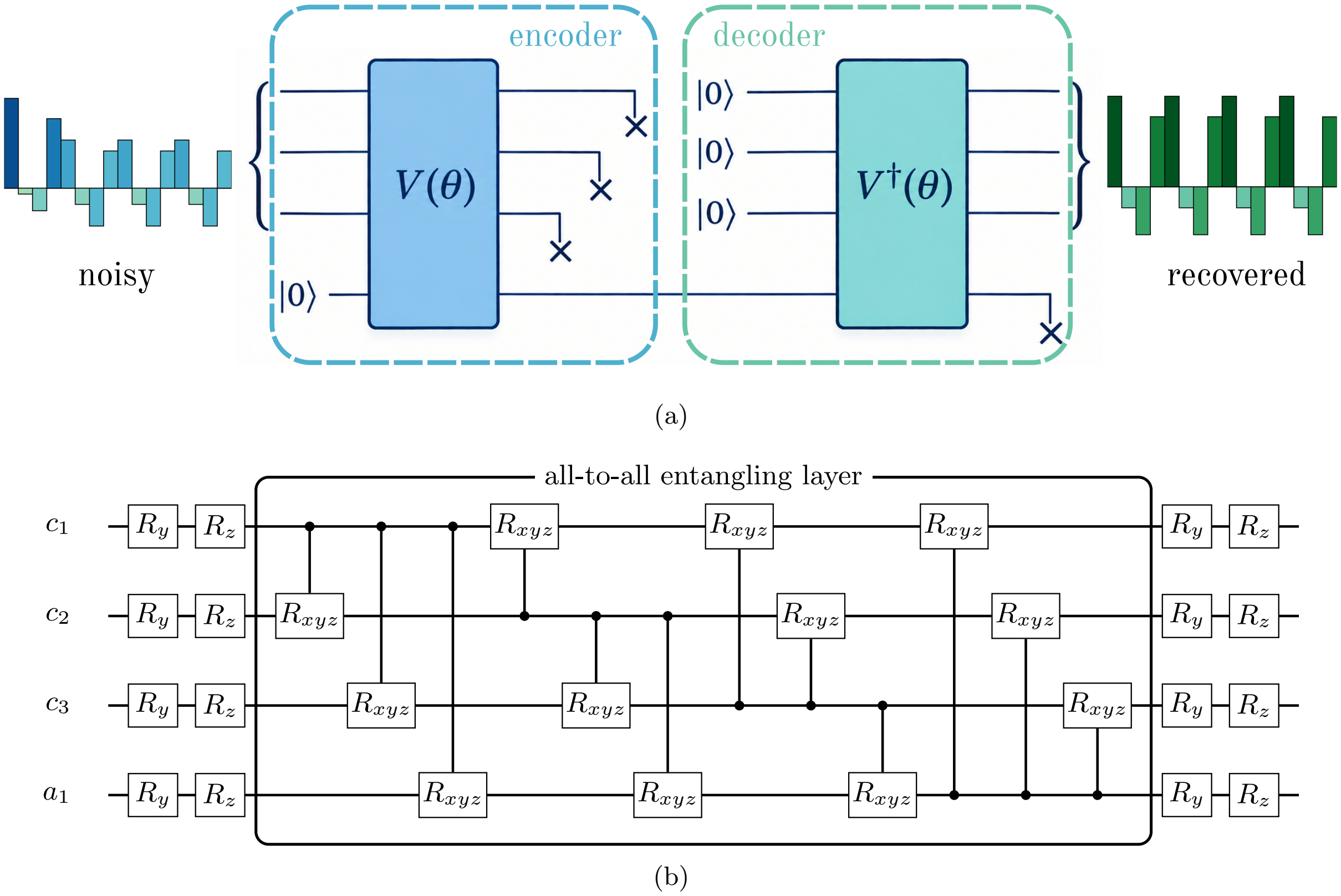

A natural framework for describing how quantum channels transform the Pauli spectrum is the Pauli transfer matrix (PTM)~\cite{Wood2015,Hantzko2024}, in which a channel acts linearly on the vector of Pauli coefficients, directly revealing how it attenuates, preserves, and mixes different Pauli modes. PTMs are therefore widely used to analyze and characterize noise, quantum processes, and open-system dynamics, and have recently been investigated as objects of learning: In Ref.~\cite{Caro2024}, the author showed that quantum-enhanced experiments can efficiently learn the PTM of an unknown quantum process, and used the same representation for quantum Hamiltonian-learning tasks. This representation is particularly natural for QEC because noise generally acts nonuniformly across operator space -- different Pauli components are attenuated by different amounts and, for non-Pauli noise, can also be redistributed. Recovery can therefore be viewed as reconstructing the noise-free spectral structure from these distorted Pauli components, motivating a QEC objective that directly targets the spectral components associated with code-space membership and logical information, rather than optimizing global state fidelity directly. We develop this idea through \emph{Spectral Recovery Learning} (SRL), in which a variational quantum channel is trained as a spectral reconstruction map, as illustrated in Fig.~\ref{fig:qae_structure}.

SRL sits within broader efforts to reduce reliance on repeated syndrome measurements and real-time classical feed-forward in QEC. Measurement-free schemes embed recovery in coherent circuit dynamics, while autonomous QEC stabilizes encoded information through mechanisms such as coherent feedback, engineered dissipation, or hardware-level stabilization, explored theoretically and experimentally across several physical settings~\cite{Kerckhoff2010,Kapit2016,Reiter2017,Wang2022}. Recent work in bosonic systems has further demonstrated the potential of autonomous protection without a conventional measurement--decoding cycle~\cite{Gertler2021,Kwon2022}.

Within this landscape, QML provides a trainable route to measurement-free recovery. Locher \emph{et al.} demonstrated that quantum autoencoders (QAEs) can learn recovery channels for entire logical code spaces, including fixed-code recovery under computational errors, spatially correlated noise, and known qubit erasures, and showed that related quantum neural networks can discover noise-adapted encodings under collective dephasing~\cite{Locher2023}. Their QAE uses the dissipative quantum neural network (DQNN) framework, in which trainable unitary maps transfer quantum information between successive layers and previously processed subsystems are discarded to realize effective quantum channels; the unitary maps are optimized via quantum backpropagation, with state fidelity as the training objective~\cite{Beer2020}. More recently, Ryuzaki and Mukai proposed a global DQNN architecture that reduces the number of trainable unitary matrices relative to the layer-wise construction, reporting shorter training times, improved convergence, and greater robustness to internal network noise~\cite{Ryuzaki2026}. Together, these works establish trainable quantum channels as a promising approach to measurement-free error recovery.

SRL differs from these approaches through two complementary design principles: a PTM-guided recovery architecture and a spectral training objective. Rather than adopting the general unitary-matrix parameterization of the DQNN framework, we construct and optimize an explicit, gate-level PQC ansatz inspired by the quantum autoencoder of Romero \emph{et al.}~\cite{Romero2017}. Our PTM analysis is used not only to interpret the resulting recovery channel but also to derive necessary structural conditions for this construction: the effective recovery must support non-unital dynamics, the ancilla light cone must cover the code register to access the required high-weight Pauli modes, and the parameterized unitary must provide both non-Clifford Pauli-mode mixing and local basis transformations. These conditions directly motivate the encoder--decoder structure
[Fig.~\ref{fig:qae_schematic_panel}], global entangling connectivity,
controlled rotations, and single-qubit rotation layers of the proposed
PQC [Fig.~\ref{fig:qae_encoder_unitary}], which is thus designed around the
spectral requirements of recovery rather than chosen solely for generic
expressivity. Second, we formulate the training objective directly in terms of the relevant spectral components of the encoded state. The resulting spectral loss separates code-space restoration from logical-information preservation: for the single-logical-qubit codes studied here, its extensive contribution consists of stabilizer-generator observables, while the logical sector contains only the three fixed observables $X_L$, $Y_L$, $Z_L$. For code families with local stabilizer checks, this gives the objective a predominantly local structure, and over the repetition-code sizes investigated here, it exhibits noticeably milder gradient-variance decay than a global fidelity objective, consistent with the established dependence of trainability on cost-function locality in PQCs~\cite{Cerezo2021}. In this way, the PTM structure of the recovery channel constrains the design of the variational architecture, while the spectral structure of the logical state determines its optimization objective; the recovery is trained offline and subsequently deployed as a fixed measurement-free channel, requiring neither syndrome measurements nor real-time classical feed-forward.

We first develop the spectral view of noise and recovery in
Sec.~\ref{sec:spectral}, then introduce the QAE architecture in
Sec.~\ref{sec:qae} and the spectral loss in Sec.~\ref{sec:spectral_loss},
where we also analyze its trainability. We evaluate SRL across repetition,
perfect, Steane, and LNCY codes under several noise models: bit-flip and
depolarizing noise (Sec.~\ref{sec:pauli}), correlated dephasing with a
coherent offset (Sec.~\ref{sec:coherent}), amplitude damping
(Sec.~\ref{sec:ampdamp}), and combined noise
(Sec.~\ref{sec:combined}). We also examine generalization across noise
strengths and the effects of gate noise within the recovery circuit.
This analysis includes a break-even criterion that quantifies when the
benefits of recovery outweigh its implementation cost
(Sec.~\ref{sec:memory}). Finally, we present a proof-of-principle
hardware demonstration on an IBM Heron r3 processor
(Sec.~\ref{sec:hw_demo}) and conclude with a discussion and outlook
(Sec.~\ref{sec:discussion}). Together, these results establish SRL as a
physically motivated framework for measurement-free QEC and suggest
that physically relevant spectral structure can guide the design of
variational methods for quantum-information processing more broadly.

\section{Spectral view of noise and recovery}
\label{sec:spectral}

\subsection{Pauli spectrum and the Pauli transfer matrix}

An $n$-qubit density matrix can be expanded in the Pauli basis
$\mathcal{P}_n=\{I,X,Y,Z\}^{\otimes n}$ as
\begin{equation}
\rho
=
\frac{1}{2^n}
\sum_{P\in\mathcal{P}_n}
\hat{\rho}(P)\,P,
\qquad
\hat{\rho}(P)
=
\Tr(\rho P)
=
\braket{P}.
\label{eq:pauli-expansion}
\end{equation}
The coefficients $\hat{\rho}(P)$ are the expectation values of the corresponding Pauli operators and define the Pauli spectrum of the state. Each Pauli operator therefore corresponds to a spectral mode whose weight is given by $\hat{\rho}(P)$. This provides the spectral representation on which SRL operates.

For a quantum channel $\mathcal{E}$ acting on the same $n$-qubit space, the Pauli transfer matrix (PTM) is defined by
\begin{equation}
K_{QP}
=
\frac{1}{2^n}
\Tr\!\left[
Q\,\mathcal{E}(P)
\right],
\label{eq:ptm-def}
\end{equation}
where $P,Q\in\mathcal{P}_n$. The action of the channel on the Pauli spectrum then follows as
\begin{equation}
\widehat{\mathcal{E}(\rho)}(Q)
=
\sum_{P\in\mathcal{P}_n}
K_{QP}\,\hat{\rho}(P).
\label{eq:ptm-action}
\end{equation}
Thus, the PTM describes the channel as a linear transformation in Pauli space, capturing how the channel attenuates, preserves, and redistributes information among Pauli modes.

\subsection{Incoherent Pauli noise as mode-selective attenuation}

Consider single-qubit bit-flip noise,
\begin{equation}
\mathcal{E}_{\text{bit}}(\rho)
=
(1-p)\rho+pX\rho X,
\label{eq:bitflip_channel}
\end{equation}
with bit-flip probability $p \in [0,1]$. Since
\begin{equation}
XPX=\lambda_P P,
\qquad
\lambda_P=
\begin{cases}
+1, & [X,P]=0,\\
-1, & \{X,P\}=0,
\end{cases}
\end{equation}
the corresponding PTM in the ordered basis $(I,X,Y,Z)$ is
\begin{equation}
K
=
\mathrm{diag}
\left(
1,\,
1,\,
1-2p,\,
1-2p
\right).
\label{eq:bitflip-ptm}
\end{equation}
Thus, the Pauli components that anticommute with the error operator are attenuated by the factor $1-2p$, while those that commute with it are preserved. More generally, incoherent Pauli channels have diagonal PTMs in the Pauli basis and therefore act by independently attenuating or preserving individual Pauli modes.

A natural attempt to reverse this attenuation would be to apply the inverse transformation $K^{-1}$. However, for $0<p<1/2$, the attenuated modes would require amplification by a factor $1/(1-2p)>1$. Although the inverse exists as a linear map for $p\neq 1/2$, it is not, in general, a completely positive trace-preserving (CPTP) map and therefore cannot itself represent a physically realizable quantum channel. QEC does not circumvent this limitation by globally inverting
the noise. Instead, it exploits redundancy in the encoded state and
reconstructs logical information from combinations of noisy physical
Pauli components.

\subsection{Spectral reconstruction through QEC}

We now consider logical states encoded in the code space of a fixed stabilizer code, with noise acting on the physical qubits. The role of Pauli mode mixing can be illustrated by the three-qubit
repetition code under independent bit-flip noise~\cite{Shor1995}.
Let $\rho_{\mathrm{in}}$ denote the noise-free encoded state,
$\rho_{\mathrm{noisy}}$ the state after noise, and
$\rho_{\mathrm{out}}$ the state after majority-vote recovery. For the
logical operator $Z_L=Z_1Z_2Z_3$, the recovery relation derived in
Appendix~\ref{app:ptm} [Eq.~\eqref{eq:app-zl-recovery}] is
\begin{equation}
\langle Z_L\rangle_{\rho_{\mathrm{out}}}
=
\frac{1}{2}
\left(
\langle Z_1\rangle
+
\langle Z_2\rangle
+
\langle Z_3\rangle
-
\langle Z_L\rangle
\right)_{\rho_{\mathrm{noisy}}}.
\label{eq:zl-recovered}
\end{equation}
Within the code space, these physical representatives have equal
expectation values,
$\langle Z_j\rangle_{\rho_{\mathrm{in}}}
=
\langle Z_L\rangle_{\rho_{\mathrm{in}}}$.
Under independent bit-flip noise, the coefficients entering
Eq.~\eqref{eq:zl-recovered} satisfy
\begin{align}
\langle Z_j\rangle_{\rho_{\mathrm{noisy}}}
&=
(1-2p)\langle Z_j\rangle_{\rho_{\mathrm{in}}},
\qquad j=1,2,3,
\nonumber\\
\langle Z_L\rangle_{\rho_{\mathrm{noisy}}}
&=
(1-2p)^3\langle Z_L\rangle_{\rho_{\mathrm{in}}}.
\label{eq:zl-noisy-components}
\end{align}
Substituting these expressions into Eq.~\eqref{eq:zl-recovered} gives
\begin{equation}
\langle Z_L\rangle_{\rho_{\mathrm{out}}}
=
\left(1-6p^2+4p^3\right)
\langle Z_L\rangle_{\rho_{\mathrm{in}}}.
\label{eq:zl-corrected-factor}
\end{equation}
Thus, majority-vote recovery changes the attenuation factor from
$(1-2p)^3$ to $1-6p^2+4p^3$.

The same result can be expressed in terms of the logical error
probability. Majority-vote recovery fails only when at least two
physical bit flips occur, giving
\begin{equation}
p_L
=
3p^2(1-p)+p^3
=
3p^2-2p^3
<
p,
\qquad
0<p<\frac{1}{2}.
\end{equation}
The corresponding logical attenuation factor is
$1-2p_L=1-6p^2+4p^3$, in agreement with
Eq.~\eqref{eq:zl-corrected-factor}. Recovery therefore reconstructs
the logical coefficient by combining multiple noisy Pauli modes rather
than by independently amplifying the attenuated $Z_L$ mode.

More generally, if a state is supported on a stabilizer code space,
its Pauli coefficients can be nonzero only for operators that commute
with every element of the stabilizer group $\mathcal{S}$, namely
operators in its Pauli normalizer
$\mathcal{N}(\mathcal{S})$~\cite{Gottesman1997}. For a code encoding
one logical qubit, these operators fall into the stabilizer sector and
the three logical cosets associated with $X_L$, $Y_L$, and $Z_L$.
The stabilizer sector specifies code-space membership, while the three
logical sectors encode the logical Bloch vector. These are therefore
the physically relevant spectral components targeted by SRL.

For incoherent Pauli noise, the PTM is diagonal and these modes are
rescaled independently. Generic coherent errors can instead produce
off-diagonal PTM entries and mix different Pauli modes. The
parameterized recovery used in SRL is designed to learn both forms of
reconstruction. By comparison, the standard minimum-weight recovery measures the syndrome and applies a fixed
Pauli correction. Coherent error components belonging to the same
syndrome sector can then retain relative coherence and induce a
residual logical rotation that this fixed syndrome-to-Pauli rule does
not generally cancel. This mechanism is analyzed explicitly for
correlated dephasing with a coherent offset in
Sec.~\ref{sec:coherent}.

\section{PQC-based Quantum Autoencoder}
\label{sec:qae}

The spectral view developed in Sec.~\ref{sec:spectral} describes
recovery as the reconstruction of logical information from noisy
Pauli components. We implement this reconstruction using the QAE
shown in Fig.~\ref{fig:qae_structure}. Following the
encoder--decoder construction of Ref.~\cite{Locher2023}, the
encoder transfers the recovered logical information from the code
register to an ancilla, while the decoder uses the inverse encoder
unitary to map that information back to the code register.

Rather than using the DQNN of Ref.~\cite{Locher2023}, we implement
the encoder with a gate-level PQC inspired by the QAE of
Ref.~\cite{Romero2017}. This choice is guided by the PTM analysis
of Appendix~\ref{app:ptm}, which examines how the encoder and
decoder transform Pauli components and identifies structural
requirements for the recovery transformations considered here.
The resulting ansatz is therefore designed around the spectral
recovery problem, rather than chosen solely as a generic
parameterized circuit. One layer of the encoder unitary
$V(\boldsymbol{\theta})$ is shown in
Fig.~\ref{fig:qae_encoder_unitary}.

The analysis connects four requirements to the elements of this
construction. Recovery must first be capable of non-unital action
to restore the code space; in the QAE, this action comes from
discarding and reinitializing registers. The encoder must also
access Pauli components distributed across the code qubits. Its
ancilla light cone must therefore cover the code register, which
our ansatz achieves through its all-to-all entangling structure.
Furthermore, the recovery relations involve combinations of
multiple Pauli components. Parameterized non-Clifford gates allow
the encoder to generate such combinations, while the single-qubit
$R_y$ and $R_z$ layers provide the basis flexibility needed to
align and mix Pauli components, including those affected by
coherent noise. Appendix~\ref{app:ptm} derives these requirements
from the recovery PTM and compares the QAE with standard-QEC
recovery for the three-qubit repetition code.

The explicit circuit structure also makes the recovery's
implementation cost accessible. A DQNN layer is specified through
general unitary maps, and synthesizing an arbitrary $m$-qubit
unitary into elementary two-qubit gates generally requires a number
of gates that grows exponentially with $m$
\cite{Barenco1995,NielsenChuang2010}. By contrast, the structured
PQC used here admits an explicit decomposition into CNOTs and
single-qubit rotations (Appendix~\ref{app:mem_gatecounts}). This
allows us to model internal noise at the gate level in
Sec.~\ref{sec:memory} and implement the recovery circuit on
hardware in Sec.~\ref{sec:hw_demo}.

We now describe the encoder--decoder channel explicitly. For a code
register $C$ containing $n$ physical qubits and a single-qubit
ancilla $A$, the ancilla is initialized in $\ket{0}_A$. The
parameterized unitary $V(\boldsymbol{\theta})$ acts on the noisy
code state $\rho_{\rm noisy}$ and the ancilla. Tracing out the
code register then leaves the ancilla state
\begin{equation}
\mathcal{E}_{\boldsymbol{\theta}}(\rho_{\rm noisy})
=
\Tr_C
\left[
V(\boldsymbol{\theta})
\left(
\rho_{\rm noisy}\otimes\ket{0}\!\bra{0}_A
\right)
V^\dagger(\boldsymbol{\theta})
\right].
\label{eq:qae-encoder}
\end{equation}
The encoder thus combines information from the noisy code state
into the ancilla, while unwanted information can be discarded with
the code register.

For decoding, the code register is reinitialized in
$\ket{0}^{\otimes n}_C$. The decoder applies the inverse unitary
$V^\dagger(\boldsymbol{\theta})$ to this register and the ancilla,
and then traces out the ancilla:
\begin{equation}
\mathcal{D}_{\boldsymbol{\theta}}(\sigma)
=
\Tr_A
\left[
V^\dagger(\boldsymbol{\theta})
\left(
\left(\ket{0}\!\bra{0}\right)^{\otimes n}_C
\otimes \sigma
\right)
V(\boldsymbol{\theta})
\right],
\label{eq:qae-decoder}
\end{equation}
where
$\sigma=\mathcal{E}_{\boldsymbol{\theta}}(\rho_{\rm noisy})$.
The complete recovery channel is therefore
\begin{equation}
\mathcal{R}_{\boldsymbol{\theta}}
=
\mathcal{D}_{\boldsymbol{\theta}}
\circ
\mathcal{E}_{\boldsymbol{\theta}}.
\label{eq:qae-recovery}
\end{equation}

Although the encoder and decoder use the unitary pair
$V(\boldsymbol{\theta})$ and $V^\dagger(\boldsymbol{\theta})$,
the trace-out and reinitialization operations make the overall
recovery irreversible. This enables the non-unital action needed to
remove entropy and restore the code space. In spectral terms, the
encoder combines the noisy physical Pauli modes into the ancilla
Bloch vector, and the decoder reconstructs the corresponding
code-space spectrum. The PTMs derived in Appendix~\ref{app:ptm}
make this transformation explicit.
\section{Spectral loss function}
\label{sec:spectral_loss}

The objective of SRL is to train the parameterized unitary
$V(\boldsymbol{\theta})$ to reconstruct the physically relevant spectral
components of the encoded logical state. Rather than optimizing a global
state fidelity, we define a spectral loss function that targets
code-space restoration and preservation of the logical information.

All codes considered in this work encode one logical qubit. For an
$[[n,1,d]]$ stabilizer code with stabilizer generators
$\{S_1,\ldots,S_{n-1}\}$, the stabilizer contribution to the loss
encourages each generator's expectation value to reach $+1$, enforcing
the code-space constraint. The logical contribution, meanwhile,
penalizes changes in the expectation values of the logical operators. For a training set $\mathcal{T}$ of noise-free encoded input
states, we define
\begin{equation}
\mathcal{L}_{\mathrm{spec}}(\boldsymbol{\theta})
=
\frac{1}{|\mathcal{T}|}
\sum_{\rho_{\mathrm{in}}\in\mathcal{T}}
\left[
-\lambda_S
\sum_{j=1}^{n-1}
\left\langle S_j\right\rangle_{\rho_{\mathrm{out}}}
+
\mathcal{L}_{\mathrm{L}}
\right],
\label{eq:spectral-loss}
\end{equation}
where
\begin{equation}
\mathcal{L}_{\mathrm{L}}
=
\lambda_X(\Delta X_L)^2
+
\lambda_Y(\Delta Y_L)^2
+
\lambda_Z(\Delta Z_L)^2,
\label{eq:logical-loss}
\end{equation}
with
\begin{equation}
\Delta O_L
=
\left\langle O_L\right\rangle_{\rho_{\mathrm{in}}}
-
\left\langle O_L\right\rangle_{\rho_{\mathrm{out}}},
\qquad
O_L\in\{X_L,Y_L,Z_L\}.
\end{equation}
The noisy and recovered states are
\begin{equation}
\rho_{\mathrm{noisy}}
=
\mathcal{E}_{\mathrm{err}}(\rho_{\mathrm{in}}),
\qquad
\rho_{\mathrm{out}}
=
\mathcal{R}_{\boldsymbol{\theta}}(\rho_{\mathrm{noisy}}).
\label{eq:recovered-state}
\end{equation}

For a state supported on the code space, the Pauli spectrum is confined
to the normalizer of the stabilizer group. For an encoded logical state, the stabilizers and logical Bloch vector determine
the state within this space. The spectral loss therefore targets
these defining features without requiring independent matching of all
Pauli coefficients or reconstruction of the complete density matrix.

\subsection{Measurement overhead compared with fidelity loss}
\label{subsec:measurement_overhead}

The spectral structure of Eq.~\eqref{eq:spectral-loss} provides a
practical advantage for hardware-based training. The loss requires only
the expectation values of the $n-1$ stabilizer generators and the three
logical operators $X_L$, $Y_L$, and $Z_L$. For any CSS
code~\cite{CalderbankShor1996,Steane1996}, these observables can be
obtained using three fixed measurement settings, independent of code
size. Logical representatives can be chosen such that $X_L$ is purely
$X$-type and $Z_L$ is purely $Z$-type. A global $Z$-basis measurement
therefore yields all $Z$-type stabilizers together with
$\langle Z_L\rangle$, while a global $X$-basis measurement yields all
$X$-type stabilizers together with $\langle X_L\rangle$. A third fixed
setting, matched to the Pauli support of $Y_L=iX_LZ_L$, yields
$\langle Y_L\rangle$. When $X_L$ and $Z_L$ can be chosen with identical
qubit support, this third setting is simply a global $Y$-basis
measurement. In general, it is a fixed, non-uniform per-qubit basis
assignment, but it remains a single additional setting independent of
code size.

For comparison, a fidelity-based training objective would require
estimating the overlap between the noise-free target state
$\rho_{\mathrm{in}}$ and the corresponding recovered state
$\rho_{\mathrm{out}}$. For the pure target states used here, direct
fidelity estimation (DFE) provides a hardware-compatible procedure for
estimating this overlap from Pauli
measurements~\cite{Flammia2011}. Expanding the states in the Pauli basis
gives
\begin{equation}
F(\rho_{\mathrm{in}},\rho_{\mathrm{out}})
=
\sum_k
c_{\rho_{\mathrm{in}}}(k)
c_{\rho_{\mathrm{out}}}(k),
\qquad
c_{\sigma}(k)
=
\frac{\Tr(\sigma P_k)}{\sqrt{2^n}},
\label{eq:dfe-pauli}
\end{equation}
where $P_k$ denotes an element of the $n$-qubit Pauli basis. For a pure
target state $\rho_{\mathrm{in}}$, DFE rewrites this overlap as an
expectation value over the classical probability distribution
\begin{equation}
\Pr(k)
=
c_{\rho_{\mathrm{in}}}(k)^2,
\qquad
F(\rho_{\mathrm{in}},\rho_{\mathrm{out}})
=
\mathbb{E}_{k\sim\Pr}
\left[
\frac{
c_{\rho_{\mathrm{out}}}(k)
}{
c_{\rho_{\mathrm{in}}}(k)
}
\right].
\label{eq:dfe-expectation}
\end{equation}
The distribution $\Pr(k)$ is determined entirely by the known target
state $\rho_{\mathrm{in}}$. One therefore samples Pauli operators $P_k$
according to this distribution, estimates the corresponding expectation
values of the recovered state with a finite number of measurement shots,
and averages the resulting ratios to estimate the fidelity. Although
the sampling cost for a given precision need not scale exponentially
with the number of qubits, the measurement settings are target-dependent
and generally involve different Pauli operators across samples. In
contrast, the spectral loss directly targets a fixed set of stabilizer
and logical observables, allowing the same small set of measurement
settings to be reused throughout training.

For the pure encoded states considered here, DFE can estimate the fidelity with a shot count scaling as
$O(1/\epsilon^2)$ for target precision $\epsilon$ at fixed confidence, independently of code size~\cite{Flammia2011}. A suitably normalized spectral loss has the same precision scaling.
The distinction is consequently not primarily an asymptotic shot-count
advantage. The practical advantage of the spectral loss is
instead its deterministic measurement schedule: for a CSS code, the same
three measurement settings are reused throughout training. This removes
the need to repeatedly select target-dependent Pauli observables and
allows the measurement circuits to be compiled, calibrated, and
scheduled once and reused across optimization iterations. Such a fixed
schedule can simplify hardware control and reduce the overhead
associated with frequent changes of measurement configuration.

\begin{figure*}[t]
    \centering
    \captionsetup[subfigure]{labelformat=parens,labelsep=none,justification=centering}

    \begin{subfigure}[c]{0.48\textwidth}
        \centering
        \includegraphics[width=\linewidth,height=0.3\textheight,keepaspectratio]
            {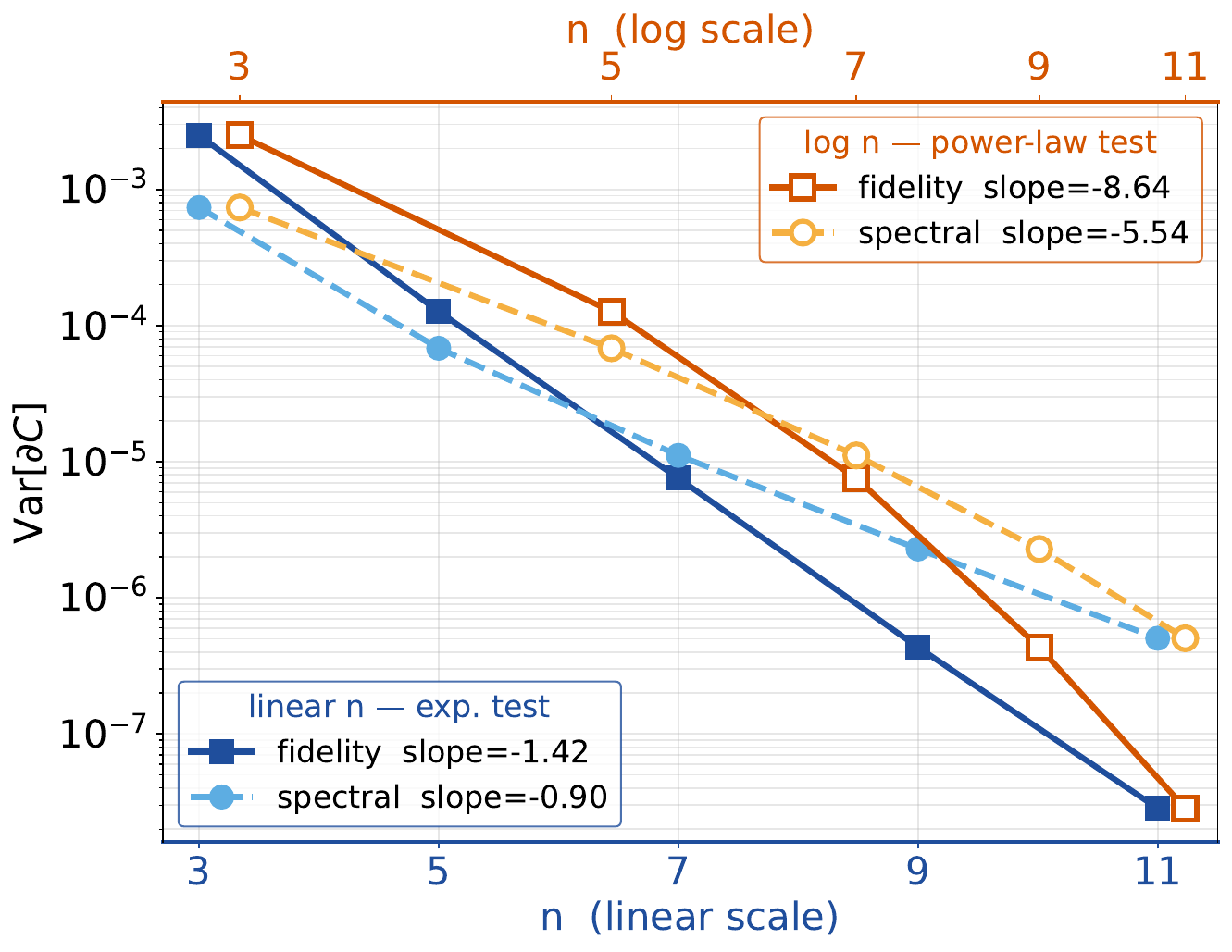}
        \caption{}
        \label{fig:bp_scaling_repetition}
    \end{subfigure}
    \hfill
    \begin{subfigure}[c]{0.48\textwidth}
        \centering
        \includegraphics[width=\linewidth,height=0.3\textheight,keepaspectratio]
            {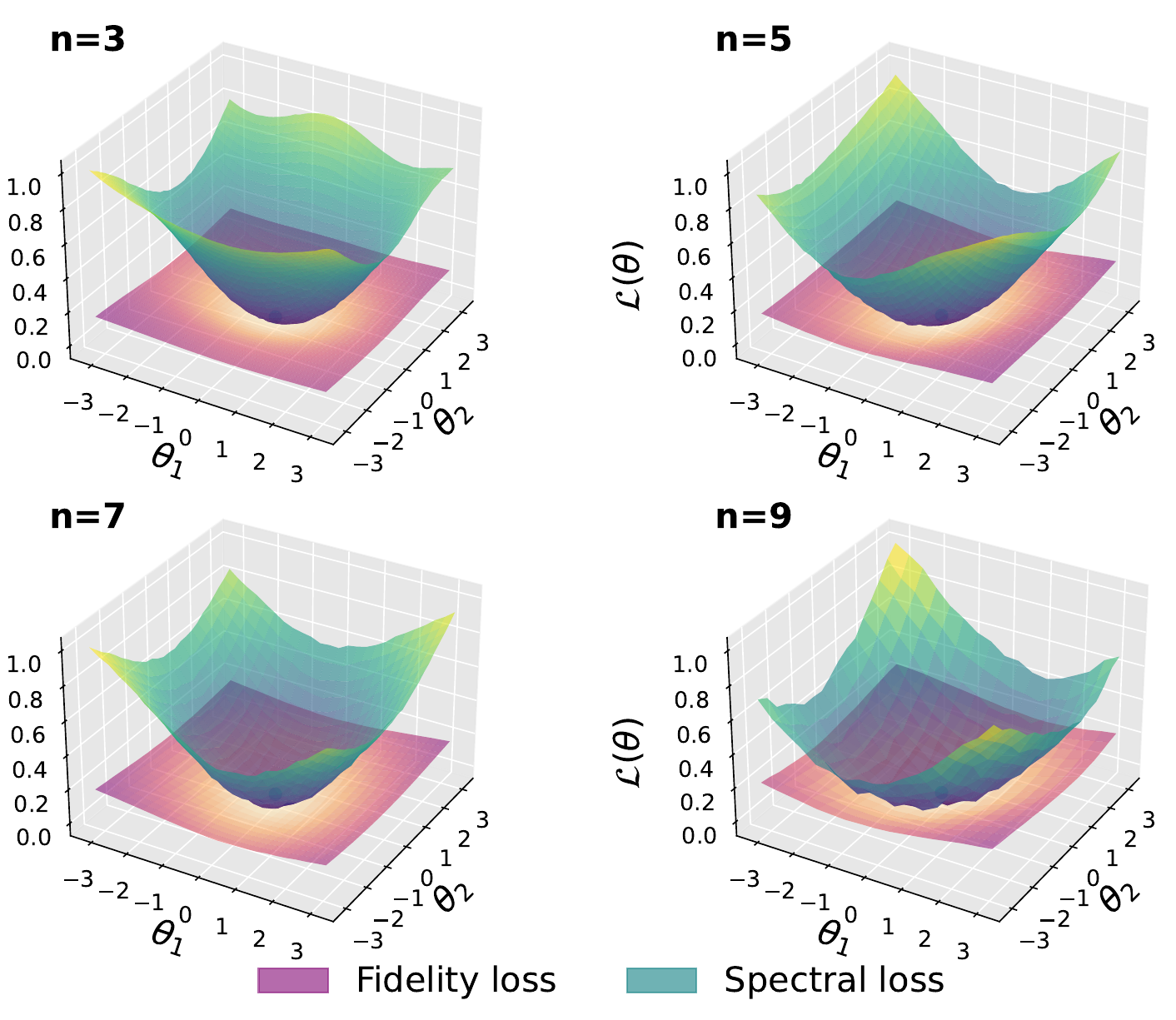}
        \caption{}
        \label{fig:repetition_code_landscape}
    \end{subfigure}

    \caption{
    Trainability of the spectral and fidelity objectives for the
    $[[n,1,1]]$ repetition code.
    (a)~Gradient variance of the fidelity loss (solid) and the spectral
    loss (dashed) as a function of code size $n$, shown against a linear
    $n$ axis (blue; exponential test) and a logarithmic $n$ axis (orange;
    power-law test). Over the investigated code sizes, the spectral loss
    exhibits markedly milder gradient-variance decay than the fidelity
    loss. The power-law fit describes the spectral data slightly better,
    but this finite-size observation does not by itself establish
    asymptotic polynomial scaling.
    (b)~Loss landscapes centered at the global minimum for increasing
    $n$, plotted against the parameter displacements $\theta_1$ and $\theta_2$ along two random orthogonal directions in parameter space. Both losses are normalized to $[0,1]$. The spectral objective
    retains pronounced curvature and identifiable optimization basins,
    whereas the fidelity objective remains relatively flat.
    }
    \label{fig:bp_landscape}
\end{figure*}

\subsection{Trainability of the spectral objective}
\label{subsec:trainability}

Another advantage of the spectral formulation concerns the structure of
the optimization landscape. Global fidelity objectives involve
high-weight, global observables and are known to exhibit severe
cost-function-dependent barren plateaus in sufficiently expressive
parameterized circuits~\cite{McClean2018,Cerezo2021}. In contrast, the
stabilizer contribution to Eq.~\eqref{eq:spectral-loss} consists of
local observables for codes with local stabilizer generators. This
structure is particularly relevant for code families with sparse,
low-weight stabilizer checks, such as quantum low-density parity-check
(qLDPC) codes~\cite{BreuckmannEberhardt2021}. The logical terms can
still contain high-weight operators, particularly for repetition codes,
but they constitute only three terms in the loss regardless of code
size. The resulting objective is therefore predominantly local rather
than fully global.

This comparison is motivated by the cost-function dependence of
barren plateaus studied by Cerezo \emph{et al.}~\cite{Cerezo2021},
who showed that the locality of an objective can influence
gradient-variance scaling under assumptions on the circuit structure
and depth. In our QAE, the all-to-all entangling layers can spread
even low-weight stabilizer observables across the register, so those
results do not directly guarantee favorable scaling for our ansatz.
Nonetheless, we investigate empirically whether the spectral loss
exhibits more favorable gradient-variance scaling than the global
fidelity loss, using the same QAE ansatz for the $[[n,1,1]]$
repetition code.

Fig.~\ref{fig:bp_scaling_repetition} shows the gradient-variance
comparison for the repetition-code circuits with
$n\in\{3,5,7,9,11\}$. Over the sampled range, the fidelity-loss
gradient variance is well described by a semi-log slope of
approximately $-1.42$, whereas the matched-range spectral objective
has a smaller slope magnitude of approximately $-0.90$. Thus,
the fitted gradient-variance decay rate of the spectral objective is
approximately $37\%$ smaller in magnitude. Both objectives are
normalized to the common range $[0,1]$ for this comparison, as detailed
in Appendix~\ref{app:gradient_scaling}.

The data are examined in both semi-log (exponential test) and log-log (power-law test) representations. A
polynomial fit is marginally better for the spectral data over the
investigated sizes, but the exponential and polynomial fit qualities are
too similar to determine the asymptotic scaling class. The result
therefore provides finite-size evidence that the spectral formulation
substantially mitigates gradient-variance suppression relative to the
global fidelity objective, without implying that barren plateaus are
eliminated asymptotically.

The difference is also visible directly in the optimization landscapes.
Fig.~\ref{fig:repetition_code_landscape} compares the two objectives for
increasing repetition-code size. While the fidelity landscapes remain
relatively flat around the global minimum, the spectral loss retains
pronounced curvature and identifiable optimization basins across the
evaluated code sizes. This structure provides a more informative
optimization landscape for variational training.

Overall, the spectral loss combines a physically targeted recovery
objective with a fixed, code-size-independent measurement schedule and
a predominantly local cost structure. Together with the observed
improvement in trainability relative to global fidelity optimization,
these properties make the spectral objective well suited to iterative
variational training of measurement-free QEC recovery circuits on
quantum hardware.
\section{Incoherent Pauli noise}
\label{sec:pauli}

\begin{figure*}[htbp]
    \centering
    \includegraphics[width=\linewidth]{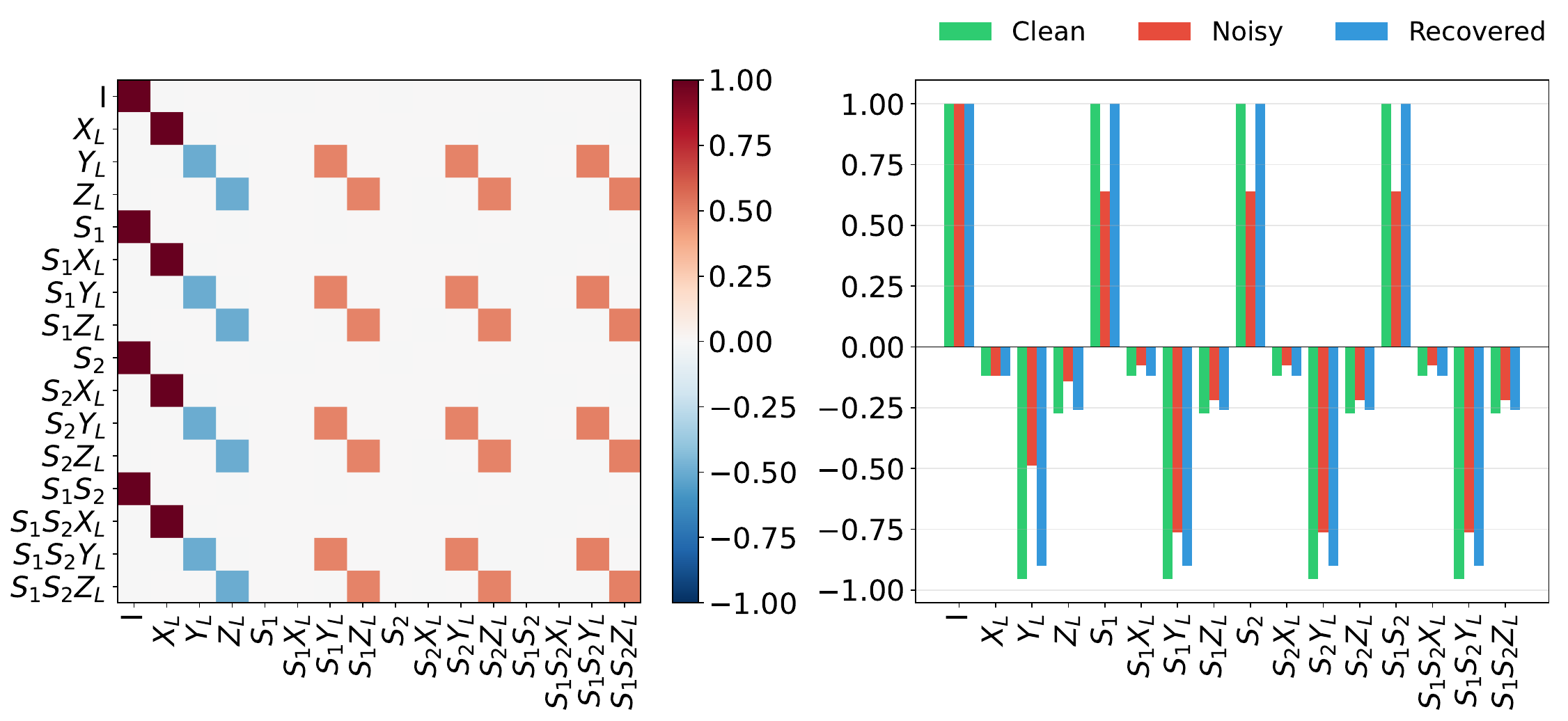}
    \caption{
    Spectral reconstruction by SRL for the $[[3,1,1]]$ repetition code
under bit-flip noise with physical error rate $p=0.1$.
(Left) Pauli transfer matrix (PTM) of the trained SRL recovery
channel, expressed in the normalizer basis. It reproduces the PTM of the
ideal standard-QEC recovery derived in Appendix~\ref{app:ptm}.
(Right) Pauli spectra of the clean, noisy, and recovered logical states.
    }
    \label{fig:bitflip_ptm}
\end{figure*}

\begin{figure}[t]
    \centering
    \captionsetup[subfigure]{labelformat=parens,labelsep=none,justification=centering}
    \begin{subfigure}[b]{\columnwidth}
        \centering
        \includegraphics[width=\linewidth,height=0.22\textheight,keepaspectratio]
            {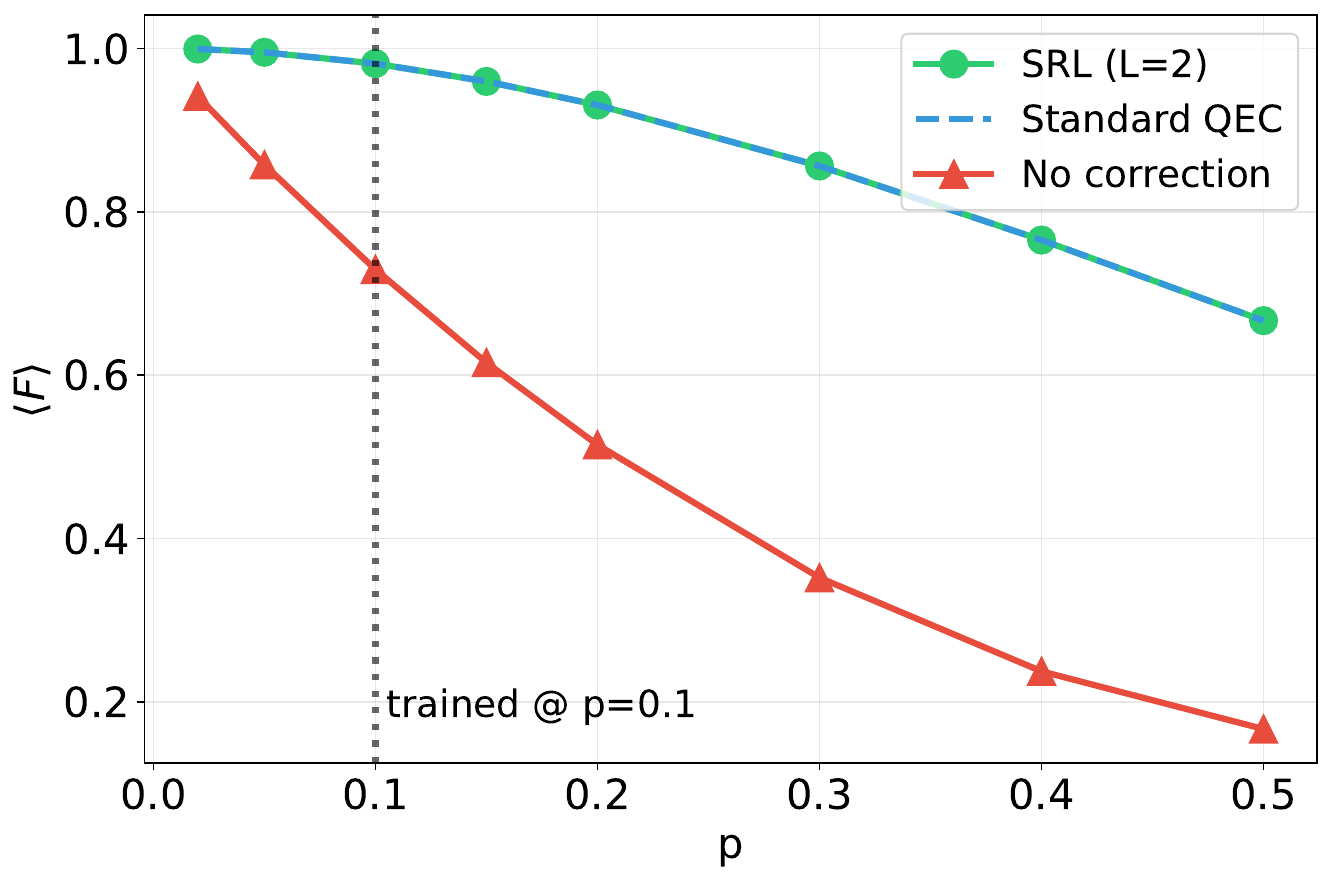}
        \caption{}
        \label{fig:bitflip_fidelity}
    \end{subfigure}

    \vspace{0.3em}

    \begin{subfigure}[b]{\columnwidth}
        \centering
        \includegraphics[width=\linewidth,height=0.22\textheight,keepaspectratio]
            {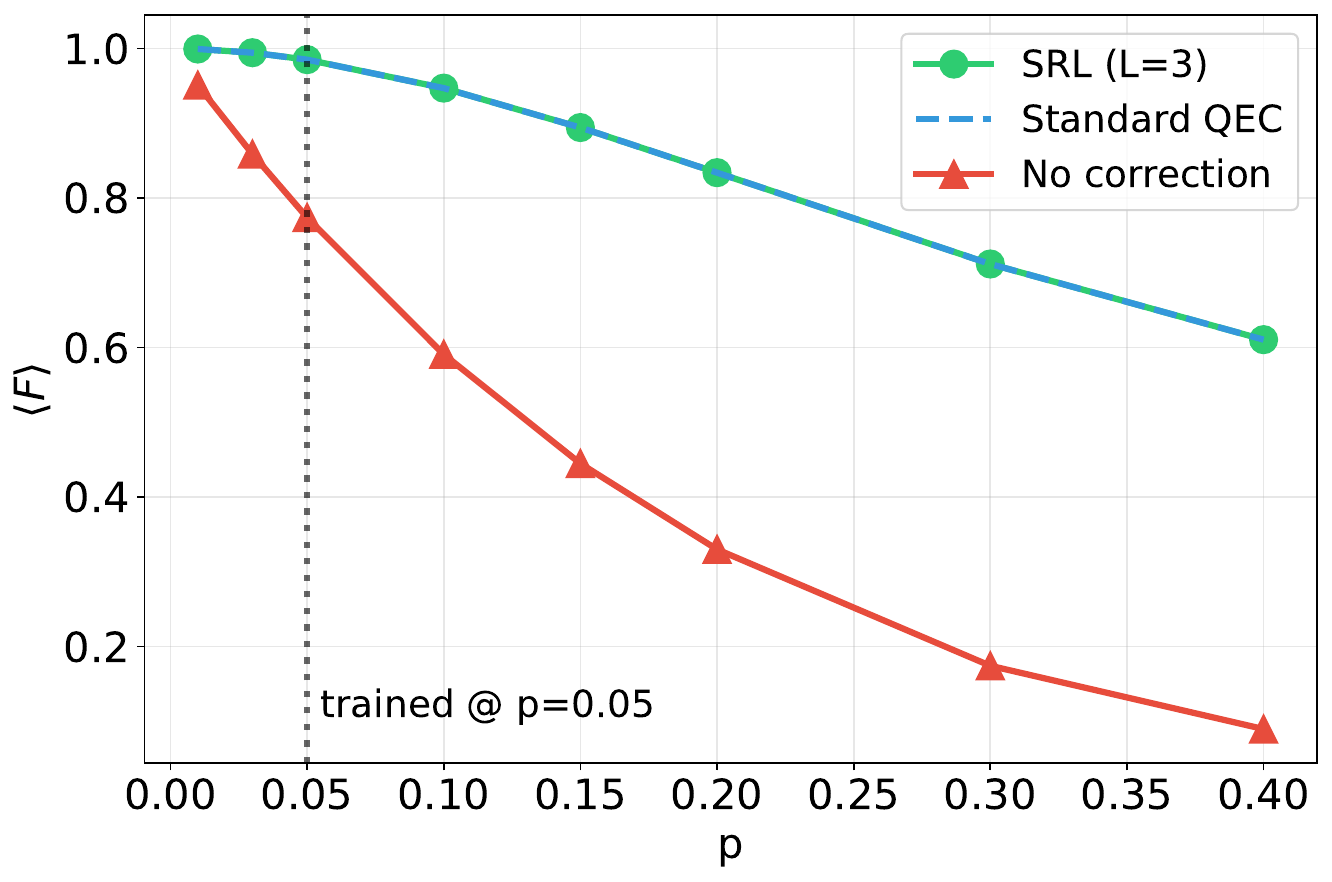}
        \caption{}
        \label{fig:perfect_depolarizing}
    \end{subfigure}

    \vspace{0.3em}

    \begin{subfigure}[b]{\columnwidth}
        \centering
        \includegraphics[width=\linewidth,height=0.22\textheight,keepaspectratio]
            {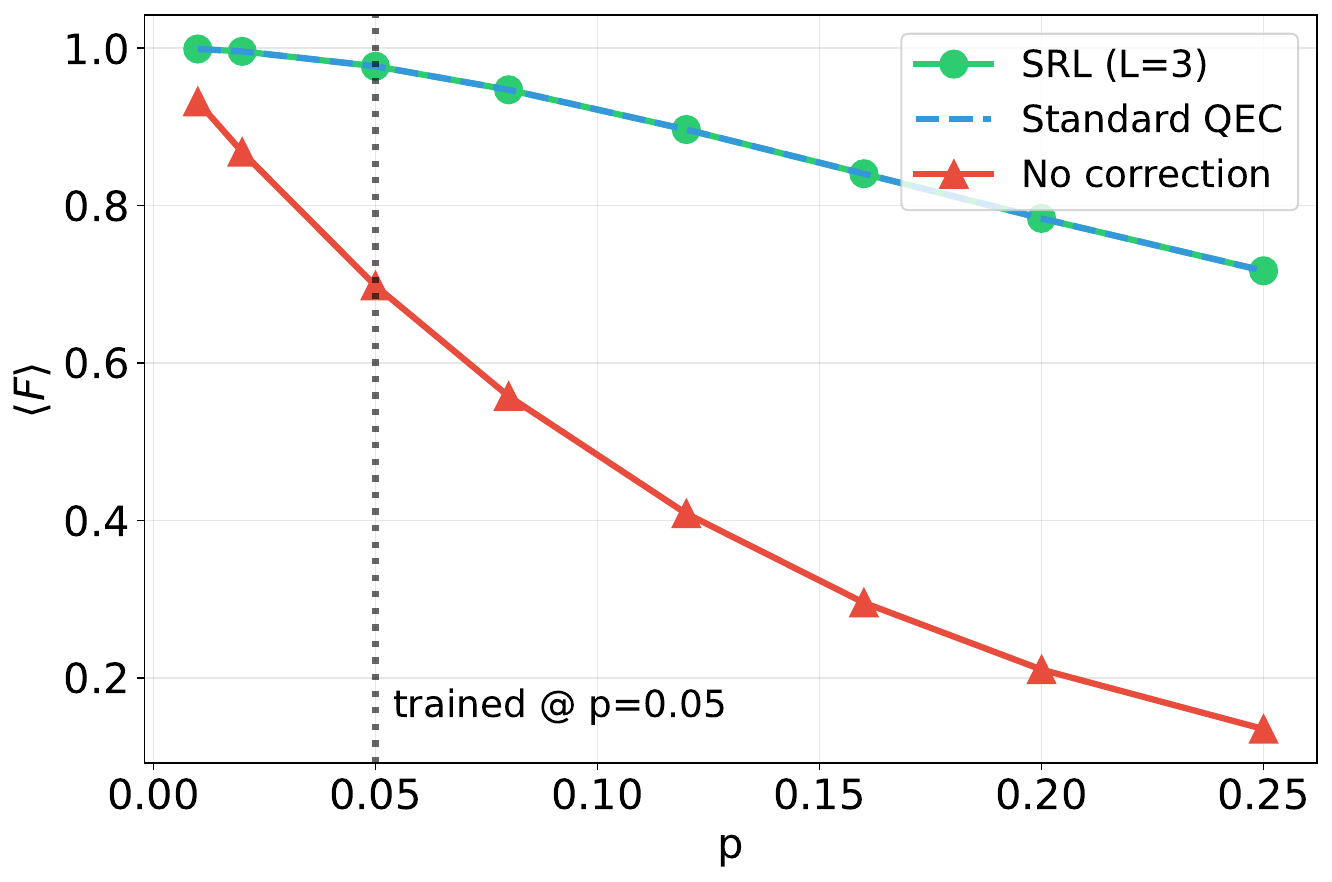}
        \caption{}
        \label{fig:steane_depolarizing}
    \end{subfigure}

    \caption{
    Mean recovery fidelity $\langle F \rangle$ as a function of the physical error rate $p$.
    (a)~$[[3,1,1]]$ repetition code under bit-flip noise; SRL trained at $p=0.1$.
    (b)~$[[5,1,3]]$ perfect code under depolarizing noise; SRL trained at $p=0.05$.
    (c)~$[[7,1,3]]$ Steane code under depolarizing noise; SRL trained at $p=0.05$. $L$ denotes the number of layers of the encoder unitary $V(\boldsymbol{\theta})$ defined in Fig.~\ref{fig:qae_encoder_unitary}.
    }
    \label{fig:pauli_fidelity}
\end{figure}

We begin by benchmarking SRL under incoherent Pauli noise, for which
the PTM is diagonal and individual Pauli modes are independently
attenuated or preserved. We consider the $[[3,1,1]]$ repetition code
under the bit-flip channel of Eq.~\eqref{eq:bitflip_channel}, and the
$[[5,1,3]]$ perfect code~\cite{Laflamme1996} and $[[7,1,3]]$ Steane
code~\cite{Steane1996} under the single-qubit depolarizing channel
\begin{equation}
\mathcal{E}_{\mathrm{dep}}(\rho)
=
(1-p)\rho
+
\frac{p}{3}
\left(
X\rho X
+
Y\rho Y
+
Z\rho Z
\right),
\label{eq:depolarizing_channel}
\end{equation}
where $p$ is the total depolarizing error probability.

For these benchmarks, the QAE ansatz is trained using $100$ randomly
sampled logical input states, with mini-batch sizes of $5$ for the
repetition and perfect codes and $3$ for the Steane code to accommodate
memory constraints. The trained recovery is evaluated on $1{,}000$
independently sampled logical input states drawn uniformly from the
logical Bloch sphere. The parameters are optimized with Adam~\cite{Kingma2015}
using a cosine learning-rate schedule. The adaptive loss-weighting~\cite{Heydari2019SoftAdapt},
multi-start~\cite{Nemkov2023efficient}, and layer-wise training~\cite{Skolik2021} procedures used to improve optimization are described in
Appendix~\ref{app:gradient_scaling}.

A key feature of the following benchmarks is that the recovery circuit
is trained at a single fixed error rate and subsequently evaluated over
the full range of error rates shown in the figures. No retraining is
performed as the error rate is varied. This tests whether the learned
recovery captures the underlying spectral structure of the noise rather
than merely fitting a particular error strength.

Fig.~\ref{fig:bitflip_ptm} illustrates spectral reconstruction for
the repetition code under bit-flip noise. The learned recovery PTM
reveals how the channel combines Pauli components, while the spectra
show the restoration of the relevant stabilizer and logical components.
The recovery PTM and the resulting logical coefficients are consistent with the ideal
recovery expressions derived in Appendix~\ref{app:ptm}.

Fig.~\ref{fig:pauli_fidelity} shows the mean fidelities $\langle F \rangle$ over the $1{,}000$ input states. In all three benchmarks, SRL matches standard QEC across the sampled error rates, despite
being trained at only one rate. These results show that the learned
recovery can reproduce standard-QEC performance for both bit-flip and
depolarizing noise and remains effective over the investigated ranges
without retraining.
\section{Correlated dephasing}
\label{sec:coherent}

The incoherent Pauli channels considered in Sec.~\ref{sec:pauli} have
diagonal PTMs and therefore attenuate or preserve individual Pauli
modes independently. We now consider correlated Gaussian dephasing
with a coherent offset, which has a non-diagonal PTM. From the
spectral perspective, this introduces a different type of distortion:
in addition to attenuation, the noise redistributes information
between Pauli modes.

Coherent errors are particularly relevant to recovery because
syndrome measurement does not necessarily eliminate all coherence
between different error components. Components within the same syndrome
sector may retain their relative coherence through syndrome measurement
and the subsequent minimum-weight Pauli correction. As a result, a
residual coherent logical rotation can persist after standard-QEC recovery~\cite{bravyi2018correcting,greenbaum2018modeling}. This residual
coherence appears as off-diagonal mixing in the recovered logical PTM.
We can therefore use this setting to test whether SRL can learn a
recovery that compensates for coherent noise.

To probe this effect, we use correlated Gaussian dephasing as a minimal
yet physically motivated noise model. The model combines stochastic
single-qubit phase fluctuations with spatial correlations, which can
arise from shared low-frequency noise sources, together with a
systematic mean offset representing coherent over-rotations induced by
calibration drift or residual detuning. The stochastic correlated
component follows the collective-dephasing model of Ref.~\cite{palma1996quantum}, with the present model extended to include
a nonzero mean. Spatial correlations produce off-diagonal structure in
the multiqubit PTM, while the mean offset introduces additional coherent
mode mixing. This model therefore enables us to test recovery in the
presence of both correlated fluctuations and a systematic coherent bias.

\subsection{Correlated Gaussian phase noise}

We consider $n$ qubits undergoing local $Z$ rotations with jointly
Gaussian angles,
\begin{equation}
\boldsymbol{\theta}
\sim
\mathcal{N}
\left(
\mu\boldsymbol{1},
\Sigma
\right),
\qquad
\Sigma
=
\sigma^2
\left[
(1-\rho_c)I_n+\rho_cJ_n
\right],
\label{eq:correlated_gaussian_model}
\end{equation}
where $J_n$ is the $n\times n$ all-ones matrix. The parameter $\sigma$
sets the marginal angular spread, $\rho_c\in[0,1]$ controls the
spatial correlation, and $\mu$ represents a uniform systematic
offset. The limits $\rho_c=0$ and $\rho_c=1$ correspond to independent
and fully collective fluctuations, respectively
\cite{palma1996quantum}.

For a fixed realization $\boldsymbol{\theta}$, the noise unitary is
\begin{equation}
U_Z(\boldsymbol{\theta})
=
\exp\left(
-\frac{i}{2}
\sum_{j=1}^{n}
\theta_j Z_j
\right)
=
\bigotimes_{j=1}^{n}R_z(\theta_j),
\label{eq:correlated_dephasing_unitary}
\end{equation}
and the corresponding random-unitary channel is
\begin{equation}
\mathcal{E}_Z(\rho)
=
\mathbb{E}_{\boldsymbol{\theta}}
\left[
U_Z(\boldsymbol{\theta})
\rho
U_Z^\dagger(\boldsymbol{\theta})
\right].
\label{eq:correlated_dephasing_channel}
\end{equation}

Since $U_Z(\boldsymbol{\theta})$ is diagonal in the computational
basis, the channel leaves populations unchanged and can be expressed
as an entrywise phase mask,
\begin{equation}
\mathcal{E}_Z(\rho)=\Phi\odot\rho,
\label{eq:phase_mask_channel}
\end{equation}
with
\begin{equation}
\Phi_{ab}
=
e^{-i\mu m_{ab}}
\exp\left[
-\frac{\sigma^2}{2}
\left(
(1-\rho_c)w_{ab}
+
\rho_c m_{ab}^2
\right)
\right].
\label{eq:correlated_dephasing_mask}
\end{equation}
Here, $m_{ab}$ denotes the signed phase difference between the basis
states $|a\rangle$ and $|b\rangle$, while $w_{ab}$ counts the number
of qubits on which they differ. Their precise definitions and the
derivation are given in Appendix~\ref{app:correlated_dephasing}.

The mask separates the effects of the noise: the mean offset $\mu$
produces a coherent phase rotation, whereas $\sigma$ and $\rho_c$
determine the attenuation. Spatial correlations make the attenuation
depend not only on the number of qubits involved in a coherence, but
also on whether their phase contributions add or cancel.

\subsection{Non-diagonal PTM structure}

The non-diagonal structure of the noise channel can be seen in its
action on transverse Pauli operators. For a single qubit,
\begin{align}
\mathcal{E}_Z(X)
&=
e^{-\sigma^2/2}
\left(
\cos\mu\,X+\sin\mu\,Y
\right),
\nonumber\\
\mathcal{E}_Z(Y)
&=
e^{-\sigma^2/2}
\left(
-\sin\mu\,X+\cos\mu\,Y
\right).
\label{eq:single_qubit_dephasing_action}
\end{align}
The stochastic fluctuations attenuate the $X$ and $Y$ components,
while the systematic offset rotates them into one another. The
correlation parameter $\rho_c$ does not affect single-qubit Pauli
modes; its effect appears in multiqubit modes.

For two qubits, aligned and opposed coherences have attenuation
factors
\begin{equation}
A=e^{-\sigma^2(1+\rho_c)},
\qquad
B=e^{-\sigma^2(1-\rho_c)}.
\label{eq:two_qubit_attenuation_factors}
\end{equation}
The aligned coherences acquire a coherent phase of magnitude $2\mu$
and attenuation $A$, while the coherent phases of the opposed
coherences cancel, leaving only attenuation $B$. In the ordered basis
$(XX,XY,YX,YY)$, the corresponding PTM block is
\begin{equation}
K_{Z\perp}^{(2)}
=
\begin{pmatrix}
C & -F & -F & D \\
F & C & -D & -F \\
F & -D & C & -F \\
D & F & F & C
\end{pmatrix},
\label{eq:two_qubit_transverse_ptm}
\end{equation}
where
\begin{align}
C&=\frac{B+A\cos(2\mu)}{2},
\nonumber\\
D&=\frac{B-A\cos(2\mu)}{2},
\nonumber\\
F&=\frac{A\sin(2\mu)}{2}.
\label{eq:two_qubit_ptm_coefficients}
\end{align}
For independent fluctuations, $\rho_c=0$ gives $A=B$, and this block
reduces to the tensor product of the single-qubit transverse PTMs.
Spatial correlations produce the splitting $A\neq B$ and mix
multiqubit Pauli modes even at $\mu=0$, while a nonzero $\mu$ adds
coherent mixing through the terms proportional to $F$. The
derivation is given in Appendix~\ref{app:correlated_dephasing}.

\begin{figure}[t]
    \centering
    \captionsetup[subfigure]{labelformat=parens,labelsep=none,justification=centering}

    \begin{subfigure}[b]{0.9\columnwidth}
        \centering
        \includegraphics[width=\linewidth,height=0.22\textheight,keepaspectratio]
            {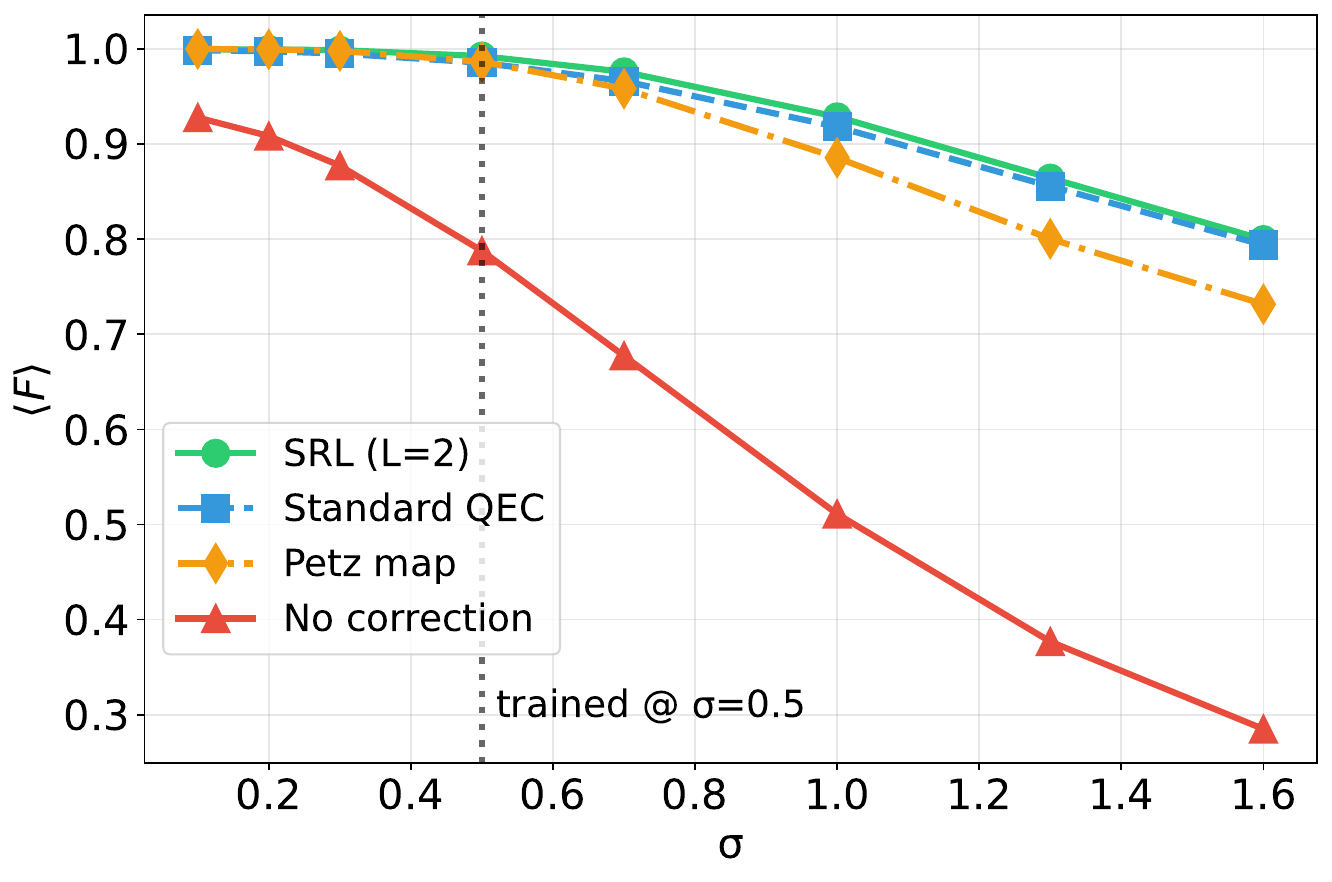}
        \caption{}
        \label{fig:dephasing_vs_sigma_a}
    \end{subfigure}

    \vspace{0.15em}

    \begin{subfigure}[b]{0.9\columnwidth}
        \centering
        \includegraphics[width=\linewidth,height=0.22\textheight,keepaspectratio]
            {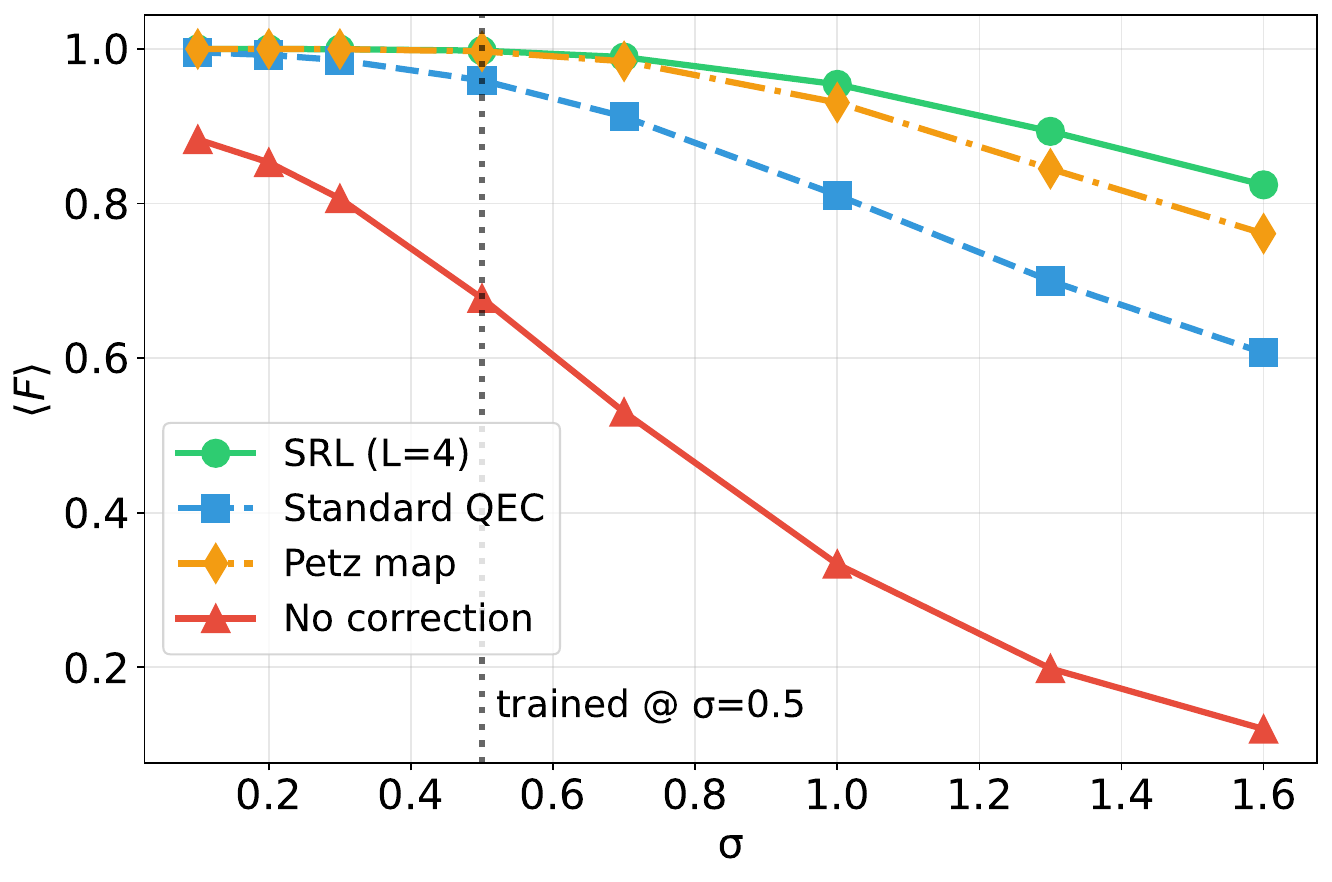}
        \caption{}
        \label{fig:dephasing_vs_sigma_b}
    \end{subfigure}

    \vspace{0.15em}

    \begin{subfigure}[b]{0.9\columnwidth}
        \centering
        \includegraphics[width=\linewidth,height=0.22\textheight,keepaspectratio]
            {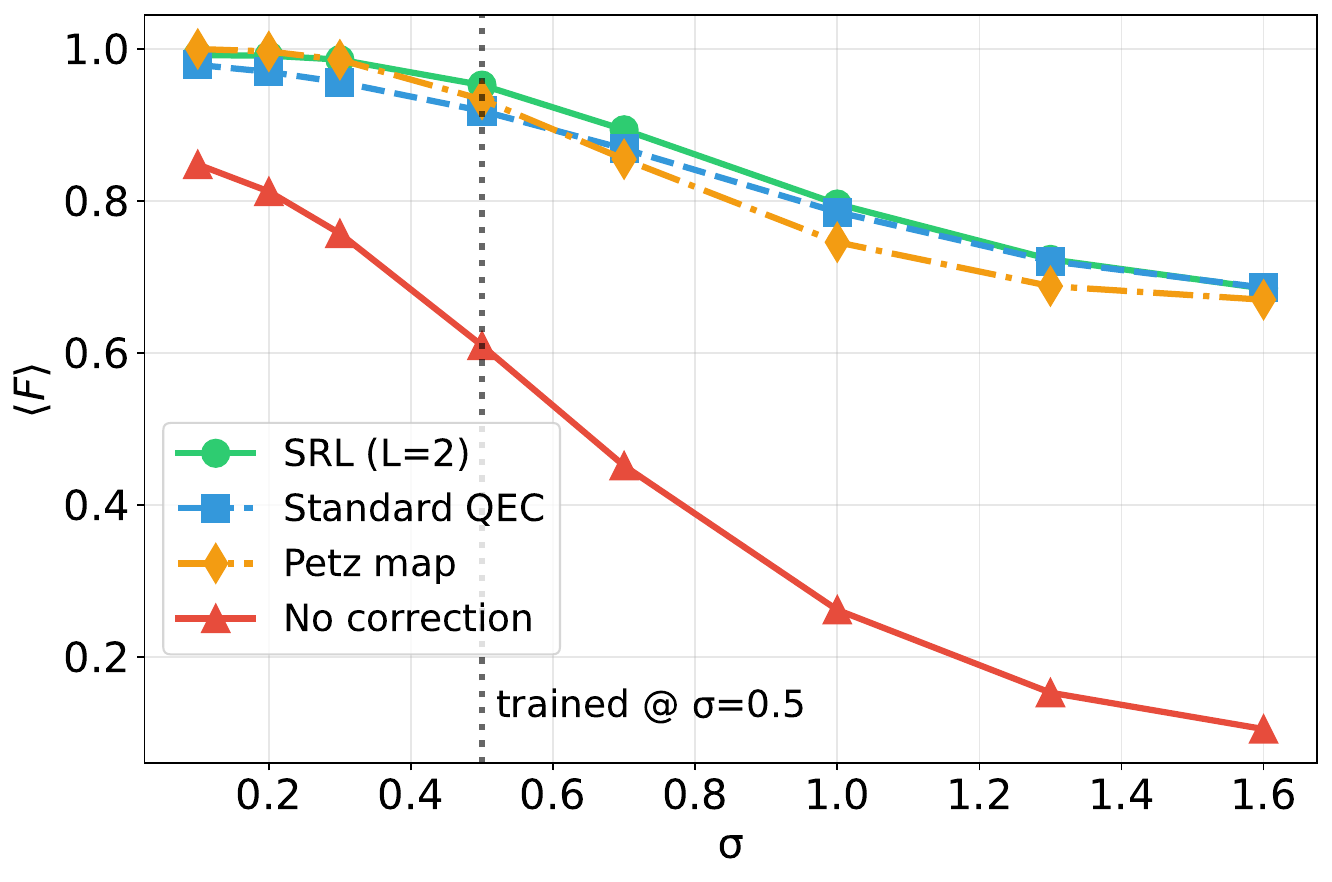}
        \caption{}
        \label{fig:steane_coherent_fidelity_vs_sigma}
    \end{subfigure}

    \caption{
    Mean recovered-state fidelity as a function of the dephasing spread
    $\sigma$ under the correlated Gaussian dephasing model of
    Eq.~\eqref{eq:correlated_gaussian_model} with $\mu=0.3$ and
    $\rho_c=0.3$, for the (a) $[[3,1,1]]$ phase-flip repetition code,
    (b) $[[5,1,3]]$ perfect code, and (c) $[[7,1,3]]$ Steane code.
    Each SRL recovery is trained at $\sigma=0.5$ and evaluated across
    the displayed range without retraining. The Petz map is evaluated
    under ideal, noise-free execution.
    }
    \label{fig:combined_dephasing_fidelity_vs_sigma}
\end{figure}

\subsection{Residual coherent logical rotation after standard-QEC recovery}

We now examine how the coherent offset propagates through
syndrome-based recovery for the three-qubit phase-flip repetition
code, with stabilizers $S_1=X_1X_2$, $S_2=X_2X_3$ and logical
operator $Z_L=Z_1Z_2Z_3$. The minimum-weight recovery applies one of
$R_s\in\{I,Z_1,Z_2,Z_3\}$ according to the measured syndrome.

For a fixed realization, the noise unitary expands into eight Pauli
strings built from $I$ and $Z$. These form four pairs related by
$Z_L$, with the two members of each pair sharing the same syndrome.
Syndrome measurement removes coherence between different pairs but
does not distinguish the two components within a pair. Their relative
coherence therefore survives syndrome measurement and the subsequent
minimum-weight Pauli correction.

Averaging over the Gaussian distribution, the combined action of the
noise channel and standard-QEC recovery gives the effective logical
channel (Appendix~\ref{app:correlated_dephasing})
\begin{align}
\mathcal{L}_{\mathrm{QEC}}(\rho_L)
&=
\overline{p}_{\mathrm{c}}\rho_L
+
\overline{p}_{\mathrm{L}}Z_L\rho_LZ_L
\nonumber\\
&\quad-
i\overline{h}[Z_L,\rho_L],
\label{eq:averaged_logical_qec_channel}
\end{align}
where $\overline{p}_{\mathrm{c}}+\overline{p}_{\mathrm{L}}=1$. The
first two terms describe the stochastic logical contributions,
while the commutator term is the residual coherent $Z_L$ rotation that survives the fixed Pauli
correction.
Its coefficient is
\begin{align}
\overline{h}
&=
\frac{3}{16}
\exp\left[
-\frac{\sigma^2}{2}(3-2\rho_c)
\right]
\sin\mu
\nonumber\\
&\quad-
\frac{1}{16}
\exp\left[
-\frac{\sigma^2}{2}(3+6\rho_c)
\right]
\sin(3\mu).
\label{eq:logical_coherent_rotation_coefficient}
\end{align}
This coefficient vanishes for $\mu=0$, where the angle distribution
is symmetric under $\boldsymbol{\theta}\mapsto-\boldsymbol{\theta}$.
For the parameters considered here, the two correlation-dependent
terms decay at different rates, making $\overline{h}(\sigma)$
non-monotonic: it is suppressed by partial cancellation at
$\sigma=0$, peaks at an intermediate $\sigma$, and then decays toward
zero as $\sigma\rightarrow\infty$
(Appendix~\ref{app:correlated_dephasing}).

Writing $\lambda_L=\overline{p}_{\mathrm{c}}-
\overline{p}_{\mathrm{L}}$, the recovered logical PTM in the basis
$(I_L,X_L,Y_L,Z_L)$ is
\begin{equation}
K_{\mathrm{QEC}}^{(L)}
=
\begin{pmatrix}
1 & 0 & 0 & 0 \\
0 & \lambda_L & -2\overline{h} & 0 \\
0 & 2\overline{h} & \lambda_L & 0 \\
0 & 0 & 0 & 1
\end{pmatrix}.
\label{eq:logical_qec_ptm_correlated}
\end{equation}
The diagonal factor $\lambda_L$ describes attenuation of the logical
transverse components, while the antisymmetric off-diagonal entries
describe their coherent mixing. The fixed Pauli correction rule does
not provide a continuous counter-rotation to cancel this mixing.
This is a structural limitation of the specified recovery rule:
each correction is a Pauli operator rather than a continuously
adjustable rotation. In contrast, the parameterized rotation layers
of the QAE provide the basis flexibility needed to learn compensating
transformations (Requirement 4, Appendix~\ref{app:ptm}).

\subsection{Recovery performance}

We benchmark SRL under this noise model for the $[[3,1,1]]$ phase-flip
repetition code, the $[[5,1,3]]$ perfect code, and the $[[7,1,3]]$
Steane code. As in Sec.~\ref{sec:pauli}, each QAE recovery is trained
at a single fixed noise strength and evaluated across the displayed
range of $\sigma$ without retraining.

In addition to the no-correction and standard-QEC baselines, we
include the Petz recovery map
\cite{petz1986sufficient,barnum2002reversing} as a theoretical
reference. The map is constructed mathematically from the noise
channel and the code's reference state, and has near-optimality
guarantees when the noise is close to the correctable limit. We use it
to assess how closely SRL approaches this reference at small noise
strengths. Although the Petz map is a valid CPTP channel and thus
physically realizable in principle, we evaluate it under ideal,
noise-free execution without specifying a gate-level circuit or its
implementation cost.

Fig.~\ref{fig:combined_dephasing_fidelity_vs_sigma} shows the mean
recovered-state fidelities as a function of the angular spread $\sigma$, with $\mu=0.3$ and $\rho_c=0.3$. For the phase-flip repetition code, the
gap between SRL and standard QEC is non-monotonic in $\sigma$: it is
small at the ends of the sampled range and largest at intermediate
dephasing strengths. This trend follows the same qualitative pattern
as the residual coherent coefficient
$\overline{h}(\sigma)$ in
Eq.~\eqref{eq:logical_coherent_rotation_coefficient}, which peaks near
$\sigma\approx0.7$ for these parameters.

The Petz map exceeds standard QEC at small $\sigma$, while its
performance decreases more rapidly beyond this regime and falls below
both SRL and standard QEC at larger $\sigma$. SRL tracks the Petz
reference at small $\sigma$ and continues to match or exceed the
baselines across the displayed range.

For the perfect code, standard QEC remains below both SRL and Petz
across the sampled range. This behavior is consistent with a mismatch
between the decoder and the noise model. The minimum-weight decoder
used here treats single-qubit Pauli errors without favoring a
particular direction, making it a natural choice for isotropic
depolarizing noise. The correlated dephasing channel, however, is
strongly biased toward $Z$-type errors, and the decoder is not
adapted to that bias. In contrast, the Petz map and SRL are
constructed from or trained on the dephasing model. The phase-flip
and Steane codes also have separate $X$- and $Z$-type stabilizer
structures, allowing the corresponding error types to be treated
separately.

For the Steane code, the SRL--standard-QEC gap is again non-monotonic
in $\sigma$, resembling the phase-flip result. We do not derive an
analogous closed-form coherent coefficient for the Steane code.
Together, these benchmarks show that SRL can adapt its recovery to
correlated dephasing and remain effective over the investigated range
of noise strengths without retraining.

\subsection{Recovery PTM: coherent mode mixing}

\begin{figure}[htbp]
    \centering
    \begin{subfigure}[b]{0.95\linewidth}
        \centering
        \includegraphics[width=\linewidth]{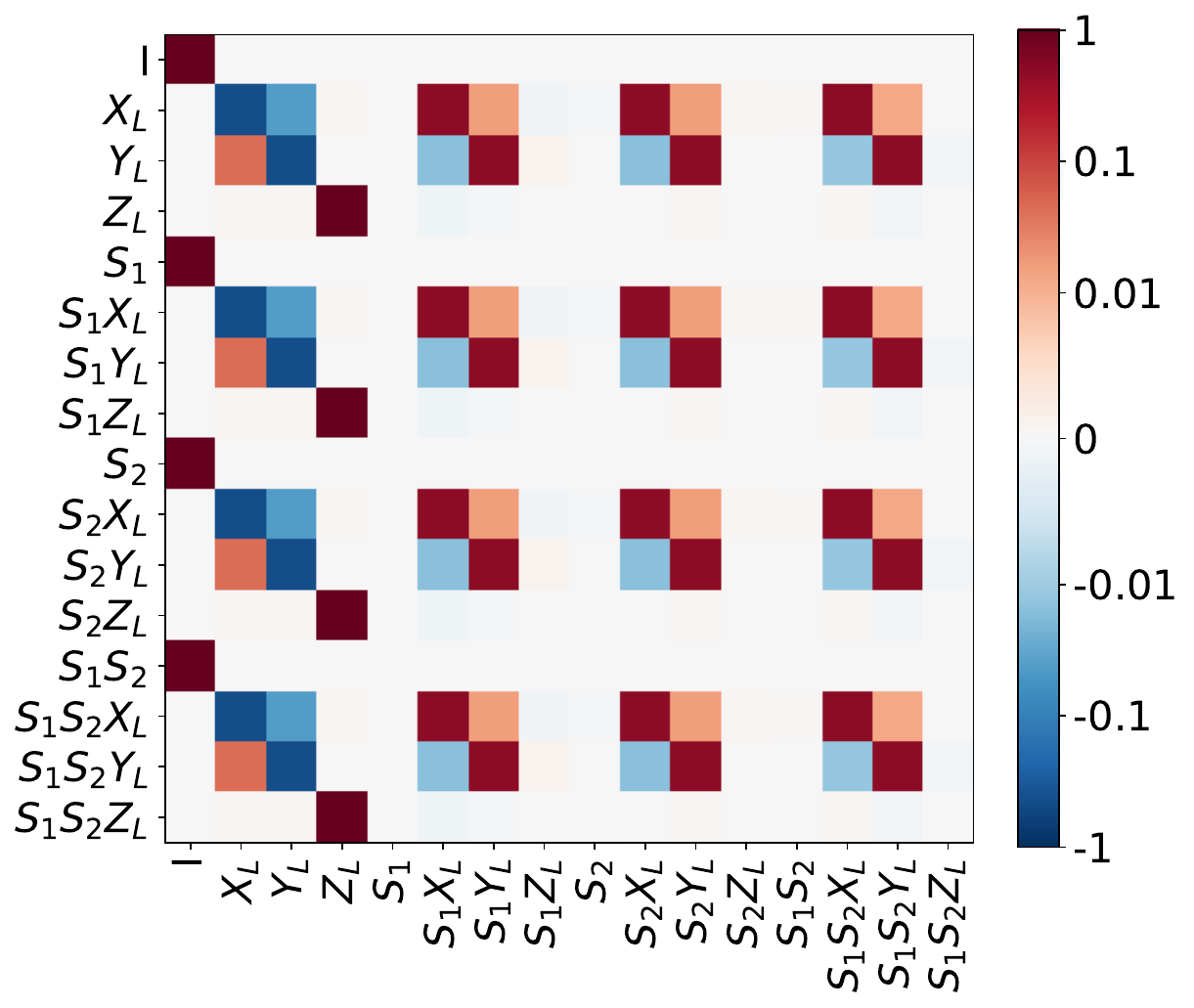}
        \caption{Trained QAE recovery $\mathcal{R}_{\theta}$.}
        \label{fig:phaseflip_dephasing_PTM_qae}
    \end{subfigure}

    \vspace{0.6em}

    \begin{subfigure}[b]{0.95\linewidth}
        \centering
        \includegraphics[width=\linewidth]{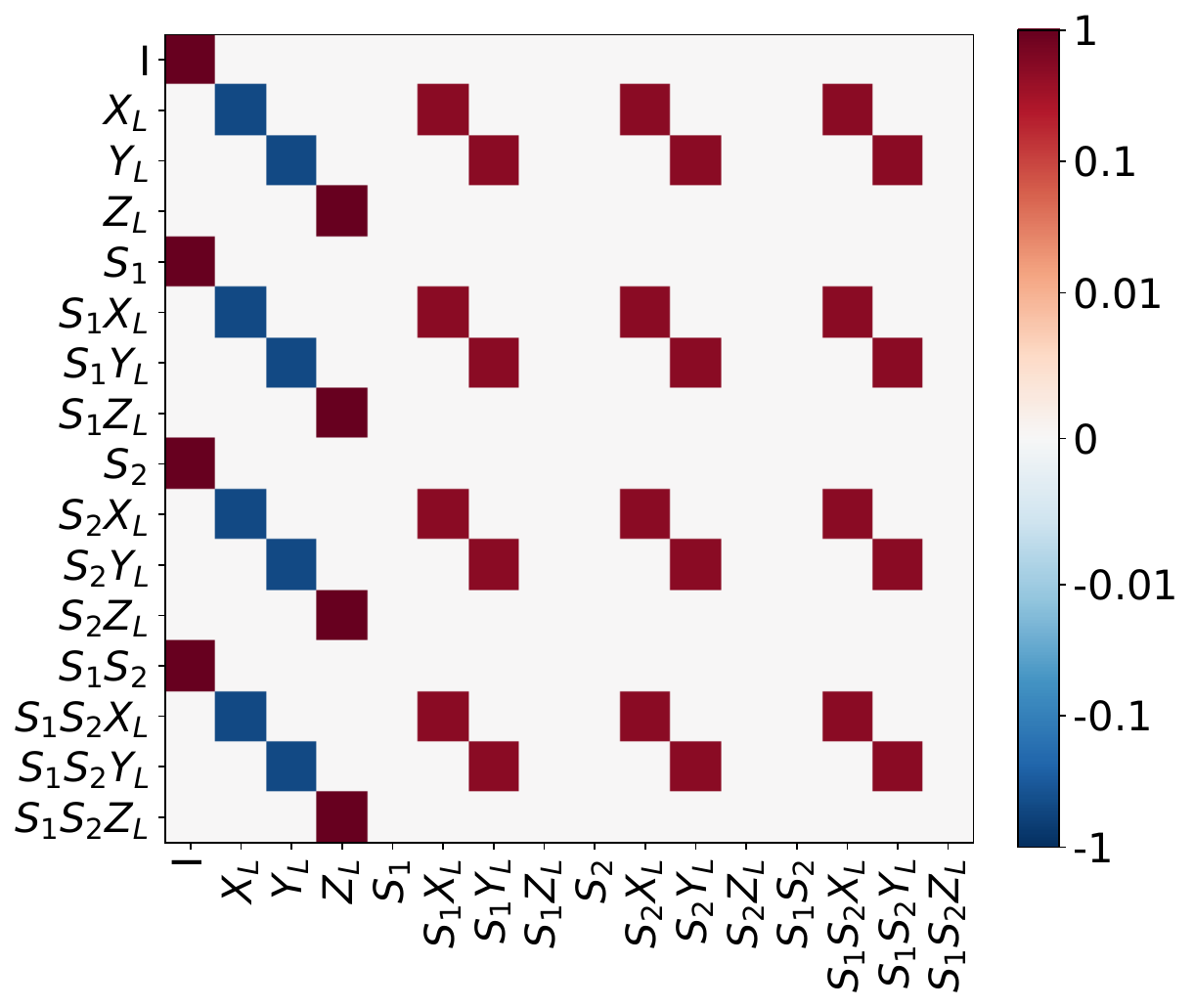}
        \caption{Standard syndrome-based recovery $\mathcal{R}_{\mathrm{QEC}}$.}
        \label{fig:phaseflip_dephasing_PTM_std}
    \end{subfigure}

    \caption{
    Recovery PTMs for the three-qubit phase-flip repetition code under
    the correlated dephasing model used in
    Fig.~\ref{fig:dephasing_vs_sigma_a}, expressed in the shared
    normalizer basis $\mathcal{N}(\mathcal{S})$.
    (a) The trained QAE recovery develops antisymmetric mixing between
    $X_L$ and $Y_L$ components and their stabilizer-coset
    representatives, consistent with a learned compensation of the
    coherent bias.
    (b) The standard-QEC recovery uses fixed Pauli corrections and does
    not introduce the corresponding continuous mode mixing.
    }
    \label{fig:phaseflip_dephasing_PTM}
\end{figure}

To examine the learned recovery in the Pauli representation,
Fig.~\ref{fig:phaseflip_dephasing_PTM} compares the PTMs of the
trained QAE recovery $\mathcal{R}_{\theta}$ and the standard-QEC recovery
$\mathcal{R}_{\mathrm{QEC}}$ for the phase-flip code. The figure shows
the recovery channels themselves, before composition with the noise
channel.

The standard recovery uses fixed Pauli correction operators and
therefore does not introduce continuous $X_L$--$Y_L$ mixing. In
contrast, the trained QAE recovery develops antisymmetric mixing
blocks between the $X_L$ and $Y_L$ components and their corresponding
stabilizer-coset representatives. These blocks show that the learned
channel can rotate the relevant logical Pauli modes, providing the
spectral structure needed to compensate for coherent bias. Their
presence, together with the fidelity results, supports the
interpretation of SRL as a noise-adapted recovery that can address
coherent mode mixing left by the fixed Pauli rule.

\section{Amplitude damping}
\label{sec:ampdamp}

The noise models considered above are either Pauli channels or, in the
case of correlated dephasing, random-unitary channels generated by
coherent $Z$ rotations. We next consider amplitude damping (AD), which
provides a different benchmark for the spectral recovery framework.
Amplitude damping is both non-Pauli and non-unital: it describes energy
relaxation through the decay $|1\rangle\rightarrow|0\rangle$, and its
action cannot be represented as a stochastic mixture of Pauli errors.

The single-qubit amplitude-damping channel with damping probability
$\gamma\in[0,1]$ is
\begin{equation}
\mathcal{E}_{\gamma}(\rho)
=
M_0\rho M_0^\dagger
+
M_1\rho M_1^\dagger,
\label{eq:ad-channel}
\end{equation}
with Kraus operators
\begin{equation}
M_0
=
\begin{pmatrix}
1 & 0 \\
0 & \sqrt{1-\gamma}
\end{pmatrix},
\qquad
M_1
=
\begin{pmatrix}
0 & \sqrt{\gamma} \\
0 & 0
\end{pmatrix}.
\label{eq:ad-kraus}
\end{equation}
Here, $M_1$ describes the decay event, while $M_0$ describes the
corresponding no-jump evolution. Unlike a Pauli channel, the no-jump
operator is not proportional to the identity, so even the no-jump branch
changes the state. For $n$ physical qubits, we apply the channel
independently as $\mathcal{E}_{\gamma}^{\otimes n}$.

The non-unital character of amplitude damping is particularly transparent
in the PTM representation. In the ordered basis
$(I,X,Y,Z)$,
\begin{equation}
K_{\mathrm{AD}}
=
\begin{pmatrix}
1 & 0 & 0 & 0 \\
0 & \sqrt{1-\gamma} & 0 & 0 \\
0 & 0 & \sqrt{1-\gamma} & 0 \\
\gamma & 0 & 0 & 1-\gamma
\end{pmatrix}.
\label{eq:ad-ptm}
\end{equation}
Thus, the transverse components are attenuated by
$\sqrt{1-\gamma}$, while the $Z$ component is attenuated by
$1-\gamma$ and shifted by $\gamma$. The nonzero $(Z,I)$ element is the
signature of non-unitality: the maximally mixed state is not preserved,
and the channel drives the qubit toward the ground state.

\subsection{The LNCY code}

For the amplitude-damping benchmark, we use the four-qubit
$[[4,1,2]]$ code introduced by Leung, Nielsen, Chuang, and Yamamoto
(LNCY)~\cite{Leung1997}. Its logical codewords are
\begin{equation}
\begin{aligned}
|0_L\rangle
&=
\frac{1}{\sqrt{2}}
\left(
|0000\rangle+|1111\rangle
\right),
\\
|1_L\rangle
&=
\frac{1}{\sqrt{2}}
\left(
|0011\rangle+|1100\rangle
\right).
\end{aligned}
\label{eq:lncy-codewords}
\end{equation}

The code space is stabilized by
\begin{equation}
S_1=Z_1Z_2,
\qquad
S_2=Z_3Z_4,
\qquad
S_3=X_1X_2X_3X_4,
\label{eq:lncy-stabs}
\end{equation}
and we choose the logical operators
\begin{equation}
Z_L=Z_1Z_3,
\qquad
X_L=X_3X_4,
\qquad
Y_L=iX_LZ_L.
\label{eq:lncy-logical}
\end{equation}

The LNCY construction is an approximate amplitude-damping code designed
to correct the dominant no-jump and single-jump error processes
\cite{Leung1997}. In particular, it suppresses the state-dependent
no-jump deformation to first order in $\gamma$, giving a recovered-state
fidelity of $1-\mathcal{O}(\gamma^2)$ in the small-$\gamma$ regime.
This makes the LNCY recovery a natural channel-adapted reference for
evaluating SRL.

\subsection{Spectral recovery under amplitude damping}

We train the SRL on the $[[4,1,2]]$ LNCY code using the
amplitude-damping channel and evaluate the resulting recovery across the
investigated range of $\gamma$. As with the previous benchmarks, SRL is
compared against the uncorrected state, standard QEC, and the
Petz recovery map.

\begin{figure}[t]
    \centering
    \includegraphics[width=\columnwidth]{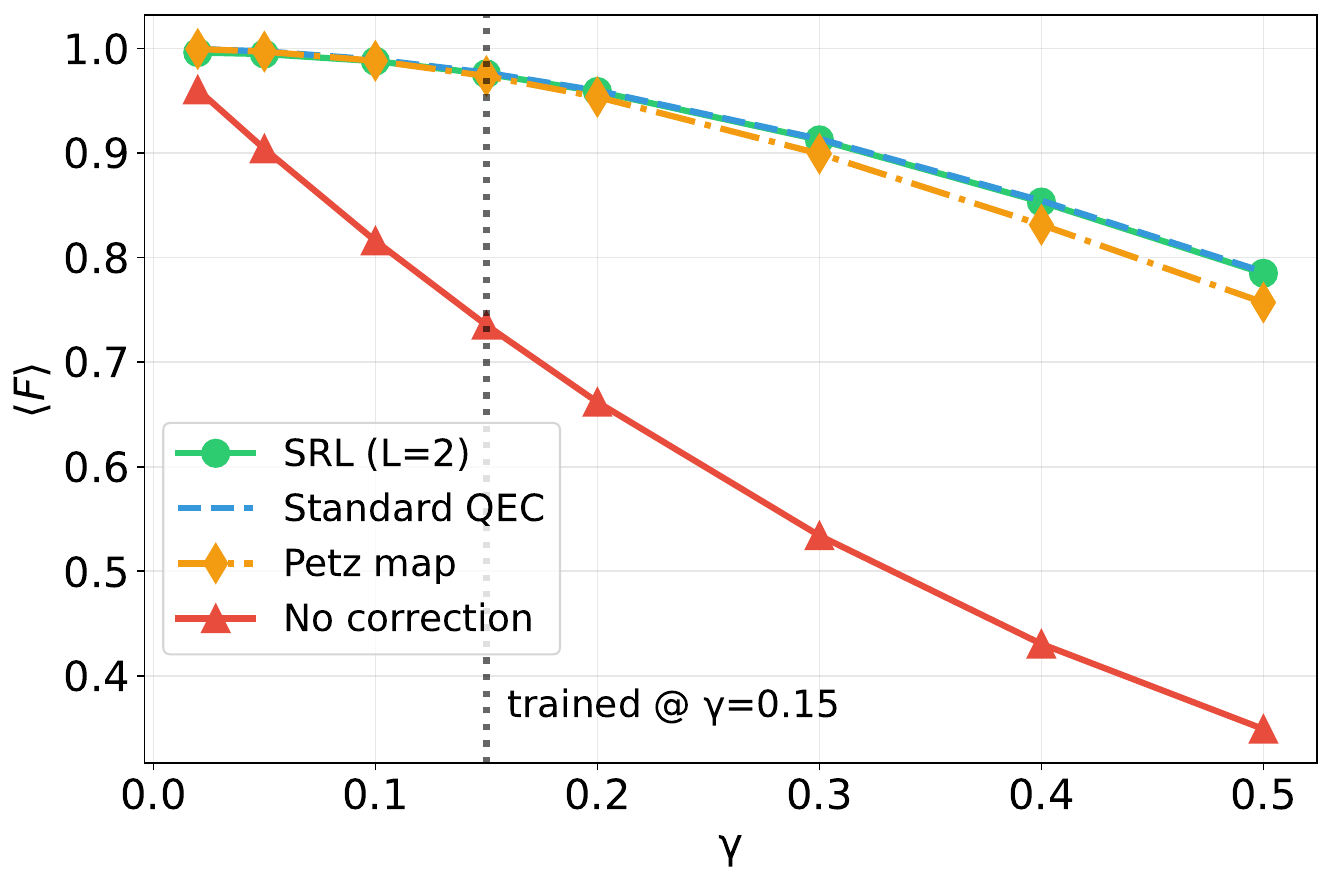}
    \caption{
    Mean recovered-state fidelity as a function of the
    amplitude-damping probability $\gamma$ for the $[[4,1,2]]$ LNCY code. At small $\gamma$, the three recovery
    methods have nearly identical fidelity, while at larger $\gamma$ the
    Petz recovery falls below SRL and standard QEC, whose curves remain
    essentially overlapping over the sampled range.
    }
    \label{fig:ampdamp_fidelity}
\end{figure}

Fig.~\ref{fig:ampdamp_fidelity} shows the average recovered-state
fidelity as a function of the damping probability $\gamma$. SRL closely
tracks the standard QEC across the full sampled range,
including at larger $\gamma$ where the Petz map's fidelity falls below
both. This confirms that the learned recovery generalizes beyond the
Pauli and coherent-rotation noise models considered in
Secs.~\ref{sec:pauli}--\ref{sec:coherent}: despite amplitude damping
being non-Pauli and non-unital, SRL still learns a recovery map that
matches the performance of a code explicitly constructed for this
channel.

\section{Combined noise model}
\label{sec:combined}

\begin{figure*}[t]
    \centering
    \includegraphics[width=\textwidth]{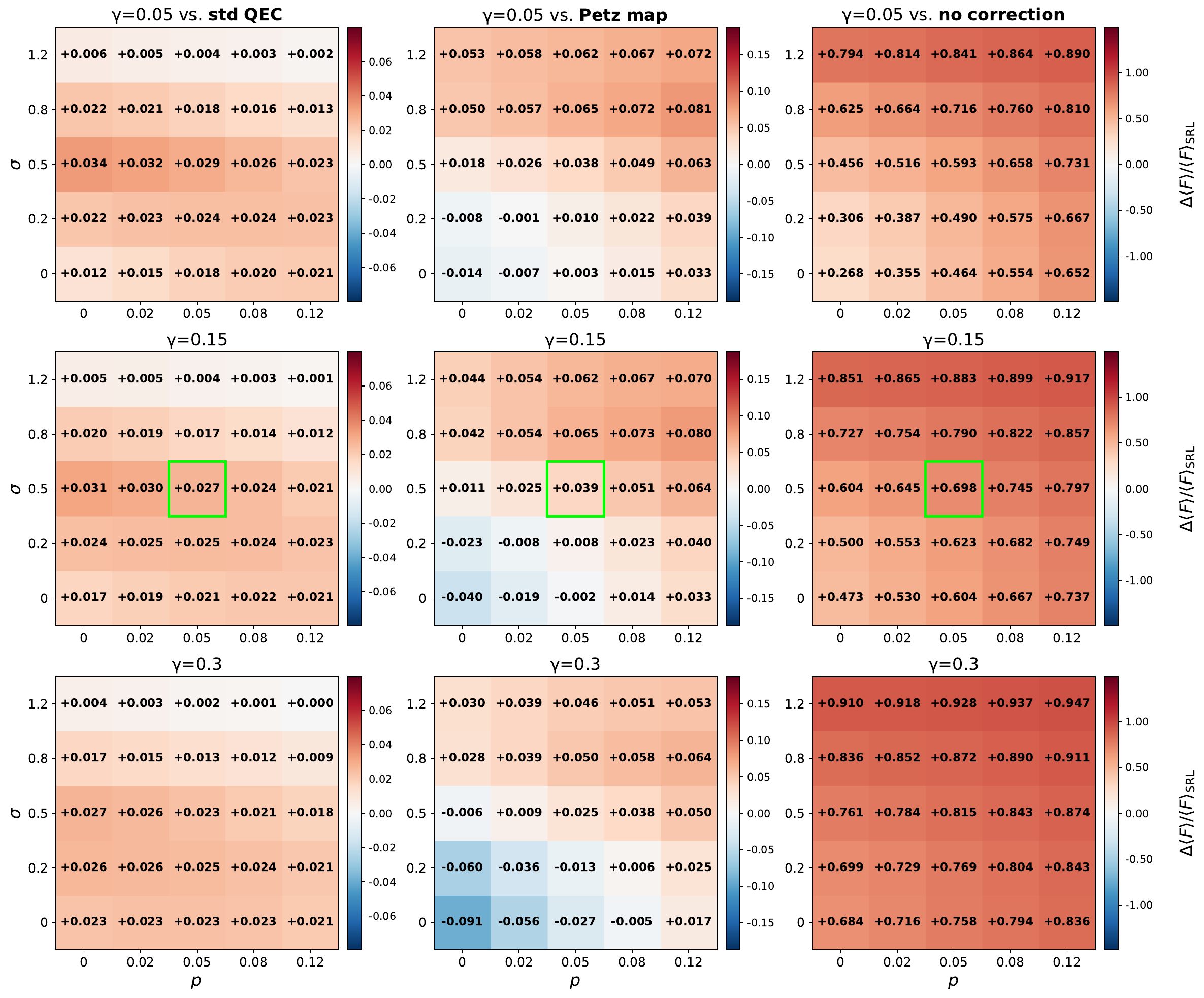}
    \caption{
    Normalized mean fidelity differences
$\Delta\langle F\rangle/\langle F\rangle_{\mathrm{SRL}}$
between SRL and the standard QEC, Petz, and uncorrected baselines for the $[[7,1,3]]$ Steane code under combined depolarizing, correlated Gaussian dephasing, and amplitude-damping noise. Positive values (red) indicate a higher recovered fidelity under the SRL channel. Each row corresponds to one amplitude-damping rate $\gamma$, while the three columns show $\Delta\langle F\rangle/\langle F\rangle_{\mathrm{SRL}}$ relative to standard QEC, Petz, and the uncorrected baseline, respectively, over the investigated combinations of depolarizing rate $p$ and dephasing spread $\sigma$. The SRL recovery is trained at $(p,\sigma,\gamma)=(0.05,0.5,0.15)$ and evaluated across the full parameter grid without retraining; this training point is marked with a green outline in each column.
    }
    \label{fig:combined_heatmap}
\end{figure*}

We next consider a combined noise model consisting of depolarizing
noise, correlated Gaussian dephasing, and amplitude damping. This
benchmark combines the qualitatively different error mechanisms studied
above and tests whether a single learned recovery can mitigate their
simultaneous action. We use the $[[7,1,3]]$ Steane code and vary the
depolarizing rate $p$, dephasing spread $\sigma$, and damping
probability $\gamma$ over the investigated parameter range, at fixed
coherent-dephasing offset $\mu=0.3$ and correlation $\rho_c=0.3$, matching
the values used in Sec.~\ref{sec:coherent}.

The SRL recovery is trained at a single combined noise configuration,
$p=0.05$, $\sigma=0.5$, and $\gamma=0.15$, and is subsequently evaluated
across the full set of sampled parameter combinations without
retraining. Fig.~\ref{fig:combined_heatmap} shows the normalized mean
fidelity difference
$\Delta\langle F\rangle/\langle F\rangle_{\mathrm{SRL}}$
between SRL and the standard QEC, Petz, and uncorrected baselines
over this three-dimensional noise landscape.

Across all sampled combinations of $(p,\sigma,\gamma)$, SRL achieves
higher fidelity than the standard syndrome-based QEC baseline. This
result is notable because the combined channel contains both incoherent
and coherent components and is not represented by a single Pauli error
model. The standard stabilizer recovery used here is not specifically
optimized for the simultaneous action of depolarizing noise, correlated
dephasing, and amplitude damping. More generally, quantum error
correction can be adapted to detailed features of the physical noise,
for example through noise-tailored codes or noise-adapted decoders and
recovery circuits \cite{Darmawan2025,Biswas2024}. Our result instead demonstrates that, without any such noise-specific
redesign, a single fixed code paired with a coherently implemented,
variationally optimized recovery remains advantageous over the
standard syndrome-based baseline across the investigated
combined-noise landscape.

The comparison with the Petz recovery reveals a different behavior.
At the training point $(p,\sigma,\gamma)=(0.05,0.5,0.15)$, SRL achieves
a fidelity of $0.8232$, compared with $0.7909$ for Petz. Away from this
configuration, however, Petz outperforms SRL mainly in the low-$p$,
low-$\sigma$ region, with the fidelity gap generally widening as
$\gamma$ increases. For example, at
$(p,\sigma,\gamma)=(0,0,0.15)$, SRL achieves $0.9333$, whereas Petz
reaches $0.9703$. Here, $\sigma=0$ removes the stochastic spread but
not the dephasing component, because the fixed $\mu=0.3$ leaves a
deterministic collective $Z$ rotation. The Petz advantage in this
region is consistent with its strong performance in the small-error
regimes of the preceding benchmarks. More generally, the result shows
that the relative performance of a single-point-trained recovery can
deteriorate when the deployed balance of depolarizing, dephasing, and
amplitude-damping errors differs from the training configuration.

These results highlight both the strength and the limitation of
single-point training: one recovery improves upon the selected
standard-QEC baseline across the sampled noise combinations, but its
performance relative to Petz can deteriorate as the noise composition
changes. As in noise-adapted decoding, estimates of the physical noise
and its drift can inform the choice of recovery
strategy~\cite{Darmawan2025,Bhardwaj2026}. For SRL, such estimates
could guide the selection of one or several representative training
configurations.

An alternative is to train the recovery directly on quantum hardware. The
spectral loss can in principle be evaluated from hardware measurements
using a fixed set of stabilizer and logical observables
(Sec.~\ref{subsec:measurement_overhead}), allowing the recovery to
adapt to the realized noise without first constructing an explicit
noise model. Direct training nevertheless incurs substantial
measurement and optimization costs. In the hardware demonstration of
Sec.~\ref{sec:hw_demo}, we therefore use a characterized noise model
to train separate recovery circuits offline for different storage
times.

Both approaches retain the same underlying code while adapting the
recovery to the relevant noise conditions. This is complementary to
approaches that instead adapt the encoding itself~\cite{Shao2026}.
The combined-noise benchmark illustrates this division of roles:
the Steane code remains fixed, while the learned recovery is
optimized for a particular noise configuration.
\section{Quantum-memory benchmark with internal gate noise}
\label{sec:memory}

The preceding benchmarks evaluate the learned recovery channel
$\mathcal{R}_\theta$ under noise-free execution. We now investigate
its performance in a quantum-memory protocol, where recovery is
applied between two storage intervals and the gates implementing it
are subject to noise. This setting tests whether the benefit of
mid-storage recovery outweighs its implementation cost.

Following the quantum-memory figure of merit used in
Refs.~\cite{Bermudez2017,Locher2023}, we consider three cases: the
three-qubit phase-flip code under correlated dephasing, and the
five-qubit perfect and seven-qubit Steane codes under depolarizing
noise.

\subsection{Protocol}
\label{sec:memory_protocol}

A logical state is exposed to external noise during the first half of
a storage period, optionally processed by the learned recovery, and
then exposed to a second, statistically independent interval of the
same noise. An ideal standard-QEC recovery is applied at the end:
\begin{equation}
\mathcal{E}_{\rm ext}
\longrightarrow
\mathcal{R}_\theta
\longrightarrow
\mathcal{E}_{\rm ext}
\longrightarrow
\mathcal{R}_{\mathrm{QEC}}.
\label{eq:memory_protocol}
\end{equation}
As in Ref.~\cite{Locher2023}, the duration of the QAE recovery is
assumed to be negligible compared with the storage time. Placing
$\mathcal{R}_\theta$ between the two intervals tests whether it can
prevent errors accumulated in the first interval from combining with
later errors into patterns that the final decoder cannot correct.

\definecolor{noisebrown}{RGB}{222,184,135}

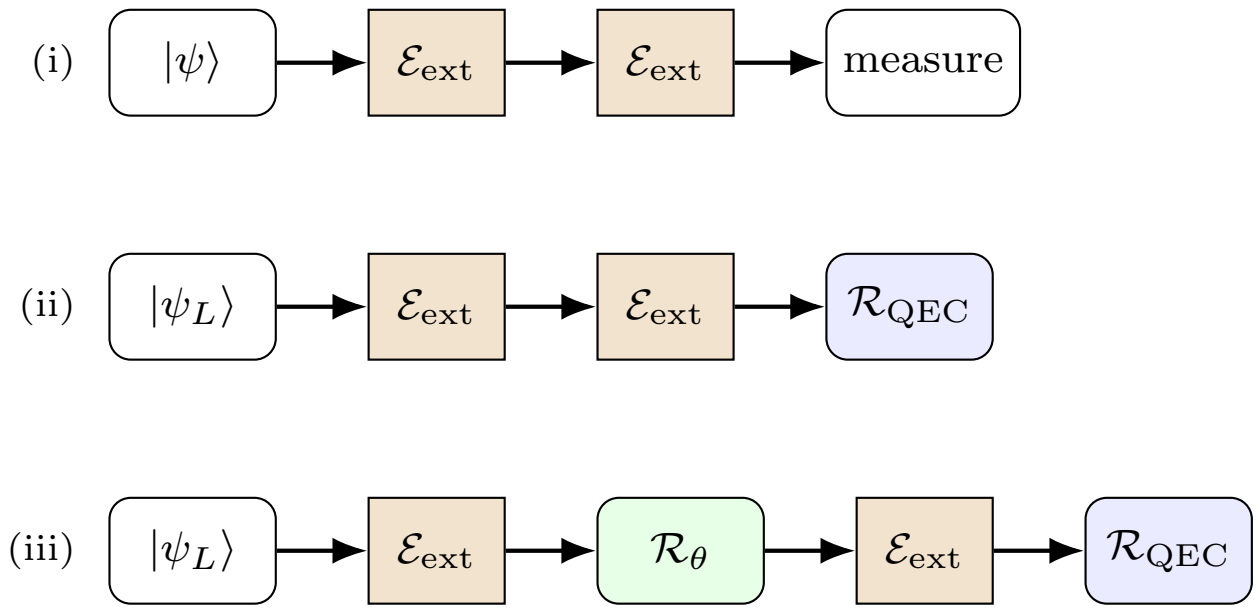
\begin{figure}[t]
    \centering
    \begin{tikzpicture}[
        node distance=6mm,
        box/.style={
            draw, rounded corners, align=center, minimum height=7mm,
            minimum width=11mm, font=\footnotesize
        },
        noise/.style={
            draw, fill=noisebrown!40, align=center, minimum height=7mm,
            minimum width=9mm, font=\footnotesize
        },
        arr/.style={-{Latex}, thick},
        lbl/.style={font=\scriptsize}
    ]

    % Bare physical qubit
    \node[box] (p1) {$|\psi\rangle$};
    \node[noise, right=of p1] (n1a) {$\mathcal{E}_{\rm ext}$};
    \node[noise, right=of n1a] (n1b) {$\mathcal{E}_{\rm ext}$};
    \node[box, right=of n1b] (m1) {measure};
    \draw[arr] (p1)--(n1a);
    \draw[arr] (n1a)--(n1b);
    \draw[arr] (n1b)--(m1);
    \node[lbl, left=1mm of p1] {(i)};

    % Encoded state without mid-storage recovery
    \node[box, below=9mm of p1] (p2) {$|\psi_L\rangle$};
    \node[noise, right=of p2] (n2a) {$\mathcal{E}_{\rm ext}$};
    \node[noise, right=of n2a] (n2b) {$\mathcal{E}_{\rm ext}$};
    \node[box, right=of n2b, fill=blue!8] (r2)
        {$\mathcal{R}_{\mathrm{QEC}}$};
    \draw[arr] (p2)--(n2a);
    \draw[arr] (n2a)--(n2b);
    \draw[arr] (n2b)--(r2);
    \node[lbl, left=1mm of p2] {(ii)};

    % Encoded state with mid-storage SRL recovery
    \node[box, below=9mm of p2] (p3) {$|\psi_L\rangle$};
    \node[noise, right=of p3] (n3a) {$\mathcal{E}_{\rm ext}$};
    \node[box, right=of n3a, fill=green!10] (r3a)
        {$\mathcal{R}_\theta$};
    \node[noise, right=of r3a] (n3b) {$\mathcal{E}_{\rm ext}$};
    \node[box, right=of n3b, fill=blue!8] (r3b)
        {$\mathcal{R}_{\mathrm{QEC}}$};
    \draw[arr] (p3)--(n3a);
    \draw[arr] (n3a)--(r3a);
    \draw[arr] (r3a)--(n3b);
    \draw[arr] (n3b)--(r3b);
    \node[lbl, left=1mm of p3] {(iii)};

    \end{tikzpicture}
    \caption{
    Quantum-memory protocols: (i) a bare physical qubit; (ii) an
    encoded logical qubit without mid-storage recovery; and (iii) an encoded logical
    qubit with the learned recovery $\mathcal{R}_\theta$ between the
    two noise intervals. The final ideal recovery
    $\mathcal{R}_{\mathrm{QEC}}$ is applied to both encoded protocols
    as a common logical-readout convention.
    }
    \label{fig:memory_schematic}
\end{figure}

Fig.~\ref{fig:memory_schematic} illustrates the protocols. The final
$\mathcal{R}_{\mathrm{QEC}}$ is applied to both encoded cases, so that
their comparison isolates the effect of adding
$\mathcal{R}_\theta$ during storage. The bare-qubit protocol provides
an additional reference without encoding.

For an initial pure state $|\psi\rangle$ and output state $\rho$, we
use the state fidelity $F(\psi)=\langle\psi|\rho|\psi\rangle$ and
report its average over the logical Bloch sphere, $\langle F\rangle$.
We compare the bare physical qubit
($\langle F\rangle_{\rm bare}$), the encoded logical qubit without
mid-storage recovery ($\langle F\rangle_{\rm uncorr}$), and the
encoded logical qubit with a QAE recovery between the two intervals
($\langle F\rangle_{\rm QAE}$).

The QAE fidelity depends on the internal gate error rate and the
training condition. We distinguish a noise-free recovery,
$\langle F\rangle_{\rm ideal}$; a recovery trained without internal
noise but executed with internal noise,
$\langle F\rangle_{\rm clean\text{-}tr}$; and a recovery trained and
executed with the internal noise model included,
$\langle F\rangle_{\rm noise\text{-}tr}$. These are the cases of
$\langle F\rangle_{\rm QAE}$ compared below.

We regard mid-storage SRL as beneficial when its fidelity exceeds
both $\langle F\rangle_{\rm bare}$ and
$\langle F\rangle_{\rm uncorr}$. Each recovery is trained at one
external noise strength and evaluated across the sampled range without
retraining. The full fidelity comparisons and training points are
shown in Appendix~\ref{app:memory_grids}.

\subsection{Internal noise and break-even model}
\label{sec:memory_internal_noise}

To model implementation errors, we decompose
$\mathcal{R}_\theta$ into CNOTs and single-qubit rotations using the
standard ABC decomposition
\cite{Barenco1995,NielsenChuang2010}. Near-identity gates are pruned
before decomposition. A single-qubit depolarizing channel of strength
$p_{1q}$ is inserted after each one-qubit gate, and a two-qubit
depolarizing channel of strength $p_{2q}$ after each CNOT, with
$p_{1q}=p_{2q}/10$. The external noise channels and the final
$\mathcal{R}_{\mathrm{QEC}}$ are simulated without implementation
errors.

To describe the effect of internal noise on the noise-free-trained
recovery, we use
\begin{equation}
\langle F\rangle_{\rm QAE}(p_{2q})
\simeq
\frac{1}{2}
+
e^{-C p_{2q}}
\left(\langle F\rangle_{\rm ideal}-\frac12\right),
\label{eq:memory_exponential_law}
\end{equation}
where $C$ is a fitted, circuit-dependent decay constant.
The model is motivated by a pessimistic circuit-survival
picture: if every internal gate error were fatal, the protocol
would retain its noise-free fidelity only when no gate error
occurs. Otherwise, the logical output is assumed to be
maximally mixed, giving a fidelity of $1/2$ with any pure
logical input. In practice, not every internal error completely
destroys the logical information. To account for this, we use
the effective survival factor $e^{-Cp_{2q}}$, with $C$ fitted
to the simulated fidelities. The resulting model interpolates
between the noise-free SRL fidelity
$\langle F\rangle_{\rm ideal}$ and the fully randomized value
$1/2$. The model and its assumptions are discussed in
Appendix~\ref{app:memory_breakeven}.

For a reference fidelity
$\langle F\rangle_{\rm ref}\in
\{\langle F\rangle_{\rm bare},\langle F\rangle_{\rm uncorr}\}$,
equating Eq.~\eqref{eq:memory_exponential_law} to the reference gives
the model-dependent break-even estimate
\begin{equation}
p_{2q}^{\rm crit}
=
\frac{1}{C}
\ln\!\left(
\frac{\langle F\rangle_{\rm ideal}-\tfrac12}
{\langle F\rangle_{\rm ref}-\tfrac12}
\right).
\label{eq:memory_breakeven}
\end{equation}
The derivation, gate counts, and expressions for
$\langle F\rangle_{\rm ideal}$,
$\langle F\rangle_{\rm bare}$, and
$\langle F\rangle_{\rm uncorr}$ used in the break-even
estimate are given in Appendix~\ref{app:memory_breakeven}.

\subsection{Phase diagrams}
\label{sec:memory_phasediagram}

\begin{figure}[!t]
    \centering
    \captionsetup[subfigure]{labelformat=parens,labelsep=none,justification=centering}

    \begin{subfigure}[b]{\columnwidth}
        \centering
        \includegraphics[width=\linewidth,height=0.2\textheight,keepaspectratio]
            {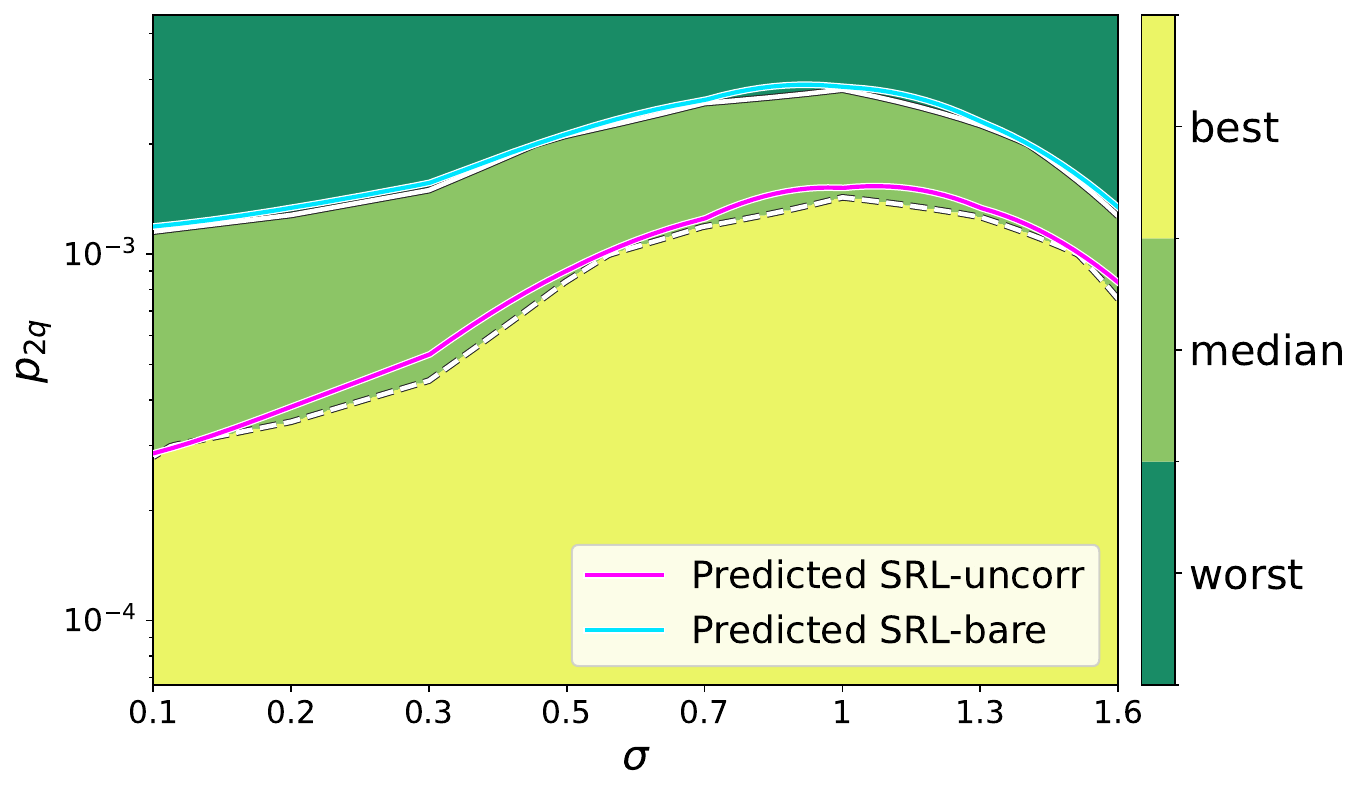}
        \caption{}
        \label{fig:memory_phase_diagram_3}
    \end{subfigure}

    \vspace{0.15em}

    \begin{subfigure}[b]{\columnwidth}
        \centering
        \includegraphics[width=\linewidth,height=0.2\textheight,keepaspectratio]
            {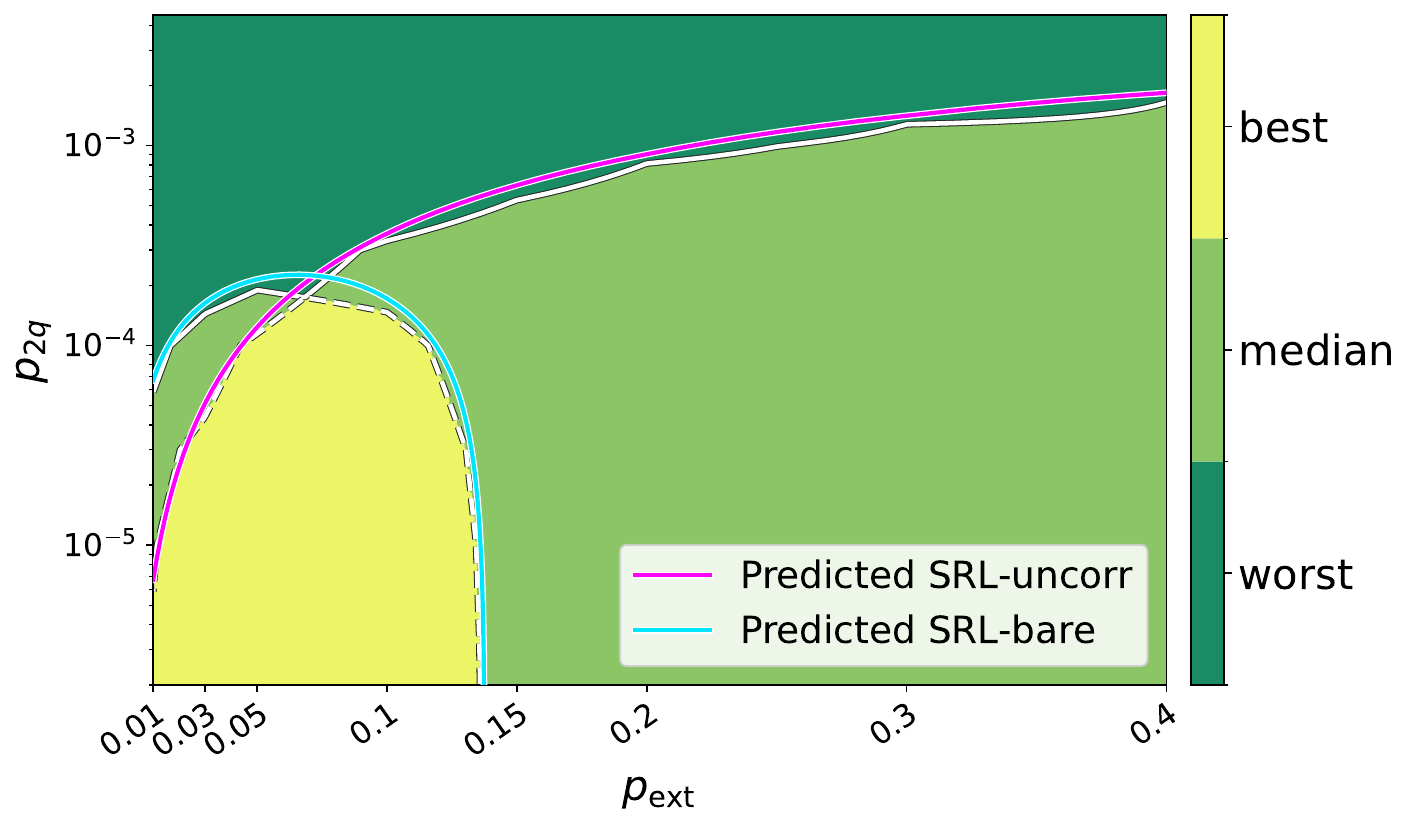}
        \caption{}
        \label{fig:memory_phase_diagram_5}
    \end{subfigure}

    \vspace{0.15em}

    \begin{subfigure}[b]{\columnwidth}
        \centering
        \includegraphics[width=\linewidth,height=0.2\textheight,keepaspectratio]
            {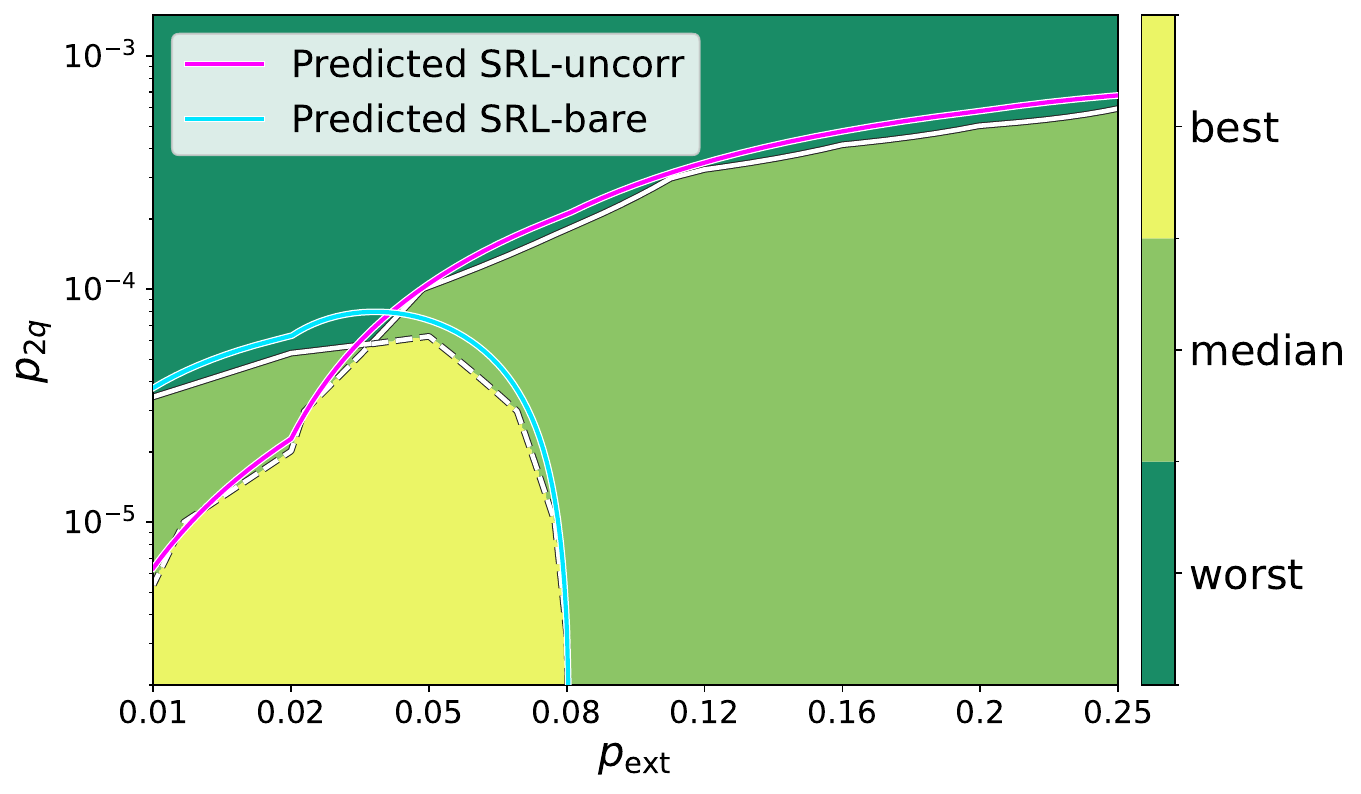}
        \caption{}
        \label{fig:memory_phase_diagram_7}
    \end{subfigure}

    \caption{
    Performance regimes of the noise-free-trained SRL recovery in
    the quantum-memory protocol for (a) the phase-flip code under
    correlated dephasing, (b) the perfect code under depolarizing
    noise, and (c) the Steane code under depolarizing noise. The
    horizontal axis gives the external noise strength, and the
    vertical axis gives the internal two-qubit gate error rate
    $p_{2q}$. The labels ``worst,'' ``median,'' and ``best''
    indicate that SRL performs worse than both baselines, better
    than one baseline, or better than both baselines, respectively.
    Pink and cyan curves show the break-even estimates of
    Eq.~\eqref{eq:memory_breakeven} relative to the uncorrected
    logical qubit and the bare qubit, respectively. The full
    fidelity grids are shown in Appendix~\ref{app:memory_grids}.
    }
    \label{fig:memory_phase_diagrams}
\end{figure}

Fig.~\ref{fig:memory_phase_diagrams} shows phase diagrams of the
performance regimes in which the noise-free-trained recovery
exceeds either or both baselines. The
break-even curves of Eq.~\eqref{eq:memory_breakeven} follow the
simulated performance boundaries across the three benchmarks.

\subsubsection{Phase-flip code under correlated dephasing}
\label{sec:memory_phaseflip}

For the three-qubit phase-flip code, we use the correlated dephasing
model of Sec.~\ref{sec:coherent} with $\mu=0.3$ and $\rho_c=0.3$.
The depth-$2$ QAE is decomposed into $96$ CNOTs and $278$
single-qubit rotations after pruning. Across the sampled values of
$\sigma$, the uncorrected logical qubit exceeds the bare qubit, while
the noise-free SRL recovery exceeds both baselines.

The useful internal-noise range is widest at intermediate dephasing
strengths [Fig.~\ref{fig:memory_phase_diagram_3}]. The fitted decay
constant is $C\approx1.07\times10^2$. The break-even estimate
relative to the uncorrected logical qubit rises from approximately
$3\times10^{-4}$ at $\sigma=0.1$ to approximately
$1.5\times10^{-3}$ near $\sigma=1.0$. At sufficiently large internal
noise, the recovery no longer provides a net benefit.

At small $\sigma$, the fixed mean offset $\mu=0.3$ remains part of
the noise and produces a deterministic collective $Z$ rotation. The
SRL recovery is trained on the complete channel and can therefore
learn to compensate this systematic component as well as the
stochastic dephasing. A separately characterized counter-rotation
could also address the known bias, but would require an additional
control operation; it is not included in the baselines considered
here.

\subsubsection{Perfect code under depolarizing noise}
\label{sec:memory_perfect}

For the five-qubit perfect code, we apply independent
single-qubit depolarizing noise with error probability
$p_{\rm ext}$ per qubit and per storage interval, as defined
in Eq.~\eqref{eq:depolarizing_channel}. The depth-$3$ recovery
contains $360$ CNOTs and $996$ single-qubit rotations after
pruning. The fitted
decay constant is $C\approx3.62\times10^2$.

Fig.~\ref{fig:memory_phase_diagram_5} shows a wedge-shaped region in
which SRL exceeds both baselines. At small $p_{\rm ext}$, the
uncorrected logical qubit is the stronger baseline and sets the more
restrictive break-even condition. The two baselines cross near
$p_{\rm ext}\approx0.07$; beyond this point the bare qubit becomes
the more restrictive reference. The useful region closes near
$p_{\rm ext}\approx0.14$, where even the noise-free SRL recovery falls
below the bare-qubit fidelity.

At small $p_{\rm ext}$, the benefit over the uncorrected logical
qubit is approximately quadratic in the external error probability.
The final decoder already corrects single-qubit errors, so the
mid-storage recovery mainly helps prevent errors from the two
intervals from combining into uncorrectable patterns
(Appendix~\ref{app:mem_depol_benefit}). As the external noise becomes
weaker, this benefit shrinks and the internal gate error rate must
also decrease for SRL to remain useful.

\subsubsection{Steane code under depolarizing noise}
\label{sec:memory_steane}

For the seven-qubit Steane code, we use the same independent
depolarizing noise model, with error probability $p_{\rm ext}$
per qubit and per storage interval. The depth-$3$ recovery
contains $672$ CNOTs and $1808$ single-qubit rotations, with
fitted $C\approx5.98\times10^2$. The uncorrected logical qubit and bare
qubit cross near $p_{\rm ext}\approx0.042$, while the noise-free SRL
recovery falls below the bare qubit above
$p_{\rm ext}\approx0.08$.

The resulting useful region
[Fig.~\ref{fig:memory_phase_diagram_7}] is again wedge-shaped but
narrower than for the perfect code. The break-even estimate relative
to the bare qubit reaches approximately $7\times10^{-5}$ near
$p_{\rm ext}=0.05$ before decreasing toward zero. In these
implementations, the larger Steane recovery circuit introduces more
opportunities for internal errors without a proportionally larger
fidelity benefit. This comparison illustrates the importance of
recovery overhead at fixed code distance.

\subsubsection{Effect of noise-aware training}

Including the internal noise model during training does not
substantially extend the useful range in the investigated examples.
The noise-aware and noise-free-trained recoveries are close where SRL
exceeds both baselines; larger differences appear mainly at internal
error rates where neither recovery remains beneficial
(Appendix~\ref{app:memory_grids}).

Overall, the benchmark shows that the value of mid-storage recovery
depends on both the external noise and the cost of implementing the
recovery. The following section tests this trade-off on hardware,
where circuit duration, device noise, and imperfect noise
characterization must also be considered.
\section{Hardware demonstration on the IBM Heron r3 device}
\label{sec:hw_demo}

The preceding benchmarks establish that SRL can learn effective
recovery channels across a range of simulated noise models,
including combined noise processes characterized by a small number
of physical parameters (Sec.~\ref{sec:combined}). We now test the
approach on a physical device using its intrinsic idle-time noise
rather than an injected noise model. We deploy the three-qubit
phase-flip code, with stabilizers $S_1=X_1X_2$ and $S_2=X_2X_3$
for detecting $Z$-type errors, together with a depth-$L=2$ QAE on
the IBM Heron r3 processor \texttt{ibm\_pittsburgh}~\cite{Qiskit}.

Directly training the recovery circuit on the QPU using
parameter-shift gradients~\cite{Mitarai2018,Schuld2019,Wierichs2022}
is not feasible for the present ansatz. As detailed in
Appendix~\ref{app:hw_cost}, even a conservative estimate using only
six training states requires approximately $5.09\times10^6$
circuit executions and 197 hours of exclusive QPU time for
1024 shots per circuit, before accounting for compilation,
queuing, and job submission overhead. We therefore characterize
the device's idle channel using a bare-qubit probe, fit a continuous
noise model to the measurements, and use the fitted model to train
recovery circuits offline. The resulting fixed circuits are then
deployed without further on-device optimization.

The characterization models correlated dephasing and amplitude
damping. It does not model state-preparation and measurement
(SPAM) errors, crosstalk between qubits, leakage, or shot noise in
the calibration probe. The probe and fitting procedures are
detailed in Appendices~\ref{app:hw_extraction}
and~\ref{app:hw_fit}.

\subsection{Protocol}
\label{sec:hw_protocol}

We compare four protocols with the same total storage time: a
bare, unencoded physical qubit; an encoded logical qubit without
mid-storage recovery (``uncorrected''); an encoded qubit with the
trained QAE recovery during storage (``SRL''); and an encoded
qubit with a hardware-executed syndrome-based recovery during
storage (``standard QEC''). The standard-QEC protocol measures
the two stabilizers and applies the corresponding conditional
correction.

This setup follows the simulated quantum-memory protocol of
Sec.~\ref{sec:memory_protocol}
(Fig.~\ref{fig:memory_schematic}), with two modifications for
hardware. First, the mid-storage operations have finite and
unequal execution times. Second, instead of the exact syndrome
projection used in simulation, standard QEC is implemented as a
dynamic circuit. A single ancilla is reset and measured twice,
first extracting $S_1=X_1X_2$ and then $S_2=X_2X_3$. The two
syndrome bits are stored in a classical register, followed by a
real-time conditional $Z$ correction. This keeps the
standard-QEC circuit at the same four-qubit count as the QAE
circuit, at the cost of two sequential syndrome-extraction rounds
rather than one parallel round using a second ancilla. Whether
this trade-off improves or degrades fidelity is not established
here.

The QAE recovery requires the code register to be reinitialized
while the logical information is held in the ancilla, as described
in Sec.~\ref{sec:qae}. Unlike standard QEC, it does not use
measured syndrome information to select a correction. In all
four protocols, the external noise is generated by programmed
hardware delays; no artificial external noise is injected.

To match the total storage time, each protocol includes a shared
mid-storage block. The QAE channel takes
$21.876\,\mu\mathrm{s}$, compared with $10.092\,\mu\mathrm{s}$
for the standard-QEC block, including its real-time feedback
latency. The shared duration is therefore set to
$\Delta=21.876\,\mu\mathrm{s}$. The standard-QEC block receives
an additional delay, while the bare and uncorrected protocols
receive a delay for the entire mid-storage duration.

The programmed storage delay is divided into two equal intervals
of duration $\tau/2$, before and after the mid-storage block.
The bare-qubit probe used for channel characterization includes
the matched pad, so its effective idle time per interval is
\begin{equation}
t_{\rm eff}=\frac{\tau}{2}+\frac{\Delta}{2}
          =\frac{\tau}{2}+10.938\,\mu\mathrm{s}.
\label{eq:hw_teff}
\end{equation}
Thus, even at $\tau/2=0$, the probe includes the idle time
associated with the matched pad. The timing convention is
described further in Appendix~\ref{app:hw_idle}.

For the three encoded protocols, an ideal majority-vote recovery
is applied as a final software step to the measured outcomes
before computing the fidelity, matching the noise-free
$\mathcal{R}_{\mathrm{QEC}}$ used in the simulated benchmark
(Sec.~\ref{sec:memory}). For standard QEC, this software recovery
is applied in addition to the hardware correction performed during
storage. The bare qubit is evaluated directly from its measurement
outcomes. For every protocol, we report the recovered-state
fidelity averaged over the six input states along the $\pm X$,
$\pm Y$, and $\pm Z$ axes of the corresponding physical or logical
Bloch sphere.

\subsection{Channel characterization and offline training}
\label{sec:hw_training}

\subsubsection{Measurement}

We characterize the device's intrinsic idle channel at the
programmed interval durations
\begin{equation}
\frac{\tau}{2}
\in
\{0,2,4,6,8,12,16,24\}\,\mu\mathrm{s}.
\label{eq:hw_probe_times}
\end{equation}
Each code qubit is probed independently using the states
$|0\rangle$, $|1\rangle$, $|+\rangle$, and $|{+}i\rangle$, as
described in Appendix~\ref{app:hw_extraction}. At each delay,
the measurements are normalized using a reference circuit with
neither the programmed delay nor the matched padding. This
reduces SPAM contributions to the extracted decay.

The probe determines the normalized transverse decay
$\lambda_\perp$, longitudinal decay $\ell_z$, and accumulated
rotation $\omega$. After averaging these quantities over the
three code qubits, we obtain the per-interval parameters
\begin{equation}
\begin{aligned}
\sigma_{\rm eq}
  &=\sqrt{-\ln\lambda_\perp},\\
\gamma_{\rm hw}
  &=1-\sqrt{\ell_z},\\
\sigma_{\rm deph}
  &=\left[
    -\ln\left(
    \frac{\lambda_\perp}{\sqrt{\ell_z}}
    \right)
    \right]^{1/2},\\
\mu_{\rm hw}
  &=\frac{\omega}{2}.
\end{aligned}
\label{eq:hw_inversions}
\end{equation}
Here, $\sigma_{\rm eq}$ attributes the entire transverse decay to
dephasing, whereas $\sigma_{\rm deph}$ accounts for the
contribution of amplitude damping. The nonlinear relations are
applied after averaging the normalized decay factors, rather than
separately to each qubit. The parameters therefore describe an
effective channel reproducing the average decay of the three code
qubits. Their derivation is given in
Appendix~\ref{app:hw_extraction}.

\subsubsection{From measured points to trained recovery circuits}

The parameters extracted independently at the eight delays are
noisy and do not vary monotonically. At $\tau/2=6\,\mu$s, the
measured decay ratios do not give a real solution for
$\sigma_{\rm deph}$ under Eq.~\eqref{eq:hw_inversions}. Rather
than train directly on the raw points, we fit a continuous model
to the sweep and use the fitted parameters for training. The
$\tau/2=6\,\mu$s point is excluded only from the dephasing fit;
its $\gamma_{\rm hw}$ and $\mu_{\rm hw}$ values are retained.

The fit is performed against the probe's effective idle time
$t_{\rm eff}$ and then evaluated at the programmed duration
$\tau/2$ to specify the storage channel used for training.
Consequently, the first five training points,
$\tau/2\leq8\,\mu\mathrm{s}$, lie below the smallest measured
duration $t_{\rm eff}=10.938\,\mu\mathrm{s}$ and are
model-dependent extrapolations. The fit forms, parameters, and
residuals are given in Appendix~\ref{app:hw_fit}; the extracted
values from a representative session and the fitted training
parameters are listed in Table~\ref{tab:hw_calib}.

The single-qubit probe cannot determine the spatial correlation
parameter $\rho_c$, which would require simultaneous measurements
on at least two code qubits. We therefore assume $\rho_c=0.05$
for training at every operating point. This value enters the
classical training model; the four protocols are subsequently
evaluated under the device's actual noise.

Using the fitted parameters $(\mu,\sigma_{\rm deph},\gamma)$
together with the assumed $\rho_c$, we train a separate SRL
recovery circuit for each of the eight operating points in
classical simulation. The resulting circuits are deployed to
hardware as trained, without on-device optimization.

\begin{figure*}[t]
    \centering
    \begin{subfigure}[b]{0.495\linewidth}
        \centering
        \includegraphics[width=\linewidth]{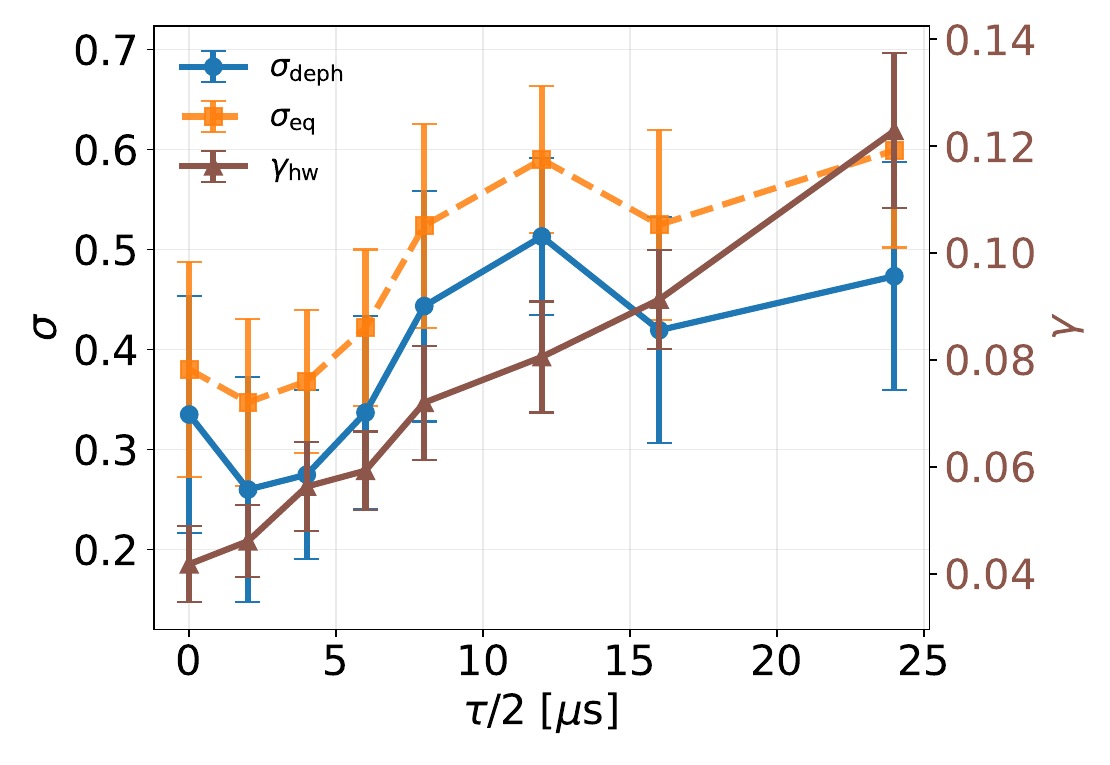}
        \caption{}
        \label{fig:hw_noise}
    \end{subfigure}
    \hfill
    \begin{subfigure}[b]{0.495\linewidth}
        \centering
        \includegraphics[width=\linewidth]{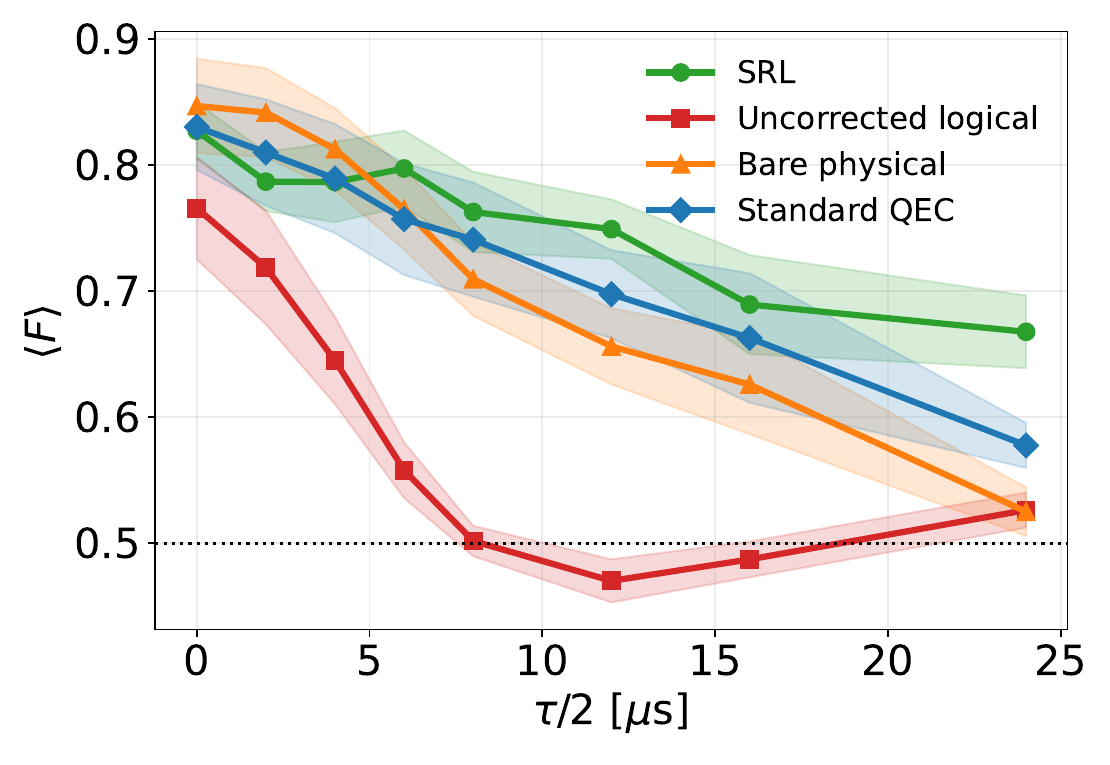}
        \caption{}
        \label{fig:hw_power}
    \end{subfigure}
    \caption{
    Hardware demonstration of the quantum-memory protocol on
    the IBM Heron r3 device (\texttt{ibm\_pittsburgh}).
    (a) Measured $\sigma_{\rm eq}$, $\sigma_{\rm deph}$, and
    $\gamma_{\rm hw}$ as a function of the programmed delay
    $\tau/2$, averaged over ten independent sessions. Error bars
    show one standard deviation across sessions. The probe's
    effective idle per interval is nominally
    $t_{\rm eff}=\tau/2+10.94\,\mu$s
    [Eq.~\eqref{eq:hw_teff}]; the matched pad is remeasured in
    each session and can vary slightly between runs.
    (b) Mean fidelity of the four protocols, averaged over the six
    input states along the Bloch-sphere axes. Curves show the mean
    over the same ten runs, with shaded regions corresponding to
    one standard deviation.
    }
    \label{fig:combined_hw_agg}
\end{figure*}

\subsection{Results}
\label{sec:hw_results}

For each of the eight operating points, we execute the complete
four-protocol benchmark on \texttt{ibm\_pittsburgh} using
$1024$ shots per circuit. The benchmark is repeated over
$10$ independent submissions. Within each submission, the
circuits are randomly reordered to reduce run-order effects from
calibration drift. Fig.~\ref{fig:combined_hw_agg} reports the
mean and standard deviation over the ten runs.

Fig.~\ref{fig:hw_noise} shows the extracted
$\sigma_{\rm eq}$, $\sigma_{\rm deph}$, and $\gamma_{\rm hw}$
plotted against the programmed delay $\tau/2$. The spread across
sessions indicates variation in the characterized channel, so the
single-session model used for training need not match the noise
present during every benchmark run. This mismatch can limit the
deployed recovery's effectiveness.

Both $\sigma_{\rm eq}$ and $\sigma_{\rm deph}$ increase overall
with $\tau/2$, but exhibit two dips rather than a strictly
monotonic trend. The global fit of Sec.~\ref{sec:hw_training}
does not reproduce these dips because the assumed dephasing fit
is monotonically increasing. By contrast, $\gamma_{\rm hw}$
increases monotonically across the sweep, consistent with the
assumed relaxation fit. Throughout the sweep,
$\sigma_{\rm deph}<\sigma_{\rm eq}$, consistent with the nonzero
extracted $\gamma_{\rm hw}$. This indicates that amplitude
damping is a non-negligible component of the idle-time noise.

Fig.~\ref{fig:hw_power} compares the fidelities. At
the shortest sampled delays ($\tau/2\leq4\,\mu$s), the bare
qubit performs best on average, with SRL and standard QEC close
behind and both above the uncorrected logical qubit. In this
regime, relatively little correctable dephasing has accumulated,
so the benefit of recovery can be outweighed by the additional
circuit errors. For SRL, model mismatch may also contribute:
these operating points use training parameters extrapolated below
the measured range.

From $\tau/2=6\,\mu$s onward, SRL has the highest mean fidelity.
From $\tau/2=8\,\mu$s, the ordering of the mean fidelities is
stable over the remainder of the sweep: SRL, followed by standard
QEC, the bare qubit, and the uncorrected logical qubit. The
one-standard-deviation bands of SRL and standard QEC overlap at
several intermediate points and separate more clearly toward the
largest sampled delays. Thus, SRL exceeds the mean fidelity of the
hardware-executed standard-QEC implementation at the longer
sampled delays, despite being trained entirely offline using an
approximate model of the device noise.

The uncorrected logical qubit performs worse on average than the
bare qubit at every sampled point except the last. At
$\tau/2=24\,\mu$s, their fidelities are similar within the
observed run-to-run spread: $0.526\pm0.014$ for the uncorrected
logical qubit and $0.525\pm0.019$ for the bare qubit. The
phase-flip code has a relevant blind spot: a single-qubit
$X$-type error commutes with both stabilizers and therefore
induces an undetectable logical error. The standard-QEC protocol
shares this limitation, but improves on the uncorrected protocol
by correcting detectable dephasing during storage, before errors
from the two intervals can combine into patterns that the final
decoder cannot correct. In the observed data, this benefit is
sufficient for standard QEC to exceed the bare-qubit mean fidelity
from $\tau/2=8\,\mu$s onward.
\section{Discussion and Outlook}
\label{sec:discussion}

This work introduced SRL as a spectral approach to QEC using
PQC-based QAEs. The PTM description of noise and recovery guides
the design of the QAE architecture, while the spectral loss
targets code-space restoration and logical-information
preservation. For CSS codes, the loss requires only three fixed
measurement settings. It also exhibits substantially milder
gradient-variance decay than global fidelity loss over the
investigated repetition-code sizes.

The numerical benchmarks demonstrate recovery across several code
families and noise models. SRL matches standard QEC under Pauli
noise and achieves performance comparable to the specialized
recovery for amplitude damping. Under correlated dephasing and
combined noise, it adapts the recovery to the noise while keeping
the code fixed, outperforming the specified syndrome-based
recovery in the investigated regimes. Recoveries trained at a
single noise strength also remain effective across the sampled
ranges without retraining.

The quantum-memory benchmark shows that mid-storage SRL can
provide a net benefit even when its gates are noisy. The fitted
break-even model makes the trade-off between external noise and
recovery-circuit errors explicit. On the IBM Heron r3 device,
recoveries trained offline from a characterized noise model achieve
higher mean fidelity than the hardware-executed standard-QEC
protocol at the longer sampled storage times.

Several challenges remain for extending these results. The
all-to-all ansatz imposes connectivity and gate-count requirements
that may become costly for larger codes or poorly matched
hardware topologies. Training also becomes more demanding as the
circuit grows; for the present ansatz, direct on-device training
is already prohibitively costly. The simulated codes and the
three-qubit hardware experiment therefore provide small-scale
demonstrations rather than evidence of fault-tolerant scaling.

The hardware results also depend on the quality of the noise model
used for offline training. The present characterization captures
dephasing and amplitude damping but does not include effects such
as SPAM errors, crosstalk, and leakage. Drift between
characterization and deployment can further reduce the match
between the training model and the device.

These observations motivate the development of more
hardware-efficient QAE ansatzes that retain the Pauli-mode
transformations needed for recovery while using device-native
connectivity and fewer gates. More efficient optimization methods,
including shot-efficient approaches such as
SPSA~\cite{Spall1992}, could reduce training cost. Improved noise
characterization, periodically updated calibration, and training
across multiple noise configurations could also make recoveries
more robust to changing device conditions. Extending SRL to larger
codes, including qLDPC codes and codes encoding multiple logical
qubits, would further test the scalability of the architecture and
spectral objective.

More broadly, this work provides a concrete example of how
spectral methods and QML can be combined to address a QEC task.
The underlying perspective extends beyond both QEC and QML: physically meaningful spectral representations can reveal how
quantum information is transformed and guide the design of
operations that preserve or manipulate it. By connecting the
spectral structure of quantum information to the construction of quantum
channels and protocols, this framework may inspire new
approaches to a broader range of problems in quantum information processing.

\FloatBarrier
\begin{acknowledgments}
This work has been supported by the Dieter Schwarz
Foundation through the Fraunhofer Heilbronn Research
and Innovation Center Applied Quantum AI as well as the Ministry of Economic Affairs, Labour, and Tourism BadenWürttemberg within the Competence Center Quantum Computing Baden-Württemberg, as part of which the IBM Heron r3 experiments were conducted. We thank Marc Marfany Andreu for reading the manuscript and providing valuable technical feedback and editorial suggestions. Large language models were used in the preparation of this manuscript
for literature research, technical discussion, theory verification, code prototyping, and editorial assistance in drafting and revising
the text. All results were derived and verified by the authors, who
take full responsibility for the content.
\end{acknowledgments}

\section*{Code Availability}
The code used for the simulations and analysis presented in this work is available from the corresponding author upon reasonable request.

\appendix
% File: sections/14_appendix_ptm.tex
\section{QAE Recovery PTM and Standard QEC Recovery Channel}
\label{app:ptm}

This appendix derives the encoder and decoder PTMs of the QAE recovery
channel, identifies the rank bottleneck imposed by a single ancilla
qubit, derives the ideal standard-QEC recovery channel for the
three-qubit repetition code as a point of comparison, and uses these
results to establish four necessary structural requirements on the
QAE ansatz used throughout this work.

\subsection{QAE recovery as a composition of encoder and decoder}

We consider the $[[3,1,1]]$ repetition code, with a three-qubit code
register $C$ and a single-qubit ancilla register $A$. The ancilla is
initialized in
\begin{equation}
\omega=\ket{0}\!\bra{0}_A,
\end{equation}
while the code register used during decoding is freshly initialized in
\begin{equation}
\pi=\ket{000}\!\bra{000}_C.
\end{equation}
The QAE is defined by a parameterized unitary
$V(\boldsymbol{\theta})$ acting on the combined four-qubit system. The
encoder maps the noisy code state $\rho_{\mathrm{noisy}}$ to the
ancilla according to
\begin{equation}
\mathcal{E}(\rho_{\mathrm{noisy}})
=
\Tr_C
\left[
V
\left(
\rho_{\mathrm{noisy}}\otimes\omega
\right)
V^\dagger
\right],
\label{eq:app-encoder}
\end{equation}
while the decoder maps an ancilla state $\sigma$ back to the code
register according to
\begin{equation}
\rho_{\mathrm{out}}
=
\mathcal{D}(\sigma)
=
\Tr_A
\left[
V^\dagger
\left(
\pi\otimes\sigma
\right)
V
\right].
\label{eq:app-decoder}
\end{equation}
The full recovery channel is therefore
\begin{equation}
\rho_{\mathrm{out}}
=
\mathcal{R}(\rho_{\mathrm{noisy}})
=
(\mathcal{D}\circ\mathcal{E})(\rho_{\mathrm{noisy}}).
\label{eq:app-recovery}
\end{equation}

The encoder therefore performs the coherent recovery and compression
of the noisy input into the ancilla, while the decoder reconstructs
the recovered logical state in the code space.

\subsection{Encoder PTM}

The noisy three-qubit state can be expanded in the Pauli basis
$\mathcal{P}_3=\{I,X,Y,Z\}^{\otimes 3}$ as
\begin{equation}
\rho_{\mathrm{noisy}}
=
\frac{1}{d_C}
\sum_{P\in\mathcal{P}_3}
\hat{\rho}_{\mathrm{noisy}}(P)P,
\qquad
\hat{\rho}_{\mathrm{noisy}}(P)
=
\Tr[P\rho_{\mathrm{noisy}}],
\end{equation}
where $d_C=8$. The encoder PTM $E_{aP}$ maps the $64$ code-space
Pauli coefficients to the four ancilla coefficients:
\begin{equation}
\left\langle\sigma_a\right\rangle_{\mathcal{E}(\rho_{\mathrm{noisy}})}
=
\sum_{P\in\mathcal{P}_3}
E_{aP}\hat{\rho}_{\mathrm{noisy}}(P),
\end{equation}
with
\begin{equation}
E_{aP}
=
\frac{1}{d_C}
\Tr
\left[
\sigma_a\mathcal{E}(P)
\right],
\label{eq:app-encoder-ptm}
\end{equation}
where $a\in\{I,X,Y,Z\}$ and $\sigma_a$ denotes the corresponding
single-qubit Pauli operator on the ancilla ($\sigma_I=I$).

Substituting the encoder definition gives
\begin{equation}
E_{aP}
=
\frac{1}{d_C}
\Tr_{CA}
\left[
(I_C\otimes\sigma_a)
V(P\otimes\omega)V^\dagger
\right].
\end{equation}
Using cyclicity of the trace,
\begin{equation}
E_{aP}
=
\frac{1}{d_C}
\Tr_{CA}
\left[
\widetilde{\sigma}_a
(P\otimes\omega)
\right],
\label{eq:app-encoder-heisenberg}
\end{equation}
where
\begin{equation}
\widetilde{\sigma}_a
=
V^\dagger
(I_C\otimes\sigma_a)
V
\label{eq:app-backprop}
\end{equation}
is the back-propagated ancilla observable.

We expand $\widetilde{\sigma}_a$ in the full four-qubit Pauli basis:
\begin{equation}
\widetilde{\sigma}_a
=
\sum_{R\in\mathcal{P}_3}
\sum_{b\in\{I,X,Y,Z\}}
A^{(a)}_{R,b}
(R\otimes\sigma_b),
\end{equation}
where
\begin{equation}
A^{(a)}_{R,b}
=
\frac{1}{16}
\Tr_{CA}
\left[
(R\otimes\sigma_b)
\widetilde{\sigma}_a
\right].
\end{equation}
Substitution into Eq.~\eqref{eq:app-encoder-heisenberg} gives
\begin{align}
E_{aP}
&=
\frac{1}{d_C}
\sum_{R,b}
A^{(a)}_{R,b}
\Tr_{CA}
\left[
(R\otimes\sigma_b)
(P\otimes\omega)
\right]
\nonumber\\
&=
\frac{1}{d_C}
\sum_{R,b}
A^{(a)}_{R,b}
\Tr_C[RP]
\Tr_A[\sigma_b\omega].
\end{align}
The orthogonality of the Pauli basis gives
\begin{equation}
\Tr_C[RP]
=
d_C\delta_{R,P}.
\end{equation}
Furthermore,
\begin{equation}
\omega
=
\ket{0}\!\bra{0}
=
\frac{1}{2}(I+Z),
\end{equation}
so that
\begin{equation}
\Tr_A[\sigma_b\omega]
=
\langle0|\sigma_b|0\rangle
=
\begin{cases}
1, & b=I,Z,\\
0, & b=X,Y.
\end{cases}
\end{equation}
Consequently,
\begin{equation}
E_{aP}
=
A^{(a)}_{P,I}
+
A^{(a)}_{P,Z}.
\label{eq:app-encoder-selection}
\end{equation}

Thus, the encoder coefficient $E_{aP}$ can be nonzero only if the
back-propagated ancilla observable $\widetilde{\sigma}_a$ contains the
corresponding code Pauli $P$, tensored with either $I_A$ or $Z_A$. The
weight of the Pauli strings appearing in $\widetilde{\sigma}_a$
therefore determines which components of the noisy spectrum can be
accessed by the ancilla.

\subsection{Decoder PTM}

The decoder PTM $D_{Qa}$ maps the four ancilla coefficients back to the
$64$ code-space coefficients:
\begin{equation}
D_{Qa}
=
\frac{1}{d_A}
\Tr
\left[
Q\mathcal{D}(\sigma_a)
\right],
\label{eq:app-decoder-ptm}
\end{equation}
where $d_A=2$.

Substituting Eq.~\eqref{eq:app-decoder} gives
\begin{align}
D_{Qa}
&=
\frac{1}{d_A}
\Tr_{CA}
\left[
(Q\otimes I_A)
V^\dagger
(\pi\otimes\sigma_a)
V
\right]
\nonumber\\
&=
\frac{1}{d_A}
\Tr_{CA}
\left[
V(Q\otimes I_A)V^\dagger
(\pi\otimes\sigma_a)
\right].
\end{align}
Defining the forward-propagated code observable
\begin{equation}
\widehat{Q}
=
V(Q\otimes I_A)V^\dagger,
\end{equation}
and expanding it in the Pauli basis,
\begin{equation}
\widehat{Q}
=
\sum_{R\in\mathcal{P}_3}
\sum_{b\in\{I,X,Y,Z\}}
B^{(Q)}_{R,b}
(R\otimes\sigma_b),
\end{equation}
we obtain
\begin{equation}
D_{Qa}
=
\frac{1}{d_A}
\sum_{R,b}
B^{(Q)}_{R,b}
\Tr_C[R\pi]
\Tr_A[\sigma_b\sigma_a].
\end{equation}
The ancilla trace gives
\begin{equation}
\Tr_A[\sigma_b\sigma_a]
=
2\delta_{b,a},
\end{equation}
while
\begin{equation}
\Tr_C[R\pi]
=
\langle000|R|000\rangle.
\end{equation}
This matrix element is nonzero only when $R$ consists entirely of $I$
and $Z$ operators. Defining
\begin{equation}
\mathcal{Z}
=
\{I,Z\}^{\otimes3},
\end{equation}
we therefore obtain
\begin{equation}
D_{Qa}
=
\sum_{R\in\mathcal{Z}}
B^{(Q)}_{R,a}.
\label{eq:app-decoder-selection}
\end{equation}

The decoder therefore writes the ancilla information back onto those
code-space Pauli components that have support compatible with the
initialized state $\ket{000}$.

\subsection{Combined recovery PTM and the rank bottleneck}

The full recovery PTM acts according to
\begin{equation}
\hat{\rho}_{\mathrm{out}}(Q)
=
\sum_{P\in\mathcal{P}_3}
K_{QP}\hat{\rho}_{\mathrm{noisy}}(P),
\qquad Q\in\mathcal{P}_3.
\end{equation}
It is the composition
\begin{equation}
K=DE,
\end{equation}
or explicitly
\begin{equation}
K_{QP}
=
\sum_{a\in\{I,X,Y,Z\}}
D_{Qa}E_{aP}.
\label{eq:app-combined-ptm}
\end{equation}

The QAE maps the $64$ noisy Pauli coefficients through the
four-dimensional state space of a single ancilla qubit before
reconstructing the output spectrum. Consequently,
\begin{equation}
\operatorname{rank}(K)\leq4.
\end{equation}

The identity component is fixed by trace preservation. In particular,
\begin{equation}
\hat{\rho}_{\mathrm{noisy}}(I)
=
\hat{\rho}_{\mathrm{out}}(I)
=
1,
\end{equation}
so the first row of the PTM is fixed to
\begin{equation}
K_{I,P}
=
\begin{cases}
1, & P=I,\\
0, & P\neq I.
\end{cases}
\end{equation}
Removing the identity row and column gives the traceless block $K'$,
which acts on the $63$ informative Pauli components.

The traceless subspace of a single ancilla qubit is three-dimensional,
corresponding to its Bloch-vector components $X$, $Y$, and $Z$.
Therefore,
\begin{equation}
\operatorname{rank}(K')\leq3.
\label{eq:app-rank}
\end{equation}
The traceless block can be written explicitly as
\begin{equation}
K'
=
\sum_{a\in\{X,Y,Z\}}
\mathbf{d}_a\mathbf{e}_a^{T},
\end{equation}
where
\begin{equation}
(\mathbf{e}_a)_P=E_{aP},
\qquad
(\mathbf{d}_a)_Q=D_{Qa}.
\end{equation}
Thus, the encoder determines which combinations of noisy Pauli
coefficients are written into the ancilla Bloch vector, while the
decoder determines how those three ancilla components are reconstructed
in the code space.

For a single logical qubit, the three components of the logical Bloch
vector,
$\langle X_L\rangle$, $\langle Y_L\rangle$, and $\langle Z_L\rangle$,
are precisely the three informative degrees of freedom. A single
ancilla qubit therefore provides the minimum-dimensional intermediate
space required to represent the logical state.

\subsection{The ideal standard-QEC recovery channel}

To identify the spectral structure that the QAE must reproduce, we
derive the ideal standard-QEC recovery channel for the $[[3,1,1]]$
repetition code. Choose the stabilizer generators
\begin{equation}
S_1=Z_1Z_2,
\qquad
S_2=Z_2Z_3.
\end{equation}
The projector onto their simultaneous $+1$ eigenspace is
\begin{equation}
\Pi_{\mathrm{code}}
=
\frac{1}{4}
(I+S_1)(I+S_2).
\end{equation}

For a syndrome $s=(s_1,s_2)$, with
$s_1,s_2\in\{+1,-1\}$, define the corresponding syndrome projector as
\begin{equation}
\Pi_s
=
\frac{1}{4}
(I+s_1S_1)(I+s_2S_2).
\end{equation}
The associated minimum-weight correction is
\begin{equation}
R_s
=
\begin{cases}
I,   & (s_1,s_2)=(+1,+1),\\
X_1, & (s_1,s_2)=(-1,+1),\\
X_2, & (s_1,s_2)=(-1,-1),\\
X_3, & (s_1,s_2)=(+1,-1).
\end{cases}
\end{equation}
With these definitions, the standard recovery channel acts on the noisy
state according to
\begin{equation}
\mathcal{R}_{\mathrm{QEC}}(\rho_{\mathrm{noisy}})
=
\sum_s
R_s\Pi_s\rho_{\mathrm{noisy}}\Pi_sR_s^\dagger.
\label{eq:app-standard-qec}
\end{equation}

It is sufficient to consider Pauli operators
$P\in\mathcal{N}(S)$. If $P\notin\mathcal{N}(S)$, it anticommutes with
at least one stabilizer and therefore maps each syndrome sector to an
orthogonal syndrome sector. In that case,
\begin{equation}
\Pi_sP\Pi_s=0
\end{equation}
for every $s$, so
$\mathcal{R}_{\mathrm{QEC}}(P)=0$. The corresponding PTM column
therefore vanishes. Only normalizer components can contribute to the
recovered stabilizer and logical expectation values.

Now consider a Pauli operator $P\in\mathcal{N}(S)$. Since $P$ commutes
with both stabilizers, it commutes with every syndrome projector:
\begin{equation}
[P,\Pi_s]=0.
\end{equation}
Hence,
\begin{equation}
\Pi_sP\Pi_s
=
P\Pi_s.
\end{equation}
Furthermore, since Pauli operators either commute or anticommute,
\begin{equation}
R_sPR_s^\dagger
=
\epsilon_{s,P}P,
\qquad
\epsilon_{s,P}\in\{+1,-1\}.
\end{equation}
Substituting $P$ into Eq.~\eqref{eq:app-standard-qec},
\begin{align}
\mathcal{R}_{\mathrm{QEC}}(P)
&=
\sum_s
R_sP\Pi_sR_s^\dagger
\nonumber\\
&=
\sum_s
(R_sPR_s^\dagger)
(R_s\Pi_sR_s^\dagger)
\nonumber\\
&=
\sum_s
\epsilon_{s,P}P
(R_s\Pi_sR_s^\dagger).
\end{align}
By construction, the correction $R_s$ maps each syndrome sector back
to the code space, giving
\begin{equation}
R_s\Pi_sR_s^\dagger
=
\Pi_{\mathrm{code}}.
\end{equation}
Therefore,
\begin{equation}
\mathcal{R}_{\mathrm{QEC}}(P)
=
\left(
\sum_s\epsilon_{s,P}
\right)
P\Pi_{\mathrm{code}}.
\label{eq:app-recovery-normalizer}
\end{equation}

Expanding the code projector gives
\begin{equation}
P\Pi_{\mathrm{code}}
=
\frac{1}{4}
\left(
P+PS_1+PS_2+PS_1S_2
\right).
\label{eq:app-coset}
\end{equation}
Thus, the recovered Pauli component is distributed over the stabilizer
coset of $P$. In particular, the output Pauli index $Q$ in the recovery
PTM
\begin{equation}
K_{Q,P}
=
\frac{1}{8}
\Tr\!\left[
Q\,\mathcal{R}_{\mathrm{QEC}}(P)
\right]
\label{eq:app-standard-qec-ptm}
\end{equation}
can be nonzero only when $Q$ belongs to the same stabilizer coset as
$P$. For any such unsigned Pauli $Q$, exactly one of the four terms in
Eq.~\eqref{eq:app-coset} equals either $Q$ or $-Q$. By Pauli
orthogonality, this is the only term with a nonzero trace. If the coset
is written using its signed representatives, the corresponding
coefficient is therefore
\begin{equation}
K_{Q,P}
=
\frac{1}{4}
\sum_s\epsilon_{s,P}.
\label{eq:app-coset-coefficient}
\end{equation}

\subsection{Logical $Z_L$ recovery and Pauli weights}

For the logical operator
\begin{equation}
Z_L=Z_1Z_2Z_3,
\end{equation}
the corresponding stabilizer coset is
\begin{equation}
\left\{
Z_1Z_2Z_3,\,
Z_3,\,
Z_1,\,
Z_2
\right\}.
\end{equation}

For $Z_1Z_2Z_3$, the operator anticommutes with all three corrections $X_i$.
The corresponding values of the previously defined
$\epsilon_{s,P}$ are therefore
\begin{equation}
\{+,-,-,-\},
\end{equation}
whose sum is $-2$. Hence, for the output $Z_L$,
\begin{equation}
K_{Z_L,Z_1Z_2Z_3}=-\frac{1}{2}.
\end{equation}

For $Z_3$, only $X_3$ anticommutes, giving
\begin{equation}
\{+,+,+,-\},
\end{equation}
and therefore
\begin{equation}
K_{Z_L,Z_3}=+\frac{1}{2}.
\end{equation}
Similarly,
\begin{equation}
K_{Z_L,Z_1}=+\frac{1}{2},
\qquad
K_{Z_L,Z_2}=+\frac{1}{2}.
\end{equation}

The restricted PTM row for the output $Z_L$, in the ordered input
basis $(Z_1Z_2Z_3,Z_3,Z_1,Z_2)$, is therefore
\begin{equation}
\mathbf{k}_{Z_L}
=
\left(
-\frac{1}{2},
\frac{1}{2},
\frac{1}{2},
\frac{1}{2}
\right).
\end{equation}
The recovered logical expectation value is
\begin{equation}
\boxed{
\langle Z_L\rangle_{\rho_{\mathrm{out}}}
=
\frac{1}{2}
\langle -Z_1Z_2Z_3
+ Z_3
+Z_1
+ Z_2\rangle_{\rho_{\mathrm{noisy}}}.
}
\label{eq:app-zl-recovery}
\end{equation}

The Pauli operators entering this expression have weights $3,1,1,1$.
Thus, recovery of $Z_L$ requires access to both weight-3 and weight-1
Pauli components.

\subsection{Logical $X_L$ recovery and Pauli weights}

For
\begin{equation}
X_L=X_1X_2X_3,
\end{equation}
the corresponding signed stabilizer coset is
\begin{equation}
\left\{
X_1X_2X_3,\,
-Y_1Y_2X_3,\,
-X_1Y_2Y_3,\,
-Y_1X_2Y_3
\right\}.
\end{equation}

The operator $X_1X_2X_3$ commutes with all three correction operators, giving
\begin{equation}
\{+,+,+,+\},
\end{equation}
with sum $+4$. Hence,
\begin{equation}
K_{X_L,X_1X_2X_3}=+1.
\end{equation}

The other three signed representatives each anticommute with two of
the three correction operators. Their sign sums therefore vanish:
\begin{align}
K_{X_L,-Y_1Y_2X_3}&=0,\\
K_{X_L,-X_1Y_2Y_3}&=0,\\
K_{X_L,-Y_1X_2Y_3}&=0.
\end{align}

The restricted PTM row for the output $X_L$, in the ordered signed
input basis $(X_1X_2X_3,-Y_1Y_2X_3,-X_1Y_2Y_3,-Y_1X_2Y_3)$, is therefore
\begin{equation}
\mathbf{k}_{X_L}
=
(1,0,0,0),
\end{equation}
and hence
\begin{equation}
\boxed{
\langle X_L\rangle_{\rho_{\mathrm{out}}}
=
\langle X_1X_2X_3\rangle_{\rho_{\mathrm{noisy}}}.
}
\label{eq:app-xl-recovery}
\end{equation}

The $X_L$ recovery therefore requires access to a single full-support,
weight-3 Pauli component, namely $X_1X_2X_3$.

\subsection{Logical $Y_L$ recovery and Pauli weights}

For
\begin{equation}
Y_L=Y_1Y_2Y_3,
\end{equation}
the corresponding signed stabilizer coset is
\begin{equation}
\left\{
Y_1Y_2Y_3,\,
-X_1X_2Y_3,\,
-Y_1X_2X_3,\,
-X_1Y_2X_3
\right\}.
\end{equation}

The operator $Y_1Y_2Y_3$ anticommutes with all three correction operators.
The corresponding values of $\epsilon_{s,P}$ are therefore
\begin{equation}
\{+,-,-,-\},
\end{equation}
with sum $-2$. Thus,
\begin{equation}
K_{Y_L,Y_1Y_2Y_3}
=
-\frac{1}{2}.
\end{equation}

For the signed representative $-X_1X_2Y_3$, only $X_3$ anticommutes, giving
\begin{equation}
\{+,+,+,-\},
\end{equation}
and hence
\begin{equation}
K_{Y_L,-X_1X_2Y_3}
=
+\frac{1}{2}.
\end{equation}
Similarly,
\begin{equation}
K_{Y_L,-Y_1X_2X_3}
=
+\frac{1}{2},
\qquad
K_{Y_L,-X_1Y_2X_3}
=
+\frac{1}{2}.
\end{equation}

The restricted PTM row for the output $Y_L$, in the ordered signed
input basis $(Y_1Y_2Y_3,-X_1X_2Y_3,-Y_1X_2X_3,-X_1Y_2X_3)$, is therefore
\begin{equation}
\mathbf{k}_{Y_L}
=
\left(
-\frac{1}{2},
\frac{1}{2},
\frac{1}{2},
\frac{1}{2}
\right).
\end{equation}
Since the last three signed representatives carry explicit minus
signs, the recovered logical expectation value in the unsigned Pauli
basis is
\begin{equation}
\boxed{
\begin{aligned}
\langle Y_L\rangle_{\rho_{\mathrm{out}}}
=
-\frac{1}{2}\,\Bigl\langle\;
& Y_1Y_2Y_3 + X_1X_2Y_3 \\
& + Y_1X_2X_3 + X_1Y_2X_3
\Bigr\rangle_{\rho_{\mathrm{noisy}}}.
\end{aligned}
}
\label{eq:app-yl-recovery}
\end{equation}

All four Pauli operators entering this expression have weight $3$.
Hence, recovery of $Y_L$ requires access to the four full-support,
weight-3 Pauli components appearing in its stabilizer coset.

\subsection{Conclusion: the need for high-weight support}

The three logical recovery relations,
Eqs.~\eqref{eq:app-zl-recovery}, \eqref{eq:app-xl-recovery}, and \eqref{eq:app-yl-recovery},
show that the ancilla must encode combinations of high-weight Pauli
components. In particular, the $X_L$ and $Y_L$ recovery relations
involve exclusively weight-3 Pauli operators, while the $Z_L$ relation
involves the weight-3 operator $Z_1Z_2Z_3$ together with three weight-1
operators.

The encoder therefore has to map the weight-1 ancilla observable
$\sigma_a$ into back-propagated observables containing weight-3 Pauli
strings on the code register. If the ansatz cannot generate such
high-weight Pauli components in
\begin{equation}
\widetilde{\sigma}_a
=
V^\dagger(I_C\otimes\sigma_a)V,
\end{equation}
then the corresponding encoder coefficients $E_{aP}$ vanish and the
logical $X_L$ and $Y_L$ components become inaccessible to the ancilla.
High-weight Pauli support is therefore a necessary structural property
of the QAE ansatz.

\subsection{Requirement 1: Non-unitality and stabilizer restoration}

\textbf{Requirement 1:} \emph{The recovery architecture must be capable of
implementing a non-unital channel.}

A quantum channel $\Phi$ is unital if it leaves the maximally mixed
state invariant,
\begin{equation}
\Phi(I/d)=I/d, \qquad d= 2^n.
\end{equation}
A purely unitary channel is always unital because
\begin{equation}
VIV^\dagger=I.
\end{equation}

In the PTM representation, the maximally mixed state corresponds to the
Pauli-coefficient vector
\begin{equation}
(1,0,\ldots,0).
\end{equation}
The output is therefore given by the first column of the PTM. For a
unital channel, this column contains only the identity component.
Standard QEC, however, is non-unital because it maps arbitrary input
states into the code space and consequently restores the stabilizer
expectation values independently of the input state. This requires
nonzero constant offsets in the stabilizer components of the PTM.

To see this explicitly, consider the maximally mixed input state $I/8$:
\begin{align}
\mathcal{R}_{\mathrm{QEC}}(I/8)
&=
\frac{1}{8}
\sum_s
R_s\Pi_s(I)\Pi_sR_s^\dagger
\nonumber\\
&=
\frac{1}{8}
\sum_s
R_s\Pi_sR_s^\dagger.
\end{align}
Since
\begin{equation}
R_s\Pi_sR_s^\dagger
=
\Pi_{\mathrm{code}}
\end{equation}
for every syndrome sector and there are four syndromes,
\begin{align}
\mathcal{R}_{\mathrm{QEC}}(I/8)
&=
\frac{4}{8}\Pi_{\mathrm{code}}=
\frac{1}{2}\Pi_{\mathrm{code}}
\nonumber\\
&=
\frac{1}{8}
\left(
I+S_1+S_2+S_1S_2
\right).
\label{eq:app-qec-offset}
\end{align}

The corresponding PTM first-column entries are therefore
\begin{equation}
K_{Q,I}
=
\begin{cases}
1,
&
Q\in\{I,S_1,S_2,S_1S_2\},\\
0,
&
\text{otherwise}.
\end{cases}
\end{equation}
The nonzero stabilizer entries constitute a constant PTM offset
required to project arbitrary inputs into the code space.

A purely unitary ansatz cannot generate this offset. In the QAE,
non-unitality arises from the irreversible operations in the
encoder--decoder construction, namely tracing out the code register
after encoding and resetting the code register before decoding.

\subsection{Requirement 2: Light-cone coverage and high-weight support}

\textbf{Requirement 2:} \emph{The ansatz connectivity and depth must provide an
ancilla light cone covering all code qubits, allowing the high-weight
Pauli modes required for logical recovery to become structurally
accessible.}

Equation~\eqref{eq:app-encoder-selection} shows that an encoder
coefficient $E_{aP}$ can be nonzero only when the back-propagated
observable
\begin{equation}
\widetilde{\sigma}_a
=
V^\dagger(I_C\otimes\sigma_a)V
\end{equation}
contains the corresponding code Pauli $P$.

The support of $\widetilde{\sigma}_a$ is constrained by the circuit
connectivity. Conjugating an operator by a gate can only modify the
operator on qubits touched by that gate. Therefore, if there is no path
of two-qubit gates connecting the ancilla to a code qubit $j$ within
the circuit $V$, the back-propagated ancilla observable remains
proportional to the identity on qubit $j$.

If $\widetilde{\sigma}_a$ acts as $I$ on qubit $j$, it cannot contain
any Pauli string having $X$, $Y$, or $Z$ on that qubit. Consequently,
\begin{equation}
E_{aP}=0
\end{equation}
for every Pauli $P$ that has nontrivial support on that qubit.

In particular, if even one code qubit lies outside the backward light
cone of the ancilla, the ancilla cannot access any full-support
weight-3 Pauli. Since the $X_L$ and $Y_L$ cosets consist entirely of
weight-3 Paulis, their logical components become structurally
inaccessible.

The required circuit depth for the ancilla light cone to cover the
complete code depends on the connectivity topology. For example, for
an all-to-all architecture a single entangling layer can connect the
ancilla to every code qubit within the same ansatz layer. For a ring topology,
information must propagate around the connectivity graph, requiring a
depth that scales approximately as
\begin{equation}
L\sim\left\lceil\frac{n}{2}\right\rceil,
\end{equation}
while a linear chain with the ancilla at one end requires a depth that
scales approximately as
\begin{equation}
L\sim n.
\end{equation}

The four-qubit instance of the ansatz used in this work is illustrated
in Fig.~\ref{fig:qae_encoder_unitary}, where the all-to-all entangling
layer explicitly connects every ordered pair of qubits.

\subsection{Requirement 3: Non-Cliffordness}

\textbf{Requirement 3:} \emph{The QAE ansatz must contain
non-Clifford, continuously parameterized operations capable of
generating the required Pauli superpositions.}

\begin{table*}[t]
\centering
\renewcommand{\arraystretch}{1.25}
\setlength{\tabcolsep}{5pt}
\caption{Summary of the four structural requirements for the QAE ansatz.}
\label{tab:requirements}
\begin{tabular}{c p{2.1cm} p{4.0cm} p{4.0cm} p{4.0cm}}
\hline
\textbf{\#} &
\textbf{Requirement} &
\textbf{PTM demand} &
\textbf{QAE structure} &
\textbf{Failure mode}
\\
\hline

1 &
Non-unitality &
Constant PTM offset required to project arbitrary inputs into the code
space and restore stabilizers. &
Irreversible trace-out and reset operations. &
Stabilizers are not restored and the output need not lie in the code
space.
\\
\hline

2 &
Light-cone coverage &
Ancilla light cone must cover all code qubits to generate the
high-weight Pauli modes required for logical recovery. &
All-to-all or sufficiently deep code--ancilla entangling structure. &
Weight-3 logical modes become structurally inaccessible; $X_L$ and
$Y_L$ cannot be recovered.
\\
\hline

3 &
Non-Cliffordness &
Multi-term Pauli superpositions, including the four-term combinations
required by standard recovery. &
Parameterized non-Clifford entangling gates. &
Back-propagated ancilla observables remain single Pauli strings,
preventing the required multi-term read-out.
\\
\hline

4 &
Basis mixing &
Local $X\leftrightarrow Y\leftrightarrow Z$ mixing required to align
Pauli components. &
Parameterized single-qubit $R_y$ and $R_z$ rotation layers. &
The required $X$--$Y$ basis mixing is inaccessible, limiting recovery
of $Y_L$ and coherent rotation components.
\\
\hline

\end{tabular}
\end{table*}

The standard recovery relations derived above require coherent
superpositions of multiple Pauli components. For example, the logical
$Z_L$ recovery requires the four-term restricted PTM row
\begin{equation}
\mathbf{k}_{Z_L}
=
\left(
-\frac{1}{2},
\frac{1}{2},
\frac{1}{2},
\frac{1}{2}
\right),
\end{equation}
while the logical $Y_L$ recovery requires an analogous four-term
combination.

If $V$ is a Clifford circuit, conjugation maps every Pauli operator to
a single Pauli operator up to a sign. Equivalently, its PTM is a signed
permutation matrix. Consequently,
\begin{equation}
\widetilde{\sigma}_a
=
V^\dagger(I_C\otimes\sigma_a)V
\end{equation}
would remain a single Pauli string rather than a tunable superposition
of Pauli strings. The corresponding encoder row $\mathbf{e}_a$ could
therefore contain only a single nonzero coefficient.

A Clifford circuit is consequently unable to generate the multi-term
Pauli combinations required by the standard recovery relations. The
ansatz must therefore contain non-Clifford operations that continuously
mix Pauli components.

Consider a continuous-angle rotation generated by a Pauli operator $G$,
\begin{equation}
U(\phi)
=
e^{-i\phi G/2},
\qquad
G^2=I.
\end{equation}
For a Pauli operator $P$ that anticommutes with $G$,
\begin{equation}
U(\phi)PU^\dagger(\phi)
=
\cos(\phi)P
-
i\sin(\phi)GP.
\label{eq:app-pauli-rotation}
\end{equation}
A continuous-angle gate therefore generates a tunable superposition of
Pauli strings. By chaining such transformations, the ansatz can
generate the multi-term Pauli combinations required for spectral
reconstruction.

\subsection{Requirement 4: Basis mixing via single-qubit rotations}

\textbf{Requirement 4:} \emph{The ansatz must provide local
$X\leftrightarrow Y\leftrightarrow Z$ basis mixing through
parameterized single-qubit rotations.}

The logical $Y_L$ recovery relation contains both $X$-type and $Y$-type
Pauli operators:
\begin{equation}
\left\{
Y_1Y_2Y_3,\,
X_1X_2Y_3,\,
Y_1X_2X_3,\,
X_1Y_2X_3
\right\}.
\end{equation}
The ansatz must therefore be able to perform the corresponding basis
transformations between the $X$, $Y$, and $Z$ Pauli axes.

Entangling operations generated solely by a fixed $Z$-type interaction,
such as a controlled-$R_Z$ operation, provide limited $X$--$Y$ mixing
and generally cannot implement arbitrary local basis transformations
without simultaneously affecting the control qubit. To obtain the
required local Pauli-frame transformations, the ansatz must contain
parameterized single-qubit rotations.

In particular,
\begin{equation}
R_y(\theta)
=
e^{-i\theta Y/2}
\end{equation}
provides rotations in the $X$--$Z$ plane, while
\begin{equation}
R_z(\phi)
=
e^{-i\phi Z/2}
\end{equation}
provides rotations in the $X$--$Y$ plane. Together, these rotations
allow the ansatz to perform arbitrary single-qubit basis
transformations without requiring additional entangling operations.

This basis flexibility is also important for coherent noise, where the
noise channel can mix logical $X_L$ and $Y_L$ components. The
single-qubit rotation layers allow the QAE to align the input and
output Pauli frames and thereby compensate coherent rotation
components.

\subsection*{Summary of ansatz requirements}

The four structural requirements derived above are summarized in
Table~\ref{tab:requirements}.
\section{Trainability analysis and optimization strategies}
\label{app:gradient_scaling}

This appendix supports Sec.~\ref{subsec:trainability}: it presents
the gradient-variance scaling analysis comparing the spectral and
fidelity objectives, and describes the adaptive-weighting, multi-start,
and layer-wise training strategies used throughout this work to
mitigate flat directions and poor local minima during optimization.

\subsection{Gradient-variance scaling}

To quantify the difference in trainability between the spectral and
fidelity objectives, we investigate the variance of the parameter
gradients as a function of the repetition-code size. We consider the
$[[n,1,1]]$ repetition code with $n\in\{3,5,7,9,11\}$ under independent bit-flip
noise of strength $p=0.05$ and compare the spectral loss
$\mathcal{L}_{\mathrm{spec}}$ with the corresponding fidelity-based
objective. For every code size, the QAE has fixed depth
$L=2$ and acts on the $n$ code qubits together with one ancilla. For
the circuit ansatz illustrated in Fig.~\ref{fig:qae_encoder_unitary}, the total
number of trainable parameters is
\begin{equation}
P(n)=6(n+1)^2.
\end{equation}
The encoder $V$ and decoder $V^\dagger$ share the same parameter
vector, so this count is not doubled. We use $N=5$ logical input states distributed approximately evenly
over the Bloch sphere using a Fibonacci-sphere construction
\cite{Keinert2015}. For $j=0,\ldots,N-1$, the angles are
\begin{equation}
\cos\vartheta_j=1-\frac{2(j+1/2)}{N},
\qquad
\varphi_j=\frac{2\pi j}{\phi}\pmod{2\pi},
\end{equation}
where $\phi=(1+\sqrt{5})/2$ is the golden ratio. Each pair defines
the logical input state
\begin{equation}
|\psi_j\rangle_L
=
\cos\frac{\vartheta_j}{2}|0_L\rangle
+
e^{i\varphi_j}\sin\frac{\vartheta_j}{2}|1_L\rangle.
\end{equation}

For each input state and code size, we sample $200$ independent random
initializations, with every parameter drawn uniformly from
$[-\pi,\pi]$. Gradients are evaluated using exact forward-mode
automatic differentiation for six fixed reference parameter
components. For each input state and parameter component, the variance
is first computed over the $200$ random initializations and then
averaged over the five input states and six reference components. This
procedure isolates the variance due to random initialization from
variation between logical input states.

For a matched-range comparison, the noisy and recovered states and the
fidelity with the original logical input are
\begin{align}
\rho_{\rm noisy}
&=
\mathcal{E}_{\mathrm{bit}}(\rho_{\rm in}),
\\
\rho_{\rm out}
&=
\mathcal{R}_{\boldsymbol{\theta}}(\rho_{\rm noisy}),
\\
F
&=
\Tr\!\left(
\rho_{\rm in}\rho_{\rm out}
\right).
\end{align}
We use $1-F$ as the fidelity-based loss. The corresponding normalized
spectral loss is
\begin{align}
\mathcal{L}_{\mathrm{spec}}^{(n)}
&=
\frac{1}{2}
\left(
\frac{1-\overline{S}}{2}
\right)+
\frac{1}{6}
\sum_{O\in\{X,Y,Z\}}
\left(
\frac{\Delta O_L}{2}
\right)^2,
\label{eq:app_normalized_scaling_loss}
\end{align}
where
\begin{equation}
\overline{S}
=
\frac{1}{n-1}
\sum_{j=1}^{n-1}
\langle S_j\rangle_{\rho_{\rm out}}.
\end{equation}
Both $1-F$ and
$\mathcal{L}_{\mathrm{spec}}^{(n)}$ lie in the range
$[0,1]$.

The resulting gradient-variance scaling is shown in
Fig.~\ref{fig:bp_scaling_repetition}, where each loss is plotted against
both a linear and a logarithmic $n$ axis, with the variance on a
logarithmic scale in both cases. The linear-$n$ representation (blue
curves) is useful for identifying exponential scaling, for which
\begin{equation}
\operatorname{Var}
\left[
\partial_{\theta}\mathcal{L}
\right]
\propto
e^{-\alpha n}
\end{equation}
appears as an approximately straight line. The log-$n$ representation
(orange curves) instead highlights power-law behavior of the form
\begin{equation}
\operatorname{Var}
\left[
\partial_{\theta}\mathcal{L}
\right]
\propto
n^{-\beta}.
\end{equation}

For the fidelity objective, the semi-log data are well described by an
exponential decay, with a fitted slope of approximately $-1.42$ and
$R^2_{\exp}\approx0.9998$. This provides strong numerical evidence for
exponential gradient-variance suppression in the investigated
repetition-code setting.

The spectral objective exhibits substantially slower
gradient-variance suppression, with a fitted semi-log slope of
approximately $-0.90$. The magnitude of the fitted spectral decay rate is therefore
approximately $37\%$ smaller. Over the investigated range, a polynomial
fit describes the spectral data marginally better than an exponential
fit,
\begin{equation}
R^2_{\mathrm{poly}}\approx0.9913,
\qquad
R^2_{\exp}\approx0.9907.
\end{equation}
The small difference between these fit qualities is insufficient to
identify the asymptotic scaling class. Nevertheless, the substantially
smaller fitted decay rate provides direct finite-size evidence that the
spectral objective mitigates gradient suppression relative to the
matched-range fidelity objective.

\usetikzlibrary{backgrounds, fit}

\definecolor{creamorange}{RGB}{250,235,205}

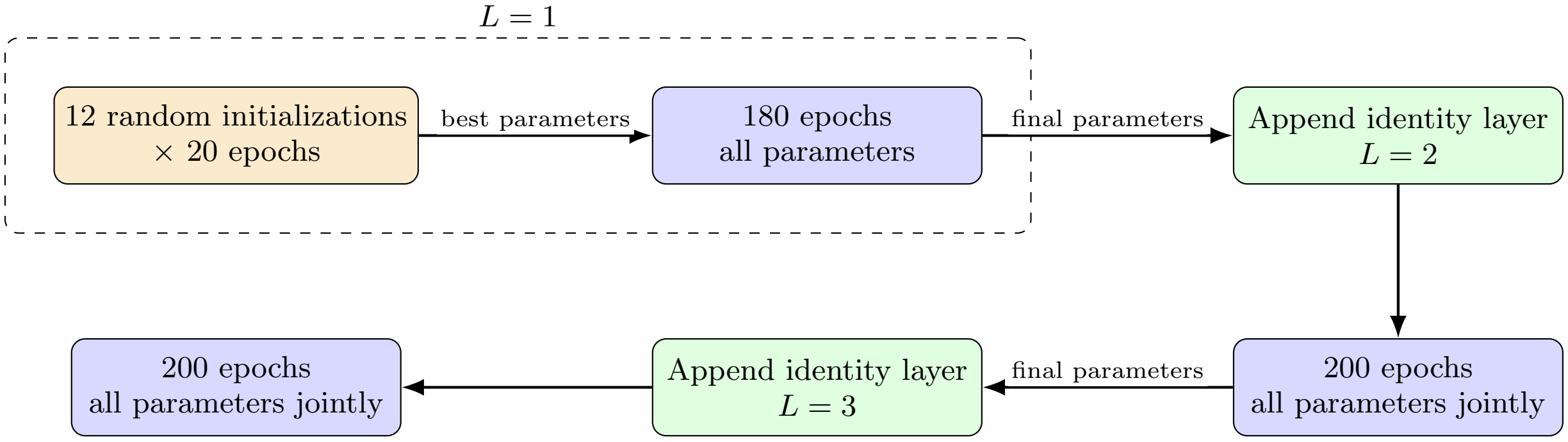
\begin{figure*}[t]
    \centering
    \begin{tikzpicture}[
        box/.style={
            draw,
            rounded corners,
            align=center,
            minimum width=34mm,
            minimum height=10mm,
            font=\small
        },
        arrow/.style={
            -{Latex},
            thick
        },
        lbl/.style={
            font=\scriptsize,
            align=center,
            fill=white,
            inner sep=1pt
        }
    ]

    % ============================================================
    % Row 1 (left to right): L = 1
    % ============================================================

    \node[box, fill=creamorange] (init)
        at (0,0)
        {12 random initializations\\
         $\times$ 20 epochs};

    \node[box, fill=blue!15] (trainone)
        at (6,0)
        {180 epochs\\
         all parameters};

    \node[box, fill=green!12] (addtwo)
        at (12,0)
        {Append identity layer\\
         $L=2$};

    \draw[arrow] (init) -- node[lbl, above] {best parameters} (trainone);
    \draw[arrow] (trainone) -- node[lbl, above] {final parameters} (addtwo);

    \begin{scope}[on background layer]
        \node[draw, dashed, rounded corners, inner sep=5mm,
              fit=(init)(trainone),
              label=above:{\textbf{$L=1$}}] {};
    \end{scope}

    % ============================================================
    % Vertical connector: L=2 continues
    % ============================================================

    \node[box, fill=blue!15] (traintwo)
        at (12,-2.6)
        {200 epochs\\
         all parameters jointly};

    \draw[arrow] (addtwo) -- (traintwo);

    % ============================================================
    % Row 2 (right to left): L = 2 -> L = 3
    % ============================================================

    \node[box, fill=green!12] (addthree)
        at (6,-2.6)
        {Append identity layer\\
         $L=3$};

    \node[box, fill=blue!15] (trainthree)
        at (0,-2.6)
        {200 epochs\\
         all parameters jointly};

    \draw[arrow] (traintwo) -- node[lbl, above] {final parameters} (addthree);
    \draw[arrow] (addthree) -- (trainthree);

    \end{tikzpicture}

    \caption{
    Layer-wise training procedure used to increase the depth of the
    parameterized QAE circuit. For $L=1$, 12 random initializations are
    trained for 20 epochs and the best initialization is subsequently
    trained for 180 additional epochs. The resulting parameters are
    retained when an identity layer is appended to construct the
    $L=2$ circuit. The full parameter set is then optimized jointly for
    200 epochs. The same procedure is repeated when increasing the depth
    to $L=3$.
    }
    \label{fig:layerwise_training}
\end{figure*}

The milder gradient-variance decay is consistent with the predominantly
local structure of the spectral objective. The stabilizer contribution
contains an extensive set of local observables, while only three terms
correspond to the logical operators. For repetition codes, the logical
operators themselves have weight $n$, so the logical contribution is
not strictly local. Nevertheless, the objective differs structurally
from a global fidelity loss because it does not require simultaneous
matching of the complete many-body state.

The distinction should therefore be understood as a structural
difference between the two objectives rather than as a guarantee of the
absence of barren plateaus. In particular, the present numerical
scaling is obtained for the investigated repetition-code family and
circuit architecture. Whether the same asymptotic behavior persists for
other code families and ansatzes requires separate analysis.

For codes with low-weight logical representatives, the logical terms
can themselves remain local or quasi-local. This suggests that
low-density quantum codes may provide an especially interesting setting
for further investigation of the trainability of spectral recovery
objectives.

\subsection{Adaptive weighting of the spectral objective}

The gradient-variance analysis shows that the spectral objective exhibits
milder gradient-variance decay than the global fidelity objective, but
high-weight logical terms can nevertheless introduce flat directions in the optimization landscape. A possible strategy is
therefore to use an adaptive weighting schedule in which the relative
importance of the stabilizer and logical contributions changes during
training.

In an initial training stage, the optimization can emphasize the
stabilizer-restoration term,
\begin{equation}
\lambda_S \gg \lambda_X,\lambda_Y,\lambda_Z,
\end{equation}
to first guide the parameters toward regions in which the state is
close to the codespace. The logical weights can subsequently be
increased to emphasize preservation of the encoded information.

This curriculum does not alter the recovered channel or the definition
of the spectral objective; it changes only the optimization trajectory.
It therefore provides a potential strategy for mitigating the
remaining flat directions associated with high-weight logical
observables. 

\subsection{Multi-start and layer-wise training}

In addition to the improved trainability of the spectral objective discussed
above, we employ two practical initialization strategies to mitigate the
barren-plateau~\cite{McClean2018} and poor-local-minimum issues that can arise when training
deep parameterized circuits. First, for the initial $L=1$ circuit, we use
multiple random parameter initializations and retain the best-performing
solution. This multi-start strategy increases the likelihood of finding an
informative region of the optimization landscape rather than relying on a
single random initialization.

Starting from this solution, we then grow the ansatz incrementally in
circuit depth, as illustrated in Fig.~\ref{fig:layerwise_training}. The
optimized parameters of the shallower circuit are retained, and one
additional layer is appended and initialized to the identity. In this
initialization, all newly introduced rotation angles are set to zero,
such that the deeper circuit initially reproduces the output of the
previously trained circuit. The full parameter set, including both the
inherited and newly introduced parameters, is then optimized jointly.

This procedure is repeated one layer at a time to increase the circuit
depth. Thus, each deeper circuit starts from a trained, low-loss solution
rather than from a random initialization of the full ansatz. The
combination of multi-start initialization at the first layer and
identity-initialized layer-wise growth provides a practical strategy for
reducing the difficulty of cold-start optimization and mitigating the
risk of entering poorly trainable regions as the circuit depth increases.
\section{Derivations for correlated dephasing}
\label{app:correlated_dephasing}

This appendix provides the detailed derivations of the computational-basis
phase-mask representation, the two-qubit PTM block, and the logical
channel after standard minimum-weight recovery used in
Sec.~\ref{sec:coherent}.

\subsection{Computational-basis phase mask}

Let $|a\rangle$ and $|b\rangle$ denote computational-basis states, with
bit strings $a=(a_1,\ldots,a_n)$ and $b=(b_1,\ldots,b_n)$, where
$a_j,b_j\in\{0,1\}$. The corresponding eigenvalues of $Z_j$ are
\begin{equation}
z_j(a)=(-1)^{a_j},
\qquad
z_j(b)=(-1)^{b_j}.
\label{eq:app_z_eigenvalues}
\end{equation}

For a fixed realization $\boldsymbol{\theta}$, the noise unitary acts
on a computational-basis state as
\begin{equation}
U_Z(\boldsymbol{\theta})|a\rangle
=
\exp\left[
-\frac{i}{2}
\sum_{j=1}^{n}
\theta_j z_j(a)
\right]
|a\rangle.
\label{eq:app_fixed_angle_basis_action}
\end{equation}
Consequently, a matrix element
$\rho_{ab}=\langle a|\rho|b\rangle$ transforms according to
\begin{equation}
\rho_{ab}
\longmapsto
\exp\left[
-\frac{i}{2}
\sum_{j=1}^{n}
\theta_j
\bigl(
z_j(a)-z_j(b)
\bigr)
\right]
\rho_{ab}.
\label{eq:app_fixed_angle_matrix_element}
\end{equation}

Define the phase-difference vector
\begin{equation}
d_j^{(ab)}
=
\frac{z_j(a)-z_j(b)}{2} = b_j-a_j
\in\{-1,0,+1\},
\label{eq:app_phase_difference_vector}
\end{equation}
its signed sum
\begin{equation}
m_{ab}
=
\sum_{j=1}^{n}d_j^{(ab)},
\label{eq:app_m_ab}
\end{equation}
and its squared norm
\begin{equation}
w_{ab}
=
\sum_{j=1}^{n}
\left(d_j^{(ab)}\right)^2.
\label{eq:app_w_ab}
\end{equation}
Because $d_j^{(ab)}\in\{-1,0,+1\}$, $w_{ab}$ is simply the number of
qubits on which $|a\rangle$ and $|b\rangle$ differ, while $m_{ab}$
retains the signs of the individual phase differences and determines
whether their contributions add or cancel.

Using $\boldsymbol{d}^{(ab)}=(d_1^{(ab)},\ldots,d_n^{(ab)})$,
Eq.~\eqref{eq:app_fixed_angle_matrix_element} becomes
\begin{equation}
\rho_{ab}
\longmapsto
e^{-i\boldsymbol{\theta}^{\mathsf T}
\boldsymbol{d}^{(ab)}}\rho_{ab}.
\label{eq:app_fixed_angle_compact}
\end{equation}

Averaging over the jointly Gaussian distribution of
$\boldsymbol{\theta}$ gives
\begin{equation}
\mathbb{E}_{\boldsymbol{\theta}}
\left[
e^{-i\boldsymbol{\theta}^{\mathsf T}\boldsymbol{d}}
\right]
=
\exp\left(
-i\mu\boldsymbol{1}^{\mathsf T}\boldsymbol{d}
\right)
\exp\left(
-\frac{1}{2}
\boldsymbol{d}^{\mathsf T}
\Sigma
\boldsymbol{d}
\right),
\label{eq:app_gaussian_characteristic}
\end{equation}
using the characteristic function of a multivariate Gaussian. For the
covariance matrix in Eq.~\eqref{eq:correlated_gaussian_model},
\begin{align}
\boldsymbol{d}^{\mathsf T}
\Sigma
\boldsymbol{d}
&=
\sigma^2
\left[
(1-\rho_c)
\boldsymbol{d}^{\mathsf T}\boldsymbol{d}
+
\rho_c
\left(
\boldsymbol{1}^{\mathsf T}\boldsymbol{d}
\right)^2
\right]
\nonumber\\
&=
\sigma^2
\left[
(1-\rho_c)w_{ab}
+
\rho_c m_{ab}^2
\right].
\label{eq:app_covariance_quadratic_form}
\end{align}

Therefore, the averaged matrix element is
\begin{equation}
\mathcal{E}_Z(\rho)_{ab}
=
\Phi_{ab}\rho_{ab},
\label{eq:app_averaged_matrix_element}
\end{equation}
with
\begin{equation}
\Phi_{ab}
=
e^{-i\mu m_{ab}}
\exp\left[
-\frac{\sigma^2}{2}
\left(
(1-\rho_c)w_{ab}
+
\rho_c m_{ab}^2
\right)
\right],
\label{eq:app_phase_mask}
\end{equation}
establishing the phase-mask representation used in
Eq.~\eqref{eq:phase_mask_channel}. For independent fluctuations
($\rho_c=0$), the attenuation depends only on $w_{ab}$; correlated
fluctuations additionally distinguish coherences whose phase
contributions add ($m_{ab}^2$ large) from those for which they cancel.

\subsection{Two-qubit transverse PTM block}

For two transverse qubits, $XX$, $XY$, $YX$, $YY$ are supported on four
computational-basis coherences. The aligned coherences
\begin{equation}
|00\rangle\langle11|,
\qquad
|11\rangle\langle00|
\label{eq:app_aligned_coherences}
\end{equation}
have phase-difference vectors $(+1,+1)$ and $(-1,-1)$, giving
\begin{align}
\Phi_{00,11}
&=
A e^{-2i\mu},
\nonumber\\
\Phi_{11,00}
&=
A e^{2i\mu},
\label{eq:app_aligned_mask}
\end{align}
with
\begin{equation}
A=e^{-\sigma^2(1+\rho_c)}.
\label{eq:app_aligned_attenuation}
\end{equation}
The opposed coherences
\begin{equation}
|01\rangle\langle10|,
\qquad
|10\rangle\langle01|
\label{eq:app_opposed_coherences}
\end{equation}
have phase-difference vectors $(+1,-1)$ and $(-1,+1)$; their coherent
phases cancel, giving
\begin{equation}
\Phi_{01,10}
=
\Phi_{10,01}
=
B,
\qquad
B=e^{-\sigma^2(1-\rho_c)}.
\label{eq:app_opposed_mask}
\end{equation}

The combinations
\begin{align}
XX-YY
&=
2\left(
|00\rangle\langle11|
+
|11\rangle\langle00|
\right),
\nonumber\\
XY+YX
&=
2i\left(
-|00\rangle\langle11|
+
|11\rangle\langle00|
\right)
\label{eq:app_aligned_pauli_combinations}
\end{align}
are supported only on the aligned coherences, while
\begin{align}
XX+YY
&=
2\left(
|01\rangle\langle10|
+
|10\rangle\langle01|
\right),
\nonumber\\
XY-YX
&=
2i\left(
|01\rangle\langle10|
-
|10\rangle\langle01|
\right)
\label{eq:app_opposed_pauli_combinations}
\end{align}
are supported only on the opposed coherences. Applying the phase mask
to Eq.~\eqref{eq:app_aligned_pauli_combinations},
\begin{align}
\mathcal{E}_Z(XX-YY)
&=
A\cos(2\mu)(XX-YY)
\nonumber\\
&\quad+
A\sin(2\mu)(XY+YX),
\nonumber\\
\mathcal{E}_Z(XY+YX)
&=
-A\sin(2\mu)(XX-YY)
\nonumber\\
&\quad+
A\cos(2\mu)(XY+YX),
\label{eq:app_aligned_action}
\end{align}
while for the opposed combinations the mask is real and constant,
\begin{align}
\mathcal{E}_Z(XX+YY)
&=
B(XX+YY),
\nonumber\\
\mathcal{E}_Z(XY-YX)
&=
B(XY-YX).
\label{eq:app_opposed_action}
\end{align}

Recombining
\begin{align}
XX
&=
\tfrac{1}{2}\left[(XX-YY)+(XX+YY)\right],
\nonumber\\
YY
&=
\tfrac{1}{2}\left[(XX+YY)-(XX-YY)\right],
\nonumber\\
XY
&=
\tfrac{1}{2}\left[(XY+YX)+(XY-YX)\right],
\nonumber\\
YX
&=
\tfrac{1}{2}\left[(XY+YX)-(XY-YX)\right],
\label{eq:app_pauli_basis_recombination}
\end{align}
gives
\begin{align}
\mathcal{E}_Z(XX)
&=
C\,XX+F\,XY+F\,YX+D\,YY,
\nonumber\\
\mathcal{E}_Z(XY)
&=
-F\,XX+C\,XY-D\,YX+F\,YY,
\nonumber\\
\mathcal{E}_Z(YX)
&=
-F\,XX-D\,XY+C\,YX+F\,YY,
\nonumber\\
\mathcal{E}_Z(YY)
&=
D\,XX-F\,XY-F\,YX+C\,YY,
\label{eq:app_two_qubit_pauli_action}
\end{align}
where
\begin{align}
C&=\frac{B+A\cos(2\mu)}{2},
\nonumber\\
D&=\frac{B-A\cos(2\mu)}{2},
\nonumber\\
F&=\frac{A\sin(2\mu)}{2}.
\label{eq:app_two_qubit_coefficients}
\end{align}
These transformations give the PTM block of
Eq.~\eqref{eq:two_qubit_transverse_ptm}. In the collective limit
$\rho_c=1$, $B=1$, corresponding to the decoherence-free opposed
coherences of collective dephasing.

\subsection{Logical channel after minimum-weight recovery}

We derive the effective logical channel obtained from standard
minimum-weight recovery of the three-qubit phase-flip repetition code.
For a fixed realization $\boldsymbol{\theta}$, define
\begin{equation}
c_j=\cos\left(\frac{\theta_j}{2}\right),
\qquad
s_j=\sin\left(\frac{\theta_j}{2}\right).
\label{eq:app_trigonometric_coefficients}
\end{equation}

\paragraph{Origin of the eight $Z$-type components.}
Each single-qubit rotation decomposes as
$R_z(\theta_j)=c_jI-is_jZ_j$. Taking the tensor product over the three
qubits and distributing the product yields one term for every choice
of the $I$ or $Z_j$ factor on each qubit -- $2^3=8$ terms in total,
corresponding to the eight elements of $\{I,Z\}^{\otimes3}$. Grouping
by Pauli weight,
\begin{align}
U_Z(\boldsymbol{\theta})
&=
c_1c_2c_3 I
\nonumber\\
&\quad-
i\sum_{j=1}^{3}
s_j
\prod_{k\neq j}c_k\,Z_j
\nonumber\\
&\quad-
\sum_{j=1}^{3}
c_j
\prod_{k\neq j}s_k
\prod_{k\neq j}Z_k
\nonumber\\
&\quad+
i s_1s_2s_3 Z_1Z_2Z_3.
\label{eq:app_fixed_angle_pauli_expansion}
\end{align}
The four lines correspond to weight $0$, $1$ (summed over the
three single-qubit terms), $2$ (summed over the three two-qubit terms), and $3$.

\paragraph{Syndrome pairing.}
Each of these eight $Z$-strings has a well-defined syndrome, determined
by commutation with $S_1=X_1X_2$ and $S_2=X_2X_3$. Since
$Z_L=Z_1Z_2Z_3$ commutes with both stabilizers by definition,
multiplying any $Z$-string $P$ by $Z_L$ leaves its syndrome unchanged.
The eight strings therefore split into four pairs related by $Z_L$,
\begin{equation}
\begin{aligned}
&\{I,Z_1Z_2Z_3\},
&&\{Z_1,Z_2Z_3\},\\
&\{Z_2,Z_1Z_3\},
&&\{Z_3,Z_1Z_2\},
\end{aligned}
\label{eq:app_phase_flip_syndrome_classes}
\end{equation}
each pair sharing exactly one of the four measurable syndromes, with
minimum-weight corrections
\begin{equation}
R_0=I,
\qquad
R_j=Z_j,
\qquad
j=1,2,3.
\label{eq:app_minimum_weight_corrections}
\end{equation}
Because syndrome measurement projects the coherent superposition of
$Z$-strings onto one syndrome pair but does not distinguish the two
components within that pair, their coherence survives measurement and
is carried through the subsequent correction. This is
the structural origin of the residual coherent logical rotation.

\paragraph{Effective branch operators.}
After projection onto a syndrome sector and application of the
corresponding correction, the effective operators on the logical code
space are
\begin{align}
M_0(\boldsymbol{\theta})
&=
c_1c_2c_3 I_L
+
i s_1s_2s_3 Z_L,
\nonumber\\
M_j(\boldsymbol{\theta})
&=
-i s_j
\prod_{k\neq j}c_k\,I_L
-
c_j
\prod_{k\neq j}s_k\,Z_L,
\qquad j=1,2,3.
\label{eq:app_logical_operators}
\end{align}
Each branch retains a coherent combination of $I_L$ and $Z_L$,
consistent with Eq.~\eqref{eq:app_phase_flip_syndrome_classes}:
syndrome measurement removes coherence between branches, but not the
coherence within a single branch.

Summing the four branches,
\begin{align}
\mathcal{L}_{\boldsymbol{\theta}}(\rho_L)
&=
\sum_{j=0}^{3}
M_j(\boldsymbol{\theta})
\rho_L
M_j^\dagger(\boldsymbol{\theta})
\nonumber\\
&=
\overline{p}_{\mathrm{c}}(\boldsymbol{\theta})
\rho_L
+
\overline{p}_{\mathrm{L}}(\boldsymbol{\theta})
Z_L\rho_LZ_L
\nonumber\\
&\quad-
i \overline{h}(\boldsymbol{\theta})
[Z_L,\rho_L],
\label{eq:app_fixed_angle_logical_channel}
\end{align}
with logical phase-flip contribution
\begin{align}
\overline{p}_{\mathrm{L}}(\boldsymbol{\theta})
&=
s_1^2s_2^2s_3^2
+
\sum_{j=1}^{3}
c_j^2
\prod_{k\neq j}s_k^2,
\label{eq:app_logical_phase_probability}
\end{align}
correct-recovery contribution $\overline{p}_{\mathrm{c}}(\boldsymbol{\theta})=1-\overline{p}_{\mathrm{L}}(\boldsymbol{\theta})$, and coherent coefficient
\begin{align}
\overline{h}(\boldsymbol{\theta})
&=
2\prod_{j=1}^{3}c_js_j
=
\frac{1}{4}
\prod_{j=1}^{3}\sin\theta_j.
\label{eq:app_fixed_angle_coherent_coefficient}
\end{align}

\paragraph{Gaussian average.}
Using the identity
\begin{align}
\sin\theta_1\sin\theta_2\sin\theta_3
&=
\frac{1}{4}
\biggl[
\sin(\theta_1+\theta_2-\theta_3)
\nonumber\\
&\qquad+
\sin(\theta_1-\theta_2+\theta_3)
\nonumber\\
&\qquad+
\sin(-\theta_1+\theta_2+\theta_3)\nonumber\\
&\qquad-
\sin(\theta_1+\theta_2+\theta_3)
\biggr],
\label{eq:app_three_sine_identity}
\end{align}
and the Gaussian characteristic function
\begin{align}
\mathbb{E}
\left[
\sin\left(
\boldsymbol{a}^{\mathsf T}
\boldsymbol{\theta}
\right)
\right]
&=
\exp\left(
-\frac{1}{2}
\boldsymbol{a}^{\mathsf T}
\Sigma
\boldsymbol{a}
\right)
\sin\left(
\mu\boldsymbol{1}^{\mathsf T}\boldsymbol{a}
\right),
\label{eq:app_gaussian_sine_average}
\end{align}
we evaluate the mean and variance of
$\boldsymbol{a}^{\mathsf T}\boldsymbol{\theta}$ for the three vectors
with one negative component,
$\boldsymbol{a}\in\{(1,1,-1),(1,-1,1),(-1,1,1)\}$: mean $\mu$, variance
$\sigma^2(3-2\rho_c)$; and for $\boldsymbol{a}=(1,1,1)$: mean $3\mu$,
variance $\sigma^2(3+6\rho_c)$. Substituting into
Eqs.~\eqref{eq:app_fixed_angle_coherent_coefficient}--%
\eqref{eq:app_gaussian_sine_average} gives
\begin{align}
\overline{h}
&=
\frac{3}{16}
e^{-\frac{\sigma^2}{2}(3-2\rho_c)}
\sin\mu
-
\frac{1}{16}
e^{-\frac{\sigma^2}{2}(3+6\rho_c)}
\sin(3\mu),
\label{eq:app_averaged_coherent_coefficient}
\end{align}
as reported in Eq.~\eqref{eq:logical_coherent_rotation_coefficient}.

\paragraph{Non-monotonicity of the coherent coefficient.}
Writing $\overline{h}(\sigma)=Ae^{-a\sigma^2}-Be^{-b\sigma^2}$ with
$A=\frac{3}{16}\sin\mu$, $B=\frac{1}{16}\sin(3\mu)$,
$a=\frac{3-2\rho_c}{2}$, and $b=\frac{3+6\rho_c}{2}$, note that
$b-a=4\rho_c$. For uncorrelated noise ($\rho_c=0$), $a=b$ and
$\overline{h}(\sigma)=(A-B)e^{-a\sigma^2}$ decays monotonically. For
correlated noise ($\rho_c>0$), $b>a$: the second term decays faster
than the first, so $\overline{h}(\sigma)$ is suppressed by partial
cancellation at $\sigma=0$, grows as the faster-decaying term is
suppressed more quickly, and reaches a maximum before eventually
decaying to zero. Setting $d\overline{h}/d\sigma=0$ gives the peak
location
\begin{equation}
\sigma_*^2
=
\frac{1}{4\rho_c}
\ln\!\left(\frac{bB}{aA}\right),
\label{eq:app_hbar_peak}
\end{equation}
provided $bB>aA$. For the parameters used in
Sec.~\ref{sec:coherent} ($\mu=0.3$, $\rho_c=0.3$), this gives
$a=1.2$, $b=2.4$, $A\approx0.0554$, $B\approx0.0490$, and hence
$\sigma_*\approx0.69$, roughly in agreement with the location of the maximal
fidelity gap observed in
Fig.~\ref{fig:combined_dephasing_fidelity_vs_sigma}. Spatial
correlation in the dephasing noise is therefore responsible not only
for the multiqubit PTM mixing derived in Sec.~\ref{sec:coherent}, but
also for a non-monotonic residual coherent rotation that peaks at an
intermediate noise strength $\sigma_*$ rather than decaying
monotonically from $\sigma=0$.

Finally, averaging the fixed-angle channel in
Eq.~\eqref{eq:app_fixed_angle_logical_channel} over the Gaussian angle
distribution, and defining
$\lambda_L=\overline{p}_{\mathrm{c}}-\overline{p}_{\mathrm{L}}$, the
resulting logical channel acts on the transverse logical operators as
\begin{align}
\mathcal{L}_{\mathrm{QEC}}(X_L)
&=
\lambda_L X_L
+
2\overline{h}Y_L,
\nonumber\\
\mathcal{L}_{\mathrm{QEC}}(Y_L)
&=
-2\overline{h}X_L
+
\lambda_L Y_L,
\label{eq:app_logical_transverse_action}
\end{align}
giving the logical PTM of Eq.~\eqref{eq:logical_qec_ptm_correlated}.
\section{Break-even analysis for the quantum-memory benchmark}
\label{app:memory_breakeven}

This appendix derives every closed-form expression used in
Sec.~\ref{sec:memory}: the internal-noise survival law and break-even
formula, the gate counts of the ABC-decomposed ansatz, and the
reference fidelities $\langle F\rangle_{\rm bare}$, $\langle
F\rangle_{\rm uncorr}$, and $\langle F\rangle_{\rm ideal}$ under
depolarizing and correlated-dephasing external noise. It also
presents the full fidelity sweeps underlying the quantum-memory
phase diagrams. Throughout, we write $F(\psi)=\langle\psi|\rho_{\rm out}(\psi)|\psi\rangle$ for the
fidelity between a pure input state $|\psi\rangle$ and the corresponding
output state $\rho_{\rm out}(\psi)$, where $\psi$ is the bare physical qubit's
state in Secs.~\ref{app:mem_bare_depol} and \ref{app:mem_bare_dephasing},
or the logical state $\psi_L$ of Sec.~\ref{sec:memory} everywhere else;
both live on the same two-dimensional Bloch sphere, so the same formulas
apply to either. We write $\langle F\rangle$ for the average of $F(\psi)$
over that sphere, matching the convention of Sec.~\ref{sec:memory}. A general note on approximations: several intermediate results below
are Taylor expansions valid only for small external noise, used here
to confirm that the benefit is dominated by a second-order term in
that regime, as noted in the main text. The phase-diagram boundaries plotted in
Figs.~\ref{fig:memory_phase_diagram_3}--\ref{fig:memory_phase_diagram_7}
are instead computed without the small-noise expansions, using the
non-expanded expressions for $\langle F\rangle_{\rm ideal}$,
$\langle F\rangle_{\rm uncorr}$, and $\langle F\rangle_{\rm bare}$
together with the break-even relation,
Eq.~\eqref{eq:app_mem_breakeven}. The boundaries therefore use the
fitted survival model and the effective model for the noise-free
SRL fidelity across the sampled external-noise range.

\subsection{Internal noise and the circuit survival probability}
\label{app:mem_breakeven_formula}

Internal noise is simulated by inserting a local depolarizing channel
after every transpiled gate: a single-qubit channel of strength
$p_{1q}$ after each one-qubit rotation, and a two-qubit channel of
strength $p_{2q}$ after each CNOT, with $p_{1q}=p_{2q}/10$. In each
case, the channel acts on block $A$, the set of $m$ qubits on which
the preceding gate itself acted ($m=1$ for a one-qubit rotation,
$m=2$ for a CNOT). Each channel is applied in its equivalent trace form,
\begin{equation}
\mathcal{E}_p^{(A)}(\rho)
=
(1-q)\,\rho
+
q\,\frac{I_A}{2^m}\otimes\mathrm{Tr}_A[\rho],
\qquad
q = \frac{4^m}{4^m-1}p,
\label{eq:app_mem_depol_local}
\end{equation}
giving $q=\tfrac43p_{1q}$ for a single-qubit insertion ($m=1$) and
$q=\tfrac{16}{15}p_{2q}$ for a two-qubit insertion ($m=2$): with
probability $q$, the qubits in block $A$ are discarded and replaced by
fresh maximally mixed qubits at the same positions.\footnote{This form
is exactly equivalent to the explicit Pauli-sum definition of the
depolarizing channel, but replaces a sum over $4^m$ Pauli conjugations
with a single partial trace and convex combination, which is what
makes the full two-dimensional noise sweep computationally
tractable.}

Let $N_{2q}$, $N_{1q}$ be the numbers of transpiled two- and one-qubit
gate locations. Because the insertions of
Eq.~\eqref{eq:app_mem_depol_local} are independent, the probability
that no depolarizing event occurs anywhere is
\begin{equation}
S_0(p_{2q})
=
(1-p_{2q})^{N_{2q}}
\left(1-\frac{p_{2q}}{10}\right)^{N_{1q}}.
\label{eq:app_mem_S0_exact}
\end{equation}
Using $\ln(1-u)\simeq-u$ ($u\le10^{-2}$ throughout the sweep),
\begin{align}
\ln S_0(p_{2q})
&=
N_{2q}\ln(1-p_{2q})+
N_{1q}\ln\!\left(1-\frac{p_{2q}}{10}\right)
\nonumber\\
&\simeq
-\left(N_{2q}+\frac{1}{10}N_{1q}\right)p_{2q}
\nonumber\\
&\equiv
-C_{\rm count}\,p_{2q},
\label{eq:app_mem_logS0}
\end{align}
so that
\begin{equation}
S_0(p_{2q}) \simeq e^{-C_{\rm count}p_{2q}}.
\label{eq:app_mem_S0_approx}
\end{equation}

In this circuit-survival picture, a fatal internal error is
assumed to destroy the logical information, leaving a maximally
mixed logical output with fidelity $1/2$. In the most pessimistic
estimate, any internal error anywhere is treated as fatal, so
\begin{align}
\langle F\rangle_{\rm QAE}(p_{2q})
&=
S_0(p_{2q})\,\langle F\rangle_{\rm ideal}
+
\left(1-S_0(p_{2q})\right)\cdot\frac12
\nonumber\\
&\simeq
\frac12
+
e^{-C_{\rm count}p_{2q}}\left(\langle F\rangle_{\rm ideal}-\frac12\right).
\label{eq:app_mem_FQAE_upper}
\end{align}
Not every internal error is fatal in practice: some errors have
little or no effect on the final logical information. We therefore
retain the exponential form but replace $C_{\rm count}$ with an
effective decay constant $C$ fitted to the simulated fidelities:
\begin{equation}
\langle F\rangle_{\rm QAE}(p_{2q})
\simeq
\frac12
+
e^{-Cp_{2q}}
\left(\langle F\rangle_{\rm ideal}-\frac12\right).
\label{eq:app_mem_FQAE_fit}
\end{equation}
For each circuit, a single $C$ is fitted across the sampled
internal and external noise strengths. The gate-count estimate
$C_{\rm count}$ provides a reference for interpreting the fitted
decay, rather than an exact prediction of it.

\paragraph{Cost and break-even.} From
Eq.~\eqref{eq:app_mem_FQAE_fit},
\begin{equation}
\Delta\langle F\rangle_{\rm cost}(p_{2q})
=
\left(1-e^{-Cp_{2q}}\right)\left(\langle F\rangle_{\rm ideal}-\frac12\right).
\label{eq:app_mem_cost}
\end{equation}
By setting $\Delta\langle F\rangle_{\rm cost}=\Delta\langle F\rangle_{\rm
ben}\equiv\langle F\rangle_{\rm ideal}-\langle F\rangle_{\rm ref}$, it follows that
\begin{equation}
e^{-Cp_{2q}^{\rm crit}}
=
\frac{\langle F\rangle_{\rm ref}-\tfrac12}{\langle F\rangle_{\rm ideal}-\tfrac12},
\label{eq:app_mem_breakeven_exp}
\end{equation}
therefore
\begin{equation}
\boxed{
p_{2q}^{\rm crit}
=
\frac{1}{C}
\ln\!\left(
\frac{\langle F\rangle_{\rm ideal}-\tfrac12}{\langle F\rangle_{\rm ref}-\tfrac12}
\right).}
\label{eq:app_mem_breakeven}
\end{equation}
This expression is exact within Eq.~\eqref{eq:app_mem_FQAE_fit}: it
contains no small-noise truncation and is the form used for all analytic
curves in Figs.~\ref{fig:memory_phase_diagram_3}--\ref{fig:memory_phase_diagram_7}.
If $\langle F\rangle_{\rm ideal}<\langle F\rangle_{\rm ref}$,
Eq.~\eqref{eq:app_mem_breakeven} returns a negative value, correctly
indicating that SRL provides no benefit even in the absence of
internal noise.

\paragraph{Two linearized forms.} Two first-order approximations to Eq.~\eqref{eq:app_mem_breakeven}
are useful for intuition; importantly, they correspond to expanding
different quantities. Linearizing the
\emph{cost} first, for $Cp_{2q}\ll1$ Eq.~\eqref{eq:app_mem_cost} gives
$\Delta\langle F\rangle_{\rm cost}\simeq Cp_{2q}(\langle F\rangle_{\rm
ideal}-\tfrac12)$; setting this equal to $\Delta\langle F\rangle_{\rm
ben}$ gives
\begin{equation}
p_{2q}^{\rm crit}
\simeq
\frac{\Delta\langle F\rangle_{\rm ben}}{C\left(\langle F\rangle_{\rm ideal}-\tfrac12\right)}.
\label{eq:app_mem_breakeven_lin1}
\end{equation}
This approximation is valid when the internal noise itself is weak,
$Cp_{2q}^{\rm crit}\ll1$, and makes no assumption on the size of
$\Delta\langle F\rangle_{\rm ben}$. Alternatively, linearizing the
\emph{logarithm} in Eq.~\eqref{eq:app_mem_breakeven} directly, via
$\langle F\rangle_{\rm ideal}-\tfrac12=(\langle F\rangle_{\rm
ref}-\tfrac12)+\Delta\langle F\rangle_{\rm ben}$ and $\ln(1+u)\simeq u$
for $u=\Delta\langle F\rangle_{\rm ben}/(\langle F\rangle_{\rm
ref}-\tfrac12)\ll1$,
\begin{equation}
p_{2q}^{\rm crit}
\simeq
\frac{\Delta\langle F\rangle_{\rm ben}}{C\left(\langle F\rangle_{\rm ref}-\tfrac12\right)}.
\label{eq:app_mem_breakeven_lin2}
\end{equation}
This form instead requires the \emph{benefit itself} to be small
compared with the baseline. This is the relevant condition in the
small-external-noise regime, where $\Delta\langle F\rangle_{\rm
ben}\to0$ while $\langle F\rangle_{\rm ref}-\tfrac12\to\langle
F\rangle_{\rm ideal}-\tfrac12\to\tfrac12$ remains finite. Since
$\Delta\langle F\rangle_{\rm ben}>0$,
Eq.~\eqref{eq:app_mem_breakeven_lin1} slightly underestimates and
Eq.~\eqref{eq:app_mem_breakeven_lin2} slightly overestimates the exact
result. We use the exact Eq.~\eqref{eq:app_mem_breakeven} for all phase-diagram
boundaries;
Eqs.~\eqref{eq:app_mem_breakeven_lin1}--\eqref{eq:app_mem_breakeven_lin2}
are given only for intuition and are not used further below.

\subsection{Gate counts for the ABC-decomposed ansatz}
\label{app:mem_gatecounts}

The ansatz illustrated in Fig.~\ref{fig:qae_encoder_unitary} operates on $n+1$ qubits: $n$ code qubits and one ancilla. It comprises
$L+1$ layers of single-qubit rotations, each applying an $R_y$ and an
$R_z$ rotation to every qubit, for a total of $2(n+1)$ rotations per
layer, interleaved with $L$ entangling layers. Each entangling layer applies a controlled three-angle rotation ($C$-$U$)
to every ordered pair of qubits (control and target), giving $n(n+1)$
blocks per layer and a total of
\begin{equation}
N_{\rm blk} = L\,n(n+1)
\label{eq:app_mem_Nblk}
\end{equation}
controlled-unitary blocks across the entangling layers.
The $ABC$ decomposition of a controlled single-qubit unitary
\cite{Barenco1995,NielsenChuang2010} writes each block as
\begin{equation}
C\text{-}U
=
(A\otimes I)\,\mathrm{CX}\,(B\otimes I)\,\mathrm{CX}\,(C\otimes I),
\label{eq:app_mem_ABC}
\end{equation}
where $U=AXBXC$, with $A=R_zR_y$, $B=R_yR_z$, $C=R_z$: 2 CNOTs and 5
single-qubit rotations per block. Since the ansatz appears twice in
the memory protocol -- once as the encoder and once as its inverse --
\begin{equation}
N_{2q}(n,L) = 4\,N_{\rm blk} = 4Ln(n+1),
\label{eq:app_mem_N2q}
\end{equation}
\begin{align}
N_{1q}(n,L)
&=
2\left[5N_{\rm blk}+2(n+1)(L+1)\right]
\nonumber\\
&=
2\Big[5Ln(n+1)+2(n+1)(L+1)\Big],
\label{eq:app_mem_N1q}
\end{align}
the first term in brackets counting the 5 rotations per block from
Eq.~\eqref{eq:app_mem_ABC}, doubled for encoder and inverse, and the
second counting the $2(n+1)$-rotation single-qubit layers, of which
there are $L+1$ per direction. Substituting into $C_{\rm
count}=N_{2q}+\tfrac1{10}N_{1q}$,
\begin{align}
C_{\rm count}(n,L)
&=
2\left[\frac52Ln(n+1)+\frac15(n+1)(L+1)\right]
\nonumber\\
&\simeq
5\,L\,n(n+1),
\label{eq:app_mem_Ccount_scaling}
\end{align}
the entangling blocks contributing $\gtrsim96\%$ of the total.

Table~\ref{tab:app_mem_gatecounts} summarizes the resulting counts.
These are the theoretical counts from
Eqs.~\eqref{eq:app_mem_N2q}--\eqref{eq:app_mem_N1q}, prior to any
pruning of near-identity gates; the circuits actually executed, whose
gate counts are quoted in
Secs.~\ref{sec:memory_phaseflip}--\ref{sec:memory_steane}, can contain
a slightly smaller $N_{1q}$ once near-identity single-qubit rotations
and controlled-rotation blocks are removed. This pruning is most
visible for the smallest circuit (three-qubit code: 278 rather than
288 single-qubit rotations after pruning); for the larger circuits the
trained parameters leave few near-identity gates, and the pruned and
theoretical counts coincide. We use the theoretical, un-pruned $C_{\rm count}$ throughout this
appendix for a code-independent gate-count comparison. The ratio
$\eta=C_{\rm fit}/C_{\rm count}$ summarizes the difference between
the fitted decay and this estimate; it can reflect both error
propagation through the circuit and any pruning discrepancy.

\begin{table}[t]
\centering
\caption{Theoretical (un-pruned) circuit weight vs. fitted $C$, with $\eta=C_{\rm fit}/C_{\rm count}$.}
\label{tab:app_mem_gatecounts}
\begin{tabular}{lcccccc}
\hline
code & $n$ & $L$ & $N_{2q}$ & $N_{1q}$ & $C_{\rm count}$ & $\eta$ \\
\hline
phase-flip & 3 & 2 & 96 & 288 & 124.8 & 0.86 \\
perfect    & 5 & 3 & 360 & 996 & 459.6 & 0.79 \\
Steane     & 7 & 3 & 672 & 1808 & 852.8 & 0.70 \\
\hline
\end{tabular}
\end{table}

\subsection{Benefit under depolarizing external noise}
\label{app:mem_depol_benefit}

\subsubsection{Bloch-sphere averaging convention}
\label{app:mem_bloch_averages}

Every fidelity reported in this work is an average over the logical
Bloch sphere of input states. Parameterize a pure single-qubit state
as $|\psi(\vartheta,\varphi)\rangle=\cos(\vartheta/2)|0\rangle+e^{i
\varphi}\sin(\vartheta/2)|1\rangle$, with populations
$p_0=\cos^2(\vartheta/2)$, $p_1=\sin^2(\vartheta/2)$, drawn uniformly
from the sphere with measure $d\Omega/4\pi=\sin\vartheta\,d\vartheta\,
d\varphi/4\pi$. The Bloch-sphere average of a single-state fidelity
$F(\psi)=\langle\psi|\rho_{\rm out}(\psi)|\psi\rangle$ is then
\begin{equation}
\langle F\rangle
=
\int_0^{2\pi}\!\!d\varphi\int_0^{\pi}\!\!d\vartheta\,
\frac{\sin\vartheta}{4\pi}\,
F(\vartheta,\varphi).
\label{eq:app_mem_bloch_measure}
\end{equation}
Two moments recur throughout this appendix. Since $p_0p_1=\tfrac14
\sin^2\vartheta$ is $\varphi$-independent, the $\varphi$-integral
contributes a trivial factor of $2\pi$, leaving
\begin{equation}
\langle p_0p_1\rangle
=
\frac18\int_0^\pi\sin^3\vartheta\,d\vartheta
=
\frac18\cdot\frac43
=
\frac16,
\label{eq:app_mem_p0p1_avg}
\end{equation}
and, using $p_0+p_1=1$ identically,
\begin{equation}
\langle p_0^2+p_1^2\rangle
=
\langle(p_0+p_1)^2\rangle-2\langle p_0p_1\rangle
=
1-\frac26=\frac23.
\label{eq:app_mem_p0sq_avg}
\end{equation}
Equivalently, since $r_x^2+r_y^2+r_z^2=1$ for a pure state and the
uniform measure treats the three axes symmetrically,
$\langle r_x^2\rangle=\langle r_y^2\rangle=\langle r_z^2\rangle=
\tfrac13$.

\subsubsection{Bare qubit}
\label{app:mem_bare_depol}

\paragraph{Step 1: the shrink factor of one round of noise.} Write
$\rho=\tfrac12(I+\boldsymbol r\cdot\boldsymbol\sigma)$, with Bloch vector
$\boldsymbol r=(r_x,r_y,r_z)$ and $\boldsymbol\sigma=(X,Y,Z)$. Each Pauli conjugation
leaves one Bloch component unchanged and flips the sign of the other
two (e.g. $X\rho X$ preserves $r_x$ but sends $r_y,r_z\to-r_y,-r_z$),
so summing all three conjugations gives the compact identity
\begin{equation}
X\rho X+Y\rho Y+Z\rho Z=\frac12\left[3I-\boldsymbol r\cdot\boldsymbol\sigma\right].
\label{eq:app_mem_pauli_sum}
\end{equation}
The single-qubit depolarizing channel
$\mathcal{E}_p(\rho)=(1-p)\rho+\tfrac{p}{3}(X\rho X+Y\rho Y+Z\rho Z)$
therefore acts on the Bloch vector as
\begin{align}
\mathcal{E}_p(\rho)
&=
(1-p)\cdot\frac12(I+\boldsymbol r\cdot\boldsymbol\sigma)
+
\frac{p}{3}\cdot\frac12\left[3I-\boldsymbol r\cdot\boldsymbol\sigma\right]
\nonumber\\
&=
\frac12\left[I+\lambda\,\boldsymbol r\cdot\boldsymbol\sigma\right],
\qquad
\lambda\equiv1-\frac43p.
\label{eq:app_mem_shrink_derivation}
\end{align}
The channel leaves the Bloch \emph{direction} unchanged and rescales
its \emph{length} by $\lambda$. Thus, $\lambda$ is the shrink factor,
with $\lambda=1$ corresponding to no damage and $\lambda=0$ to a state
collapsed to the center of the sphere.

\paragraph{Step 2: composing two rounds.} Because one round of noise
simply multiplies the Bloch vector by $\lambda$, two independent
rounds multiply the two shrink factors, $\lambda_{\rm tot}=\lambda^2$.
It is convenient to express this composite shrinkage as an
\emph{effective single round} at some rate $p_{\rm eff}$, defined by
$\lambda_{\rm tot}\equiv1-\tfrac43p_{\rm eff}$. Substituting
$\lambda=1-\tfrac43p_{\rm ext}$ for each of the two identical rounds,
\begin{align}
p_{\rm eff}
&=
\frac34\left(1-\lambda^2\right)
=
\frac34\left[1-\left(1-\frac43p_{\rm ext}\right)^2\right]
\nonumber\\
&=
2p_{\rm ext}-\frac43p_{\rm ext}^2.
\label{eq:app_mem_peff_bare}
\end{align}
Thus, the two storage intervals are exactly equivalent to a single
application of $\mathcal{E}_{p_{\rm eff}}$.

\paragraph{Step 3: averaging the fidelity.} Sandwiching
$\mathcal{E}_{p_{\rm eff}}(\rho)$ between $\langle\psi|$ and
$|\psi\rangle$, using $\langle\psi|X\rho X|\psi\rangle= |\langle \psi|X|\psi \rangle|^2=r_x^2$ (and
cyclically for $Y,Z$) and $r_x^2+r_y^2+r_z^2=1$ for a pure state,
\begin{equation}
F(\psi)
=
(1-p_{\rm eff})+\frac{p_{\rm eff}}{3}\left(r_x^2+r_y^2+r_z^2\right)
=
1-\frac23p_{\rm eff},
\label{eq:app_mem_fidelity_single_state}
\end{equation}
independent of $|\psi\rangle$: every state on the Bloch sphere is
damaged by exactly the same amount, so the average over
Eq.~\eqref{eq:app_mem_bloch_measure} is trivial and
\begin{equation}
\langle F\rangle_{\rm bare}(p_{\rm ext})
=
1-\frac23p_{\rm eff}
=
1-\frac43p_{\rm ext}+\frac89p_{\rm ext}^2,
\label{eq:app_mem_Fbare_depol}
\end{equation}
using Eq.~\eqref{eq:app_mem_peff_bare}. 

\subsubsection{Uncorrected encoded logical qubit}
\label{app:mem_uncorr_depol}

For an encoded qubit, the relevant quantity is not the fidelity of the
$n$-qubit state itself, but whether the \emph{logical} qubit survives
syndrome extraction and decoding. This requires the full probability
distribution over $n$-qubit error patterns rather than an averaged
density matrix.

\paragraph{Step 1: probability of an error pattern.} Model the two
combined intervals by a single effective depolarizing channel of
strength $p_{\rm eff}$ acting independently on each of the $n$
physical qubits. An error $E=E_1\otimes\cdots\otimes E_n$ of weight
$w(E)$ (number of qubits with $E_j\neq I$) then occurs with
probability
\begin{equation}
\mathrm{Pr}(E)
=
(1-p_{\rm eff})^{n-w(E)}\left(\frac{p_{\rm eff}}{3}\right)^{w(E)}.
\label{eq:app_mem_Pr_E}
\end{equation}

\paragraph{Step 2: the correctable set is larger than it may appear.} Let
$A=\{E: R_{s(E)}E\in\mathcal{S}\}$ be the set of errors the decoder
corrects successfully. Multiplying $E$ by any stabilizer $S\in
\mathcal{S}$ gives a new error with the same syndrome and the same effect on any codeword (since $S|\psi\rangle_L=|\psi\rangle_L$), so if
$E$ is correctable, its entire stabilizer coset is too. Since each of
the $2^{n-k}$ syndromes corresponds to one such coset of size
$2^{n-k}$,
\begin{equation}
|A| = 4^{n-k}.
\label{eq:app_mem_A_size}
\end{equation}
This is generally far more than $n$: for instance, in the perfect
code, the weight-1 error $X_5$ times the stabilizer $S_1=X_1Z_2Z_3X_4$ gives
the weight-5 correctable pattern $X_1Z_2Z_3X_4X_5$. 

\paragraph{Step 3: logical error probability.} Let $A_w$ denote the
number of correctable patterns of weight $w$. Grouping the $A_w$
equal-weight patterns and using Eq.~\eqref{eq:app_mem_Pr_E}, the logical error probability $p_L$ can be computed as
\begin{equation}
p_L
=
1-\sum_{w=0}^n A_w\,(1-p_{\rm eff})^{n-w}\left(\frac{p_{\rm eff}}{3}\right)^w.
\label{eq:app_mem_pL_depol}
\end{equation}
For the $[[5,1,3]]$ perfect code, $\{A_w\}_{w=0}^5=\{1,15,0,60,135,45\}$;
for the $[[7,1,3]]$ Steane code,
$\{A_w\}_{w=0}^7=\{1,21,42,252,609,1281,1428,462\}$.

\paragraph{Step 4: fidelity.} When decoding fails, the residual
logical error is equally likely to be $X_L$, $Y_L$, or $Z_L$, because
the depolarizing channel and the stabilizer group of both codes are
symmetric under permuting $X,Y,Z$. The decoded channel therefore acts
on the logical qubit exactly like a single-qubit depolarizing channel
of strength $p_L$, so the same Bloch-sphere argument as
Sec.~\ref{app:mem_bare_depol}, Step 3, applies directly:
\begin{align}
\langle F\rangle_{\rm uncorr}
&=
1-\frac23p_L
\nonumber\\
&=
\frac13+\frac23\sum_{w=0}^n A_w\,(1-p_{\rm eff})^{n-w}
\left(\frac{p_{\rm eff}}{3}\right)^w.
\label{eq:app_mem_Funcorr_exact}
\end{align}

\paragraph{Step 5: quadratic expansion (small-noise regime).}
Using $A_0=1$, $A_1=3n$ (every single-qubit error is correctable) and
expanding each of the $w=0,1,2$ terms of
Eq.~\eqref{eq:app_mem_Funcorr_exact} to $O(p_{\rm eff}^2)$, the
linear-in-$p_{\rm eff}$ contributions cancel between the $w=0$ and
$w=1$ terms, leaving
\begin{equation}
\sum_{w=0}^n A_w(1-p_{\rm eff})^{n-w}\!\left(\frac{p_{\rm eff}}{3}\right)^w
=
1-\frac{N_2^{\rm fail}}{9}p_{\rm eff}^2+O(p_{\rm eff}^3),
\label{eq:app_mem_N2fail_def}
\end{equation}
where $N_2\equiv\tfrac92n(n-1)$ is the total number of weight-2 Pauli
errors ($\binom{n}{2}$ qubit pairs, $9$ Pauli combinations each) and
$N_2^{\rm fail}\equiv N_2-A_2$ is the number of these that are
\emph{not} correctable. Using $p_{\rm eff}\simeq2p_{\rm ext}$,
\begin{equation}
\langle F\rangle_{\rm uncorr}
\simeq
1-\frac{8}{27}N_2^{\rm fail}\,p_{\rm ext}^2
\qquad(p_{\rm ext}\ll1).
\label{eq:app_mem_Funcorr_quad}
\end{equation}
Physically, the decoder removes every weight-one error exactly, so the
leading source of logical failure is a weight-two error, whose
probability is quadratic in $p_{\rm ext}$.

\subsubsection{Ideal SRL recovery: residual leakage and quadratic benefit}
\label{app:mem_ideal_depol}

We now repeat the preceding analysis for a noise-free SRL recovery
inserted between the two storage intervals.

\paragraph{Modeling imperfect recovery.} A perfect mid-storage
recovery would erase the first interval's error entirely, so that
only the second interval's error, of strength $p_{\rm ext}$, reaches
the final decoder. Since the learned recovery need not be perfect, we
instead let it leave behind a fraction $\epsilon\in[0,1]$ of the first
interval's error rate: $\epsilon=0$ is perfect recovery, $\epsilon=1$
is no recovery at all. Unlike
$p_{\rm eff}$ for the uncorrected baseline, $\epsilon$ is not
predicted by this model; it is a property of how well the trained
network performs, extracted directly from the simulated data.

\paragraph{Step 1: effective error rate.} Repeating the shrink-factor
composition of Eq.~\eqref{eq:app_mem_peff_bare}, now with two
\emph{unequal} rounds of strengths $\epsilon p_{\rm ext}$ and
$p_{\rm ext}$,
\begin{align}
p_{\rm eff}^{\rm QAE}
&=
\frac34\left[1-\left(1-\frac43\epsilon p_{\rm ext}\right)
\left(1-\frac43p_{\rm ext}\right)\right]
\nonumber\\
&=
(1+\epsilon)p_{\rm ext}-\frac43\epsilon p_{\rm ext}^2,
\label{eq:app_mem_peff_QAE}
\end{align}
which reduces to Eq.~\eqref{eq:app_mem_peff_bare} at $\epsilon=1$, as
it must.

\paragraph{Step 2: model fidelity.} Since
Eq.~\eqref{eq:app_mem_Funcorr_exact} makes no assumption about the
origin of $p_{\rm eff}$, substituting $p_{\rm eff}^{\rm QAE}$ in its
place gives the model fidelity of the noise-free SRL recovery,
\begin{equation}
\langle F\rangle_{\rm ideal}
=
\frac13+\frac23\sum_{w=0}^n A_w\,\big(1-p_{\rm eff}^{\rm QAE}\big)^{n-w}
\left(\frac{p_{\rm eff}^{\rm QAE}}{3}\right)^w.
\label{eq:app_mem_Fideal_exact}
\end{equation}

\paragraph{Step 3: extracting $\epsilon$.} Because
$p_{\rm eff}^{\rm QAE}$ in Eq.~\eqref{eq:app_mem_Fideal_exact} depends
on $\epsilon$, which is unknown in advance, we invert this dependence
from the simulated data at each sampled $p_{\rm ext}$ in three steps.
First, since the right-hand side of Eq.~\eqref{eq:app_mem_Fideal_exact}
is monotonically decreasing in $p_{\rm eff}^{\rm QAE}$, the equation has a unique root,
found by bisection, giving $p_{\rm eff}^{\rm QAE}(p_{\rm ext})$ for each sampled $p_{\rm ext}$.
Second, Eq.~\eqref{eq:app_mem_peff_QAE} is linear in $\epsilon$, so it
can be inverted in closed form, with no further root-finding required:
\begin{equation}
\epsilon(p_{\rm ext})
=
\frac{p_{\rm eff}^{\rm QAE}(p_{\rm ext})-p_{\rm ext}}
{p_{\rm ext}\big(1-\tfrac43p_{\rm ext}\big)}.
\label{eq:app_mem_epsilon_extract}
\end{equation}
Third, since $\epsilon$ is only obtained at the sampled values of
$p_{\rm ext}$, its value at any intermediate point is obtained by
linear interpolation,
\begin{equation}
\epsilon(p_{\rm ext})
=
\epsilon_1+\frac{\epsilon_2-\epsilon_1}{p_{{\rm ext},2}-p_{{\rm ext},1}}
\big(p_{\rm ext}-p_{{\rm ext},1}\big),
\label{eq:app_mem_epsilon_interp}
\end{equation}
for $p_{{\rm ext},1}<p_{\rm ext}<p_{{\rm ext},2}$, giving a
piecewise-linear $\epsilon(p_{\rm ext})$ over the full sampled range.

\paragraph{Step 4: quadratic expansion (small-noise regime).} To confirm that the benefit of the noise-free SRL recovery is likewise dominated by quadratic terms in $p_{\rm ext}$, we further expand Eq.~\eqref{eq:app_mem_Fideal_exact} to quadratic order in $p_{\rm ext}$. Since $p_{\rm eff}^{\rm QAE}\simeq(1+\epsilon)p_{\rm ext}$ to leading order, the same quadratic-expansion argument as in Sec.~\ref{app:mem_uncorr_depol}, Step 5, applies with $p_{\rm eff}\to(1+\epsilon)p_{\rm ext}$, yielding
\begin{equation}
\langle F\rangle_{\rm ideal}
\simeq
1-\frac{2}{27}(1+\epsilon)^2N_2^{\rm fail}\,p_{\rm ext}^2.
\label{eq:app_mem_Fideal_quad}
\end{equation}

\paragraph{Step 5: the two benefit functions.} Subtracting
Eq.~\eqref{eq:app_mem_Funcorr_quad},
\begin{align}
\Delta\langle F\rangle_{\rm ben}^{\rm unc}
&\equiv
\langle F\rangle_{\rm ideal}-\langle F\rangle_{\rm uncorr}
\nonumber\\
&\simeq
\frac{2}{27}N_2^{\rm fail}\left[4-(1+\epsilon)^2\right]p_{\rm ext}^2.
\label{eq:app_mem_alpha_derivation}
\end{align}
Since $\epsilon$ itself depends on $p_{\rm ext}$ in a way not captured
by this simple model, we fit this scaling to the four smallest sampled
$p_{\rm ext}$ values rather than evaluating
Eq.~\eqref{eq:app_mem_alpha_derivation} symbolically,
\begin{equation}
\Delta\langle F\rangle_{\rm ben}^{\rm unc}\simeq\alpha_n\,p_{\rm ext}^2,
\label{eq:app_mem_alpha_def}
\end{equation}
giving $\alpha_5\approx12$, $\alpha_7\approx19$, i.e.
$\alpha_n\simeq0.13\,N_2^{\rm fail}(n)$. Subtracting instead
Eq.~\eqref{eq:app_mem_Fbare_depol} defines the benefit relative to the
bare qubit,
\begin{equation}
\Delta\langle F\rangle_{\rm ben}^{\rm bare}
\equiv
\langle F\rangle_{\rm ideal}-\langle F\rangle_{\rm bare}
\simeq
\frac43p_{\rm ext}-\beta_n\,p_{\rm ext}^2,
\label{eq:app_mem_beta_def}
\end{equation}
with $\beta_5\approx10$, $\beta_7\approx18$, again fitted directly.

\subsection{Benefit under correlated-dephasing external noise}
\label{app:mem_dephasing_benefit}

The computational-basis phase mask $\Phi_{ab}$ for $n$ qubits under
the correlated Gaussian dephasing model was derived in full in
Appendix~\ref{app:correlated_dephasing}
[Eqs.~\eqref{eq:app_z_eigenvalues}--\eqref{eq:app_phase_mask}]; we use
it directly without repeating that derivation. This section shows how
that single-interval result combines with the two-interval memory
protocol and the phase-flip code's decoding to give $\langle
F\rangle_{\rm bare}$, $\langle F\rangle_{\rm uncorr}$, and $\langle
F\rangle_{\rm ideal}$.

\subsubsection{Composing two intervals}
\label{app:mem_deph_compose}

Two properties of the noise model in Eq.~\eqref{eq:correlated_gaussian_model}
are used repeatedly below: the distribution of a linear combination of
the $n$ angles \emph{within} one interval, and the way the angles from
two independent intervals combine. We establish both here.

\paragraph{Linear combinations within one interval.} For any real
coefficient vector $\boldsymbol{a}\in\mathbb{R}^n$, the scalar
$\sum_ja_j\theta_j$ is Gaussian, being a linear combination of jointly
Gaussian variables. Its mean follows from linearity of expectation,
\begin{equation}
\mathbb{E}\Big[\sum_ja_j\theta_j\Big] = \mu\sum_ja_j,
\label{eq:app_mem_lemma1_mean}
\end{equation}
and its variance follows from the definition of the covariance
matrix, $\mathrm{Var}(\sum_ja_j\theta_j)=\boldsymbol{a}^{\mathsf T}
\Sigma\boldsymbol{a}$; substituting $\Sigma_{ij}=\sigma^2[(1-\rho_c)
\delta_{ij}+\rho_c]$,
\begin{equation}
\mathrm{Var}\Big(\sum_ja_j\theta_j\Big)
=
\sigma^2(1-\rho_c)\sum_ja_j^2+\sigma^2\rho_c\Big(\sum_ja_j\Big)^2.
\label{eq:app_mem_lemma1_var}
\end{equation}
Only $\sum_ja_j$ and $\sum_ja_j^2$ enter, not the individual labels,
as required by exchangeability.

\paragraph{Composing two intervals.} For two independent intervals
with angle vectors $\boldsymbol{\theta}^{(1)},\boldsymbol{\theta}^{(2)}$,
each with mean $\mu\boldsymbol{1}$ and covariance $\Sigma$, the
accumulated angle is $\boldsymbol{\Theta}=\boldsymbol{\theta}^{(1)}+
\boldsymbol{\theta}^{(2)}$. Means add directly,
$\mathbb{E}[\boldsymbol{\Theta}]=2\mu\boldsymbol{1}$; for the
covariance, writing $\delta_i^{(k)}=\theta_i^{(k)}-\mu$, independence
kills the cross terms $\mathbb{E}[\delta_i^{(1)}\delta_j^{(2)}]=0$,
leaving only the two diagonal contributions,
\begin{equation}
\mathrm{Cov}(\boldsymbol{\Theta})
=
\mathbb{E}\big[(\delta^{(1)}{+}\delta^{(2)})(\delta^{(1)}{+}\delta^{(2)})^{\mathsf T}\big]
=
2\Sigma.
\label{eq:app_mem_lemma2_proof}
\end{equation}
Since $2\Sigma$ retains the same $(1-\rho_c)I+\rho_cJ$ structure,
the composite $\boldsymbol{\Theta}$ remains exchangeable with the
same $\rho_c$. Thus, every single-interval moment formula derived
below can be reused for the two-interval composite by substituting
$\mu\to2\mu$ and $\sigma^2\to2\sigma^2$.

\subsubsection{Fidelity depends only on populations}
\label{app:mem_deph_populations}

For $\rho_{ab}=\psi_a\psi_b^*$, the state fidelity is
\begin{equation}
F(\psi)
=
\sum_{a,b}\Phi_{ab}\,p_ap_b,
\qquad
p_a=|\psi_a|^2,
\label{eq:app_mem_F_psi}
\end{equation}
depending on $|\psi\rangle$ only through its populations -- all
amplitude phases cancel. Since $\Phi_{ba}=\Phi_{ab}^*$
(Appendix~\ref{app:correlated_dephasing}) and $p_ap_b$ is symmetric,
pairing the $(a,b)$ and $(b,a)$ terms leaves only the real part,
\begin{equation}
F(\psi) = \sum_{a,b}\mathrm{Re}(\Phi_{ab})\,p_ap_b.
\label{eq:app_mem_F_realpart}
\end{equation}

\subsubsection{Bare qubit}
\label{app:mem_bare_dephasing}

For a single qubit ($n=1$), the only off-diagonal matrix elements are
$\Phi_{01}$ and $\Phi_{10}$, with difference vectors $d_1^{(01)}=-d^{(10)}_1=1$ [Eq.~\eqref{eq:app_phase_difference_vector}], so $w_{01}= w_{10} = m_{01}^2=1$
in Eq.~\eqref{eq:app_phase_mask} regardless of $\rho_c$, giving
\begin{equation}
\Phi_{01} = e^{-i\mu}e^{-\sigma^2/2}, \qquad \Phi_{10} = e^{i\mu}e^{-\sigma^2/2}
\label{eq:app_mem_Phi01_single}
\end{equation}
per interval, with $\Phi_{00}=\Phi_{11}=1$ (a diagonal element has
$d_1^{(aa)}=0$). Composing two intervals ($\mu\to2\mu$, $\sigma^2\to2\sigma^2$
by the composition rule of Sec.~\ref{app:mem_deph_compose}),
\begin{equation}
\Phi_{01} = e^{-2i\mu}e^{-\sigma^2}, \qquad \Phi_{10} = e^{2i\mu}e^{-\sigma^2}.
\label{eq:app_mem_Phi01_bare}
\end{equation}
Writing out Eq.~\eqref{eq:app_mem_F_psi} explicitly for the two basis
states $a,b\in\{0,1\}$,
\begin{align}
F(\psi)
&=
\Phi_{00}p_0^2+\Phi_{01}p_0p_1+\Phi_{10}p_1p_0+\Phi_{11}p_1^2
\nonumber\\
&=
p_0^2+p_1^2+\big(\Phi_{01}+\Phi_{01}^*\big)p_0p_1
\nonumber\\
&=
p_0^2+p_1^2+2\cos(2\mu)e^{-\sigma^2}p_0p_1,
\label{eq:app_mem_F_bare_expand}
\end{align}
using $\Phi_{10}=\Phi_{01}^*$ and Eq.~\eqref{eq:app_mem_Phi01_bare}.
Averaging with $\langle p_0^2+p_1^2\rangle=2/3$ and $\langle
p_0p_1\rangle=1/6$ from Sec.~\ref{app:mem_bloch_averages},
\begin{equation}
\langle F\rangle_{\rm bare}(\sigma)
=
\frac23+\frac13\cos(2\mu)e^{-\sigma^2}.
\label{eq:app_mem_Fbare_dephasing}
\end{equation}
As $\sigma\to0$, $\langle F\rangle_{\rm bare}\to(2+\cos2\mu)/3<1$.
The residual infidelity is the deterministic rotation by $2\mu$ discussed
in Sec.~\ref{sec:memory_phaseflip}, rather than a truncation artifact;
Eq.~\eqref{eq:app_mem_Fbare_dephasing} is exact.

\subsubsection{Encoded logical qubit: flip-pattern expansion}
\label{app:mem_encoded_dephasing}

Similar to the depolarizing case (Sec.~\ref{app:mem_uncorr_depol}), the
relevant quantity for the encoded qubit is not the fidelity of the
three-qubit state itself, since the protocol applies
$\mathcal{R}_{\mathrm{QEC}}$ at the end to project the register back
onto a single logical qubit; what matters instead is the logical
effect of the noise, i.e.\ whether syndrome extraction and
majority-vote decoding correctly recover the encoded qubit. For the
phase-flip code, $|+_L\rangle=|{+}{+}{+}\rangle$,
$|-_L\rangle=|{-}{-}{-}\rangle$, $Z_L=Z_1Z_2Z_3$: in the $\pm$ basis
each $Z_j$ acts as a bit flip, so this requires the full probability
of each three-qubit flip pattern, not merely the state fidelity of
Sec.~\ref{app:mem_deph_populations}.

\paragraph{Step 1: expanding the noise unitary into flip amplitudes.}
Since $U(\Theta)=e^{-i\Theta Z/2}=\cos(\Theta/2)I-i\sin(\Theta/2)Z$,
each qubit's rotation is a superposition of "no flip" and "flip".
Expanding the tensor product over the three qubits and collecting
terms by which subset of qubits flipped,
\begin{equation}
U(\Theta_1,\Theta_2,\Theta_3)
=
\sum_{\mathcal{F}\subseteq\{1,2,3\}} A_{\mathcal{F}}\,Z_{\mathcal{F}},
\qquad
Z_{\mathcal{F}}\equiv\prod_{j\in\mathcal{F}}Z_j,
\label{eq:app_mem_flip_expansion}
\end{equation}
with amplitude
\begin{equation}
A_{\mathcal{F}}
=
\prod_{j\in\mathcal{F}}\left[-i\sin\!\frac{\Theta_j}{2}\right]
\prod_{j\notin\mathcal{F}}\cos\!\frac{\Theta_j}{2}.
\label{eq:app_mem_AF_def}
\end{equation}
For a fixed realization of the noise angles, $|A_{\mathcal{F}}|^2$ is
the probability of the flip pattern $\mathcal{F}$. Averaging over the
full multivariate Gaussian distribution of $(\Theta_1,\Theta_2,\Theta_3)$
then gives the noise-averaged probability of that pattern,
\begin{equation}
Q(\mathcal{F})
=
\mathbb{E}\left[|A_{\mathcal{F}}|^2\right].
\label{eq:app_mem_Q_F}
\end{equation}

\paragraph{Step 2: converting to full-angle cosines.} Taking the
modulus squared in Eq.~\eqref{eq:app_mem_AF_def} removes the factors
of $i$, leaving
\begin{equation}
|A_{\mathcal{F}}|^2
=
\prod_{j\in\mathcal{F}}\sin^2\!\frac{\Theta_j}{2}
\prod_{j\notin\mathcal{F}}\cos^2\!\frac{\Theta_j}{2}.
\label{eq:app_mem_AF_squared}
\end{equation}
Using the half-angle identities $\sin^2(\Theta/2)=(1-\cos\Theta)/2$
and $\cos^2(\Theta/2)=(1+\cos\Theta)/2$, each factor becomes
$(1+\epsilon_j\cos\Theta_j)/2$ with $\epsilon_j=-1$ for $j\in
\mathcal{F}$ and $\epsilon_j=+1$ otherwise, so
\begin{equation}
|A_{\mathcal{F}}|^2
=
\frac18\prod_{j=1}^3\left(1+\epsilon_j\cos\Theta_j\right).
\label{eq:app_mem_AF_product}
\end{equation}

\paragraph{Step 3: expanding the product and defining the three
moments.} Expanding the product of three binomials in
Eq.~\eqref{eq:app_mem_AF_product} gives:
\begin{align}
\prod_{j=1}^3\left(1+\epsilon_j\cos\Theta_j\right)
&=
1
+\sum_j\epsilon_j\cos\Theta_j
\nonumber\\
&\quad
+\sum_{i<j}\epsilon_i\epsilon_j\cos\Theta_i\cos\Theta_j
\nonumber\\
&\quad
+\epsilon_1\epsilon_2\epsilon_3\cos\Theta_1\cos\Theta_2\cos\Theta_3.
\label{eq:app_mem_product_expand}
\end{align}
Taking the expectation term by term, and using exchangeability of the
angle distribution, we define
three noise moments:
\begin{align}
\chi_1&\equiv\mathbb{E}[\cos\Theta_j],
\label{eq:app_mem_chi_def_1}\\
\chi_2&\equiv\mathbb{E}[\cos\Theta_i\cos\Theta_j]\quad(i\neq j),
\label{eq:app_mem_chi_def_2}\\
\chi_3&\equiv\mathbb{E}[\cos\Theta_1\cos\Theta_2\cos\Theta_3].
\label{eq:app_mem_chi_def_3}
\end{align}
Combining Eqs.~\eqref{eq:app_mem_Q_F},~\eqref{eq:app_mem_AF_product},
and~\eqref{eq:app_mem_product_expand},
\begin{equation}
Q(\mathcal{F})
=
\frac18\Big[1+\Big(\textstyle\sum_j\epsilon_j\Big)\chi_1
+\Big(\textstyle\sum_{i<j}\epsilon_i\epsilon_j\Big)\chi_2
+\epsilon_1\epsilon_2\epsilon_3\,\chi_3\Big].
\label{eq:app_mem_Q_F_expanded}
\end{equation}
We next evaluate $\chi_1,\chi_2,\chi_3$ explicitly and use Eq.~\eqref{eq:app_mem_Q_F_expanded} to obtain
the logical error probability.

\subsubsection{Evaluating the three noise moments}
\label{app:mem_three_moments}

\paragraph{The basic tool.} For a single real Gaussian random variable
$X$ with mean $m_X$ and variance $v_X$, the characteristic function of
a Gaussian gives
\begin{equation}
\mathbb{E}[\cos X] = \cos(m_X)\,e^{-v_X/2}.
\label{eq:app_mem_cos_gaussian}
\end{equation}
Because $\chi_2$ and $\chi_3$ involve \emph{products} of cosines of
different angles, we first rewrite each product as a sum of cosines of
single linear combinations of angles using
\begin{align}
\cos A\cos B &= \frac12\big[\cos(A{+}B)+\cos(A{-}B)\big],
\label{eq:app_mem_prodsum2}\\
\cos A\cos B\cos C
&=
\frac14\big[\cos(A{+}B{+}C)+\cos(A{+}B{-}C)
\nonumber\\
&\quad
+\cos(A{-}B{+}C)+\cos(-A{+}B{+}C)\big].
\label{eq:app_mem_prodsum3}
\end{align}
Each such combination $\sum_ja_j\Theta_j$ is itself Gaussian, with
mean and variance given by the general rule of
Sec.~\ref{app:mem_deph_compose} [Eqs.~\eqref{eq:app_mem_lemma1_mean}--\eqref{eq:app_mem_lemma1_var}],
here written for $\Theta$ with per-qubit mean $m$ and variance $v$.
Evaluating this rule for the five combinations that appear in the noise moments,
\begin{align}
\Theta_j:&\quad \text{mean }m,\ \text{var }v,
\nonumber\\
\Theta_i{+}\Theta_j:&\quad \text{mean }2m,\ \text{var }2v(1+\rho_c),
\nonumber\\
\Theta_i{-}\Theta_j:&\quad \text{mean }0,\ \text{var }2v(1-\rho_c),
\nonumber\\
\Theta_1{+}\Theta_2{+}\Theta_3:&\quad \text{mean }3m,\ \text{var }3v(1+2\rho_c),
\nonumber\\
\Theta_i{+}\Theta_j{-}\Theta_k:&\quad \text{mean }m,\ \text{var }v(3-2\rho_c).
\label{eq:app_mem_moment_list}
\end{align}

\paragraph{$\chi_1$.} Applying Eq.~\eqref{eq:app_mem_cos_gaussian}
directly to $\Theta_j$,
\begin{equation}
\chi_1 = \cos(m)\,e^{-v/2}.
\label{eq:app_mem_chi1}
\end{equation}

\paragraph{$\chi_2$.} Using Eq.~\eqref{eq:app_mem_prodsum2} with
$A=\Theta_i$, $B=\Theta_j$, then substituting the sum and difference
moments of Eq.~\eqref{eq:app_mem_moment_list} into
Eq.~\eqref{eq:app_mem_cos_gaussian},
\begin{equation}
\chi_2
=
\frac12\Big[\cos(2m)\,e^{-v(1+\rho_c)}+e^{-v(1-\rho_c)}\Big].
\label{eq:app_mem_chi2}
\end{equation}

\paragraph{$\chi_3$.} In Eq.~\eqref{eq:app_mem_prodsum3}, the last
three terms are related purely by relabeling which qubit carries the
minus sign, and are therefore identical under the exchangeable law;
their sum equals $3$ times any one of them. Using
$(A,B,C)=(\Theta_1,\Theta_2,\Theta_3)$ and the triple-sum and mixed
moments of Eq.~\eqref{eq:app_mem_moment_list},
\begin{align}
\chi_3
&=
\frac14\Big[\cos(3m)\,e^{-\frac32v(1+2\rho_c)}
\nonumber\\
&\qquad+3\cos(m)\,e^{-\frac12v(3-2\rho_c)}\Big].
\label{eq:app_mem_chi3}
\end{align}

\subsubsection{Decoder failure condition and the logical error
probability}
\label{app:mem_majority_vote}

We now use $Q(\mathcal{F})$ to obtain the logical error probability
$p_L$. A logical error occurs when two or three qubits flip. A single flip on
qubit $k$ and a double flip on the complementary pair produce the same
syndrome, so the decoder cannot distinguish them and applies the
lower-weight correction. The failing patterns are therefore
$\mathcal{F}\in\{\{1,2\},\{1,3\},\{2,3\},\{1,2,3\}\}$. The logical
error probability is thus
\begin{equation}
p_L
=
Q(\{1,2\})+Q(\{1,3\})+Q(\{2,3\})+Q(\{1,2,3\}).
\label{eq:app_mem_pL_sum_def}
\end{equation}

To evaluate the right-hand side, we need the coefficients
$\sum_j\epsilon_j$, $\sum_{i<j}\epsilon_i\epsilon_j$, and
$\epsilon_1\epsilon_2\epsilon_3$ entering
Eq.~\eqref{eq:app_mem_Q_F_expanded} for each failing pattern. For any
two-element $\mathcal{F}$, two of the $\epsilon_j$ equal $-1$ and one
equals $+1$; for $\mathcal{F}=\{1,2,3\}$, all three equal $-1$. This
gives the sign patterns of Table~\ref{tab:app_mem_signs}.

\begin{table}[t]
\centering
\caption{Sign combinations entering Eq.~\eqref{eq:app_mem_Q_F_expanded}
for the four failing flip patterns.}
\label{tab:app_mem_signs}
\begin{tabular}{lccc}
\hline
$\mathcal{F}$ & $\sum_j\epsilon_j$ & $\sum_{i<j}\epsilon_i\epsilon_j$ & $\epsilon_1\epsilon_2\epsilon_3$ \\
\hline
any pair $\{i,j\}$ & $-1$ & $-1$ & $+1$ \\
$\{1,2,3\}$ & $-3$ & $+3$ & $-1$ \\
\hline
\end{tabular}
\end{table}

Substituting these signs into Eq.~\eqref{eq:app_mem_Q_F_expanded},
\begin{align}
8\,Q(\{i,j\}) &= 1-\chi_1-\chi_2+\chi_3,
\label{eq:app_mem_Qtwo}\\
8\,Q(\{1,2,3\}) &= 1-3\chi_1+3\chi_2-\chi_3.
\label{eq:app_mem_Qthree}
\end{align}
Summing the three copies of Eq.~\eqref{eq:app_mem_Qtwo} and
Eq.~\eqref{eq:app_mem_Qthree}, as required by
Eq.~\eqref{eq:app_mem_pL_sum_def},
\begin{align}
8\,p_L
&=
3\left(1-\chi_1-\chi_2+\chi_3\right)
+\left(1-3\chi_1+3\chi_2-\chi_3\right)
\nonumber\\
&=
4-6\chi_1+2\chi_3,
\label{eq:app_mem_pL_sum}
\end{align}
where the $\chi_2$ terms cancel exactly. Hence
\begin{equation}
p_L = \frac12-\frac34\chi_1+\frac14\chi_3.
\label{eq:app_mem_pL_final}
\end{equation}

\subsubsection{From logical error probability to reported fidelity}
\label{app:mem_pL_to_F}

After syndrome extraction and correction, the logical channel is
\[
\rho_L\mapsto(1-p_L)\rho_L+p_LZ_L\rho_LZ_L
-i\overline{h}[Z_L,\rho_L].
\]
For a pure logical
state, the coherent contribution does not enter the fidelity,
since $\langle\psi|[Z_L,\rho_L]|\psi\rangle=0$. Thus,
\[
F(\psi)=(1-p_L)+p_L|\langle\psi|Z_L|\psi\rangle|^2
=(1-p_L)+p_Lr_z^2.
\]
Averaging over the logical Bloch sphere using
$\langle r_z^2\rangle=1/3$,
\begin{equation}
\langle F\rangle = 1-\frac23p_L = \frac23+\frac{\chi_1}{2}-\frac{\chi_3}{6}.
\label{eq:app_mem_F_from_pL}
\end{equation}

\subsubsection{Uncorrected encoded logical qubit}
\label{app:mem_uncorr_dephasing}

The uncorrected baseline follows from Eq.~\eqref{eq:app_mem_F_from_pL},
evaluated using the accumulated two-interval statistics
$m=2\mu$ and $v=2\sigma^2$ [Sec.~\ref{app:mem_deph_compose}]:
\begin{align}
\langle F\rangle_{\rm uncorr}(\sigma)
&=
\frac23+\frac12\cos(2\mu)e^{-\sigma^2}
\nonumber\\
&\quad-\frac{1}{24}\cos(6\mu)e^{-3\sigma^2(1+2\rho_c)}
\nonumber\\
&\quad-\frac18\cos(2\mu)e^{-\sigma^2(3-2\rho_c)}.
\label{eq:app_mem_Funcorr_dephasing}
\end{align}

\subsubsection{Ideal SRL recovery: the residual-phase parameter}
\label{app:mem_epsilon}

Since the trained recovery does not perfectly remove the accumulated
phase from the first interval, it leaves a residual fraction
$\epsilon\in[0,1]$ of that interval's phase. The angle vector seen by the
final decoder is then
\begin{equation}
\boldsymbol{\Theta}_{\rm eff} = \epsilon\,\boldsymbol{\theta}^{(1)}+\boldsymbol{\theta}^{(2)}.
\label{eq:app_mem_Theta_eff}
\end{equation}
Since $\boldsymbol{\theta}^{(1)},\boldsymbol{\theta}^{(2)}$ are
independent, means add linearly and (co)variances add after quadratic
rescaling of the first term:
\begin{equation}
m = (1+\epsilon)\mu,
\qquad
v = (1+\epsilon^2)\sigma^2.
\label{eq:app_mem_epsilon_moments}
\end{equation}
Eqs.~\eqref{eq:app_mem_chi1}--\eqref{eq:app_mem_F_from_pL} apply
unchanged with the $m,v$ of Eq.~\eqref{eq:app_mem_epsilon_moments},
giving
\begin{align}
\langle F\rangle_{\rm ideal}(\sigma,\epsilon)
&=
\frac23+\frac12\cos\!\big((1+\epsilon)\mu\big)
e^{-\frac12(1+\epsilon^2)\sigma^2}
\nonumber\\
&\quad-\frac{1}{24}\cos\!\big(3(1+\epsilon)\mu\big)
e^{-\frac32(1+\epsilon^2)\sigma^2(1+2\rho_c)}
\nonumber\\
&\quad-\frac18\cos\!\big((1+\epsilon)\mu\big)
e^{-\frac12(1+\epsilon^2)\sigma^2(3-2\rho_c)}.
\label{eq:app_mem_Fideal_dephasing}
\end{align}
Setting $\epsilon=1$ recovers Eq.~\eqref{eq:app_mem_Funcorr_dephasing}
exactly, so a single formula interpolates continuously between
perfect and absent mid-storage recovery.

\paragraph{Extracting $\epsilon$.} Since $\langle F\rangle_{\rm
ideal}$ is the $p_{2q}\to0$ intercept of the measured data, $\epsilon$
is not a free parameter but a measured diagnostic of recovery
quality: for each $\sigma$ we solve Eq.~\eqref{eq:app_mem_Fideal_dephasing} for
$\epsilon\in[0,1]$ by bisection, since the function is monotonically
decreasing in $\epsilon$ and the root is therefore unique. The
extracted $\epsilon$ grows with $\sigma$, from $\approx0.03$ at
$\sigma=0.1$ to $\approx0.81$ at $\sigma=1.6$, quantifying the
expected degradation of a fixed trained recovery as the noise it must
undo increases.

\subsection{Full fidelity sweeps for the quantum-memory benchmark}
\label{app:memory_grids}

\begin{figure*}[tp]
    \centering
    \includegraphics[width=\textwidth]
        {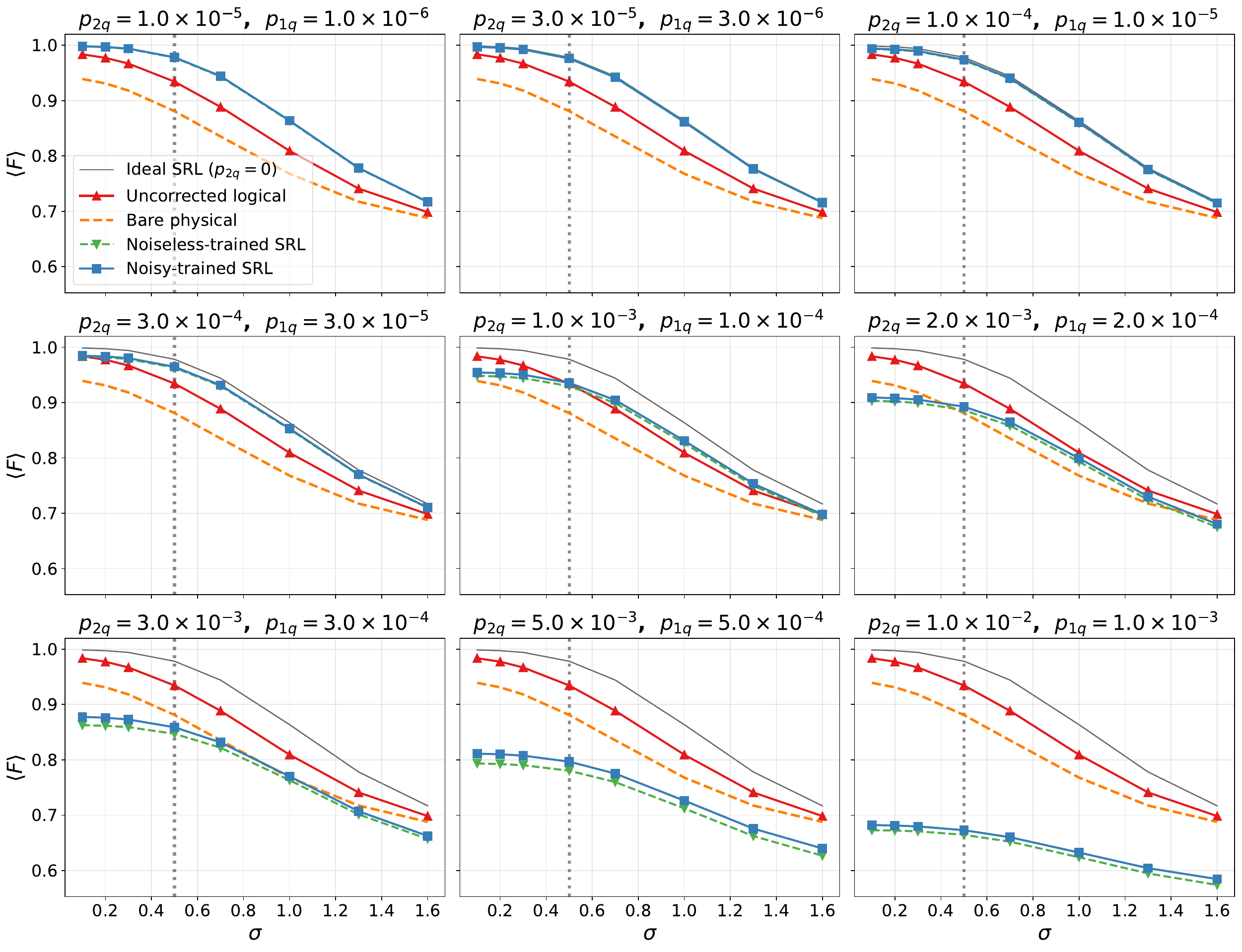}
    \caption{
    Quantum-memory performance of the three-qubit phase-flip
    code under correlated dephasing ($\rho_c=0.3$, $\mu=0.3$).
    Each panel corresponds to one internal two-qubit gate error
    rate $p_{2q}$ and shows $\langle F\rangle$ as a function
    of the external dephasing strength $\sigma$. The curves
    compare the bare physical qubit, the uncorrected encoded
    logical qubit, the ideal SRL recovery, and the noise-free-
    trained and noise-aware-trained SRL recoveries executed
    with internal gate noise. The dotted vertical line marks
    the external noise strength used for training.
    }
    \label{fig:memory_phaseflip_grid}
\end{figure*}

\begin{figure*}[tp]
    \centering
    \includegraphics[width=\textwidth]
        {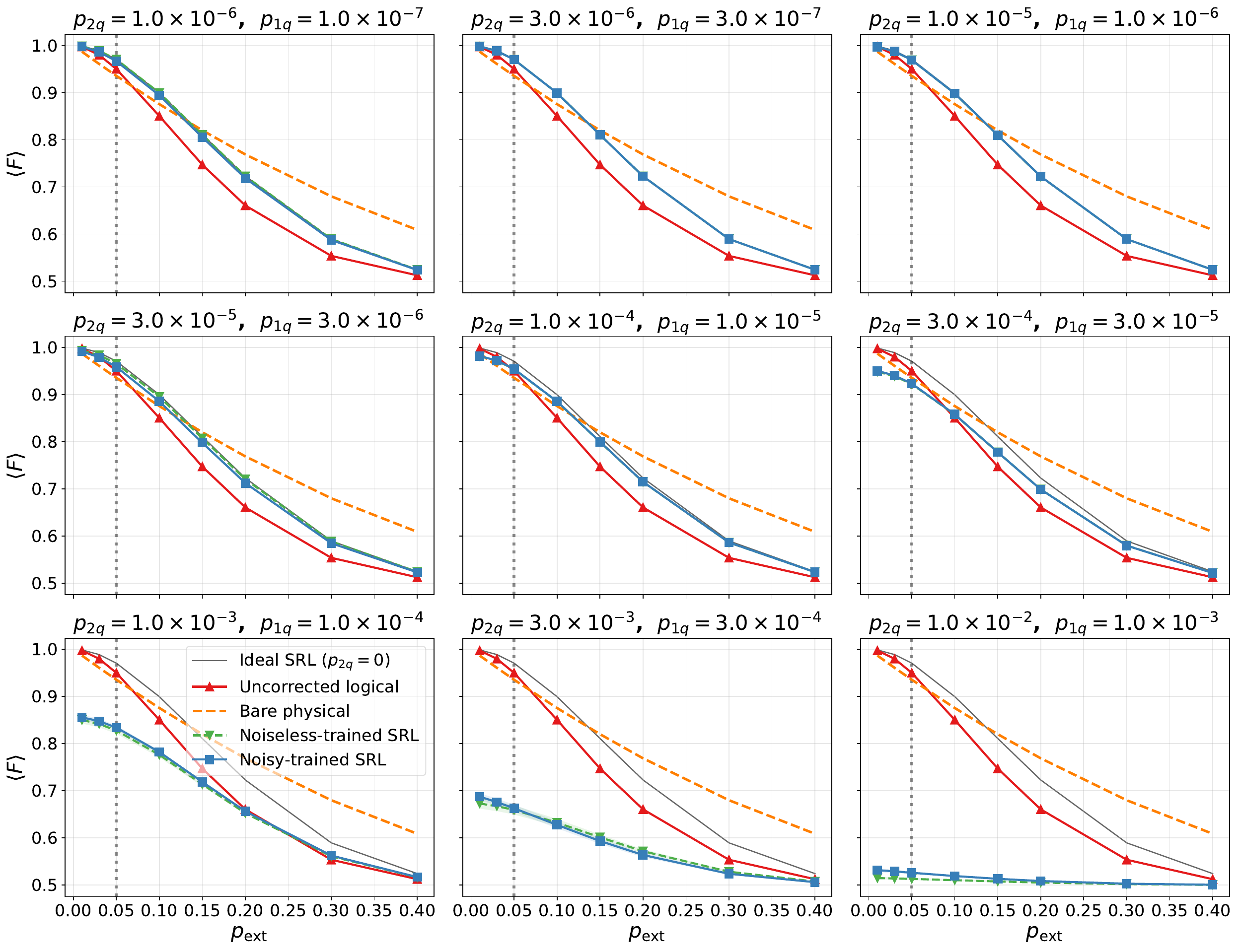}
    \caption{
    Quantum-memory performance of the five-qubit perfect
    code under independent depolarizing noise. Each panel
    corresponds to one internal two-qubit gate error rate
    $p_{2q}$ and shows $\langle F\rangle$ as a function of
    the external error probability $p_{\rm ext}$. The curves
    compare the bare physical qubit, the uncorrected encoded
    logical qubit, the ideal SRL recovery, and the noise-free-
    trained and noise-aware-trained SRL recoveries executed
    with internal gate noise. The dotted vertical line marks
    the external noise strength used for training.
    }
    \label{fig:memory_perfect_grid}
\end{figure*}

\begin{figure*}[tp]
    \centering
    \includegraphics[width=\textwidth]
        {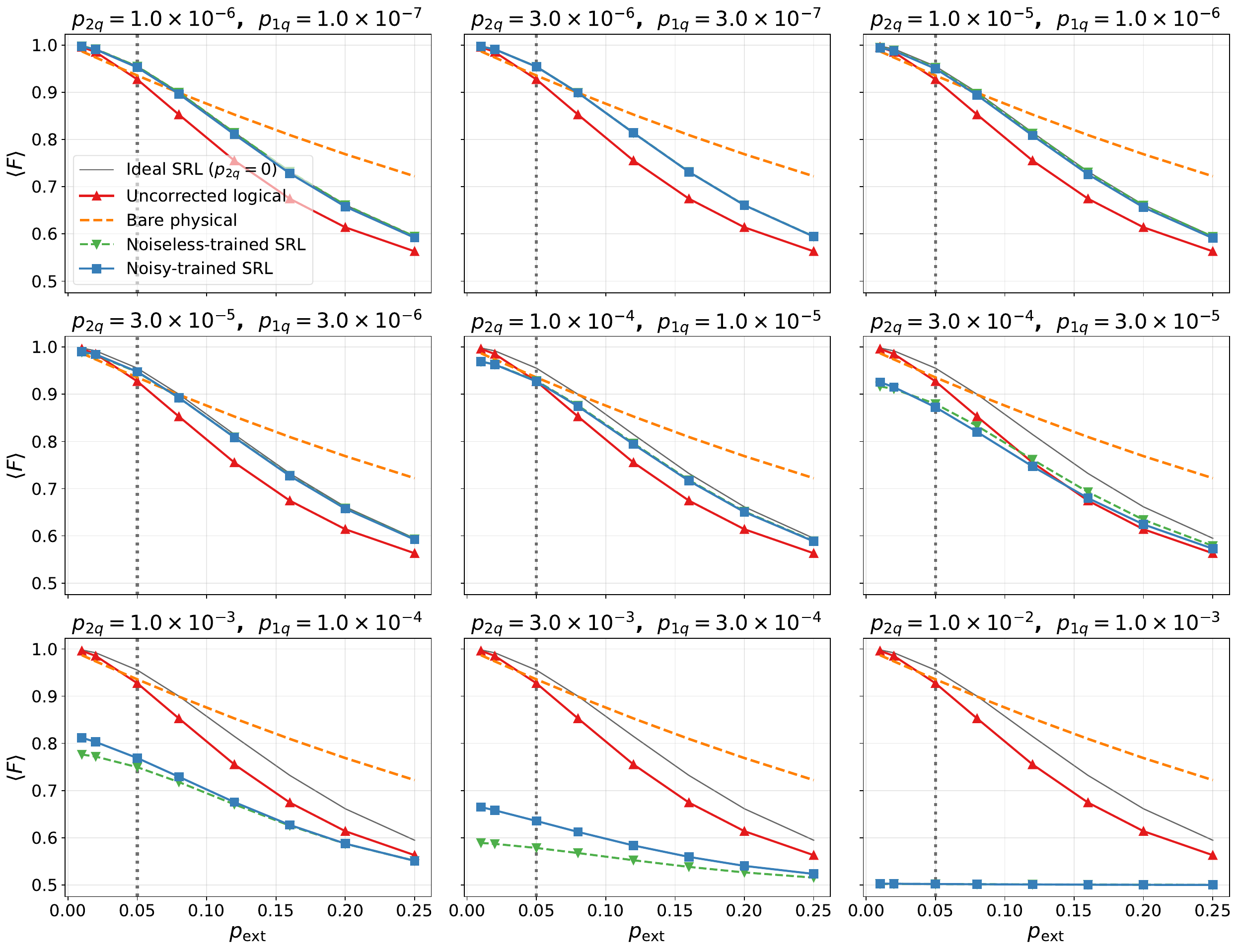}
    \caption{
    Quantum-memory performance of the seven-qubit Steane
    code under independent depolarizing noise. Each panel
    corresponds to one internal two-qubit gate error rate
    $p_{2q}$ and shows $\langle F\rangle$ as a function of
    the external error probability $p_{\rm ext}$. The curves
    compare the bare physical qubit, the uncorrected encoded
    logical qubit, the ideal SRL recovery, and the noise-free-
    trained and noise-aware-trained SRL recoveries executed
    with internal gate noise. The dotted vertical line marks
    the external noise strength used for training.
    }
    \label{fig:memory_steane_grid}
\end{figure*}

Figures~\ref{fig:memory_phaseflip_grid},
\ref{fig:memory_perfect_grid}, and
\ref{fig:memory_steane_grid} show the full fidelity sweeps
underlying the quantum-memory phase diagrams in Sec.~\ref{sec:memory}.
For each code, the mean fidelities are plotted
against the external noise strength for different internal
two-qubit gate error rates $p_{2q}$. The curves compare the
bare physical qubit, the uncorrected encoded logical qubit,
the ideal SRL recovery, and the noise-free-trained and
noise-aware-trained SRL recoveries. The dotted vertical
lines indicate the external noise strengths used for training.

The full sweeps complement the phase diagrams by presenting
the mean fidelity values and the comparison between
noise-free and noise-aware training. Across all three
benchmarks, the noise-aware-trained recovery generally
performs similarly to the noise-free-trained recovery
within the useful operating region. The figures also illustrate
how the advantage of SRL progressively diminishes as the
internal gate error rate increases.

\clearpage
\section{Hardware training cost and channel characterization}
\label{app:hw}

This appendix supports Sec.~\ref{sec:hw_demo}: it estimates the resource
cost of on-device parameter-shift training and explains why it was not
attempted, derives the idle-time channel model and matched-padding
protocol timing, details the extraction of $\gamma_{\rm hw}$,
$\sigma_{\rm eq}$, $\sigma_{\rm deph}$, and $\mu_{\rm hw}$ from a
bare-qubit probe, and gives the global fit that converts those per-point
estimates into the continuous channel used for classical training.

\subsection{Infeasibility of on-device parameter-shift training}
\label{app:hw_cost}

\subsubsection{Parameter count}

With $n$ code qubits, one ancilla, and $L$ entangling layers, the
ansatz of Fig.~\ref{fig:qae_encoder_unitary} contains three trainable angles per controlled-$U$ block, with
$U=R_xR_yR_z$, and two rotations per qubit per single-qubit layer.
The numbers of controlled-rotation and single-qubit-rotation
parameters, prior to hardware decomposition, are therefore
\begin{equation}
P_{\rm C}(L)=3L\,n(n+1),
\qquad
P_{\rm R}(L)=2(n+1)(L+1),
\end{equation}
giving
\begin{equation}
P(L)=P_{\rm C}(L)+P_{\rm R}(L)
=3L\,n(n+1)+2(n+1)(L+1).
\label{eq:app_hw_paramcount}
\end{equation}
For the
three-qubit phase-flip code, this gives $P(1)=52$, comprising
$P_{\rm C}=36$ and $P_{\rm R}=16$, and $P(2)=96$, comprising
$P_{\rm C}=72$ and $P_{\rm R}=24$.

\subsubsection{Circuits per optimizer step}

We count the circuit evaluations required for occurrence-wise
parameter-shift gradients. Each single-qubit rotation requires two
shifted evaluations. Each controlled rotation has generator
eigenvalues $0$ and $\pm 1/2$, giving two distinct positive
frequencies; we therefore use a four-term generalized
parameter-shift rule for each controlled-rotation
occurrence~\cite{Wierichs2022}. We also include one unshifted
evaluation per epoch for loss monitoring.

Every evaluation is repeated for all training states ($S$) and
measurement bases ($B$), giving
\begin{equation}
N_{\rm circ}^{\rm epoch}
=
S\,B\left[\kappa(4P_{\rm C}+2P_{\rm R})+1\right],
\label{eq:app_hw_circperepoch}
\end{equation}
where $\kappa$ is the number of occurrences of each logical
parameter in the full circuit.

Optimization is performed on the logical parameter vector prior to
hardware decomposition. To obtain the derivative with respect to a
shared parameter, its gate occurrences are shifted separately and
their derivative contributions are summed. For each shifted
evaluation, the modified logical gate angles are converted to
physical ABC-decomposed rotation angles, and the resulting circuit
is executed. The ABC decomposition changes the depth and duration
of that circuit but does not introduce additional independent
optimization parameters or change the logical-level shift count.

Since the protocol uses the same parameter vector in the encoder
$V$ and decoder $V^\dagger$, each parameter occurs at two gate
locations, so $\kappa=2$. Consequently, a controlled-rotation
parameter requires eight shifted evaluations across its two
occurrences, whereas a single-qubit-rotation parameter requires four.

We use $B=3$, matching the fixed, code-size-independent measurement
schedule of the spectral loss (Sec.~\ref{sec:spectral_loss}). To
obtain a conservative estimate of the resource cost, we use $S=6$
training states here, rather than the $S=100$ used for every
classical training run in this work. Using the full training set
would multiply every estimate below by $100/6\approx16.7$.
The circuit counts for the full training schedule, computed from
Eq.~\eqref{eq:app_hw_circperepoch}, are listed in
Table~\ref{tab:app_hw_schedule}.

\begin{table}[htbp]
\centering
\small
\setlength{\tabcolsep}{4pt}
\begin{tabular}{lccr}
\hline
stage & epochs & circ./epoch & circuits \\
\hline
$L{=}1$ multi-start & 240 & 6\,354  & 1\,524\,960 \\
$L{=}1$ main        & 180 & 6\,354  & 1\,143\,720 \\
$L{=}2$ warm + main & 200 & 12\,114 & 2\,422\,800 \\
\hline
total & 620 & -- & 5\,091\,480 \\
\hline
\end{tabular}
\caption{Occurrence-wise parameter-shift training schedule for
$n=3$, using $S=6$, $B=3$, and $\kappa=2$. Controlled rotations
use four shifted evaluations per occurrence, while single-qubit
rotations use two. The $L=1$ multi-start stage comprises $12$ runs
of $20$ epochs each. The schedule contains 620 strictly sequential
Adam updates and a total of $5\,091\,480$ circuit executions.}
\label{tab:app_hw_schedule}
\end{table}

\subsubsection{QPU time}

The wall-clock cost per shot is
\begin{equation}
t_{\rm shot}
=
t_{\rm prep}+(\tau/2)+t_{\rm circ}+t_{\rm meas}+t_{\rm rep},
\label{eq:app_hw_tshot}
\end{equation}
where each term is either a directly measured hardware quantity or
a user-chosen, device-permitted parameter. The state-preparation
duration $t_{\rm prep}=0.272\,\mu$s and measurement duration
$t_{\rm meas}=2.180\,\mu$s are obtained from the calibrated gate
durations reported by the backend; $t_{\rm circ}=21.876\,\mu$s is
the measured native duration of the QAE recovery channel itself,
which is also the matched pad $\Delta$ of
Appendix~\ref{app:hw_idle}; $\tau/2$ is the programmed idle interval
used to generate the noisy training state; and $t_{\rm rep}$ is
the repetition delay between shots. The allowed range is
$t_{\rm rep}\in[0,2000]\,\mu$s on this backend, and we use
$t_{\rm rep}=100\,\mu$s throughout this work. At
$\tau/2=12\,\mu$s -- the midpoint of the hardware sweep of
Sec.~\ref{sec:hw_results} -- this gives
\begin{equation}
t_{\rm shot}
=
0.272+12+21.876+2.180+100
=
136.328\,\mu\text{s}.
\label{eq:app_hw_tshot_value}
\end{equation}

Using this per-shot timing model, the total QPU time for
$N_{\rm shots}$ shots per circuit and the full training schedule of
Table~\ref{tab:app_hw_schedule} is
\begin{equation}
T_{\rm QPU}(\tau/2)
=
N_{\rm circ}\times N_{\rm shots}\times t_{\rm shot}(\tau/2).
\label{eq:app_hw_TQPU}
\end{equation}

\begin{table}[h]
\centering
\small
\setlength{\tabcolsep}{4pt}
\begin{tabular}{lc}
\hline
shots & $T_{\rm QPU}$ \\
\hline
1\,024 & 197\,h \\
2\,048 & 395\,h \\
4\,096 & 790\,h \\
\hline
\end{tabular}
\caption{Estimated total QPU time for full occurrence-wise
parameter-shift training at $\kappa=2$, using
$t_{\rm shot}=136.328\,\mu$s
[$\tau/2=12\,\mu$s, Eq.~\eqref{eq:app_hw_tshot_value}] and
$N_{\rm circ}=5\,091\,480$. Times are rounded to the nearest hour.
Every component of the per-shot timing model is a directly measured
hardware duration or an explicitly stated choice. Job submission,
queuing, and compilation overhead are not included and would add
further cost beyond what is shown.}
\label{tab:app_hw_qputime}
\end{table}

Shot noise affects the precision achievable at each resource level.
An individual Pauli expectation value estimated from $N=1024$
shots has a standard error of at most
$N^{-1/2}\approx0.03$. For the shot budgets considered here, the estimated resource
requirement is therefore
\begin{equation}
N_{\rm circ}\approx5.09\times10^6,
\qquad
T_{\rm QPU}\approx197\text{--}790\ {\rm h},
\label{eq:app_hw_costsummary}
\end{equation}
distributed over 620 strictly sequential optimizer updates.
This corresponds to roughly 8--33 days of uninterrupted device
time, before compilation, queuing, and job submission overhead.
With a typical session limit of a few hours, training would require
many successive sessions and is not feasible on the timescale or
within the resource budget of this work. This is why
Sec.~\ref{sec:hw_training} instead trains classically from a
characterized noise model and deploys the resulting fixed parameters.

\subsection{Idle-time channel model and matched padding}
\label{app:hw_idle}

Each storage interval in the quantum-memory protocol is implemented as
a programmed hardware delay: the device is simply left idle, with no
control pulse applied and no noise deliberately injected. The two
noise mechanisms treated throughout the hardware benchmark instead
arise from the device's own physics during that delay. Qubit $j$'s instantaneous detuning $\delta\omega_j(t')$, defined as the
deviation of its transition frequency from the reference frequency,
fluctuates, so it accumulates a random phase~\cite{Krantz2019Superconducting}
\begin{equation}
\theta_j=\int_0^{t}\delta\omega_j(t')\,{\rm d}t',
\label{eq:app_hw_phase}
\end{equation}
and the interval implements $\bigotimes_jR_z(\theta_j)$ with a random
angle vector. Treating $\boldsymbol\theta$ as jointly Gaussian with
common mean $\mu$, variance $\sigma^2$, and inter-qubit correlation
$\rho_c$ reproduces the correlated Gaussian dephasing model of
Sec.~\ref{sec:coherent}, by the central limit theorem over the many
fluctuators contributing to $\delta\omega_j$.

The same interval also produces energy relaxation -- population decay
toward the ground state, i.e.\ exactly the amplitude-damping channel
of Sec.~\ref{sec:ampdamp} at some rate $\gamma$. This process is
neither unital nor of Pauli type and cannot be absorbed into a
dephasing width. Both processes act during the same physical interval
and must therefore be separated after the fact from the bare-qubit
probe of Appendix~\ref{app:hw_extraction}. The stored qubit is exposed to two statistically independent idle
intervals with a shared mid-storage block between them. Because the
QAE channel and standard-QEC block have different native durations,
and the bare and uncorrected protocols have no native mid-storage
operation, the shared block is implemented differently across the
four protocols, though all occupy the same total duration. For SRL,
the block is the recovery circuit itself. For standard QEC, it is
the syndrome-extraction-and-correction circuit, padded with an
additional delay to match the longer QAE duration. For the bare and
uncorrected protocols, the entire block is a delay $\Delta$ of the
same duration. With a programmed delay $\tau/2$
per interval, the true total idle per shot is
\begin{equation}
T=\tau+\Delta,
\qquad
t_{\rm eff}=\tfrac12T=\frac\tau2+\frac\Delta2,
\label{eq:app_hw_ttrue}
\end{equation}
where $t_{\rm eff}$ is the effective idle attributable to one interval,
and $\Delta$ is the duration of the shared mid-storage block. For the
deployment reported here $\Delta=21.876\,\mu$s, set by the QAE channel as the longer of the two native blocks,
so $\Delta/2=10.938\,\mu$s. The first sweep point ($\tau=0$) is
therefore not idle-free: the register still dephases and relaxes for
$\Delta$.

Standard calibration yields $T_1$ and $T_2$ (with $T_2$ already
incorporating $T_1$ through $1/T_2 = 1/(2T_1) + 1/T_\varphi$), allowing
a direct per-interval prediction from the noise mechanisms above
\cite{Krantz2019Superconducting}:
\begin{equation}
\sigma_{\rm model}(t)=\sqrt{2t/T_\varphi},
\qquad
\gamma_{\rm model}(t)=1-e^{-t/T_1},
\label{eq:app_hw_calibmodel}
\end{equation}
evaluated at $t=t_{\rm eff}$. This calibration-based estimate requires no per-operating-point
measurement, but it presupposes that idle-time dephasing follows a
simple $T_\varphi$-limited model, and relies on backend-reported
$T_1$, $T_2$ values that are updated only periodically and need not
reflect the noise actually present during a given deployment session.
The direct extraction of Appendix~\ref{app:hw_extraction}, obtained
from a dedicated bare-qubit probe makes neither assumption and is used for
training throughout this work.

\subsection{Extracting $\gamma_{\rm hw}$, $\sigma_{\rm eq}$,
$\sigma_{\rm deph}$, and $\mu_{\rm hw}$ from a bare-qubit probe}
\label{app:hw_extraction}

Each code qubit is probed independently using the input states
$|0\rangle$, $|1\rangle$, $|+\rangle$, and $|{+}i\rangle$. The probe
follows the same two-interval, matched-padded schedule as the benchmark,
but without an intermediate recovery operation. The extracted
quantities therefore describe the channel at $t_{\rm eff}$ of
Eq.~\eqref{eq:app_hw_ttrue}.

Readout-assignment errors are corrected before expectation values are
calculated. In addition, remaining
SPAM contributions are removed using
an idle-free, pad-free reference circuit for each qubit, as described
below.

\paragraph{Longitudinal decay and $\gamma_{\rm hw}$.}
To measure the amplitude-damping rate $\gamma$ directly from
hardware, we track how the expectation value of $Z$ changes after the
qubit idles through the storage protocol. As discussed previously,
amplitude damping is non-unital and drives every state toward the
ground state $|0\rangle$ rather than toward the center. This asymmetry
is visible directly in the amplitude-damping PTM of
Eq.~\eqref{eq:ad-ptm}: its $Z$ row gives
$\langle Z\rangle_{\rm out}
=(1-\gamma)\langle Z\rangle_{\rm in}+\gamma$---a rescaling by
$(1-\gamma)$ plus an additive shift of $+\gamma$ toward
$\langle Z\rangle=+1$. Composing this map with itself once for each of
the protocol's two idling intervals,
\begin{align}
z_2
&=(1-\gamma)\big[(1-\gamma)z_0+\gamma\big]+\gamma
\nonumber\\
&=(1-\gamma)^2z_0+\big[1-(1-\gamma)^2\big],
\label{eq:app_hw_AD_two_intervals}
\end{align}
shows that after both intervals, the relation between the initial
value $z_0\equiv\langle Z\rangle_{\rm init}$ and the final value
$z_2\equiv\langle Z\rangle_{\rm final}$ still has the same affine
form, now with rescaling factor $(1-\gamma)^2$. Therefore, the
quantum-memory channel can be modeled in the general form
\begin{equation}
z_{\rm final}=L_z z_{\rm init}+O_z.
\label{eq:app_hw_affine}
\end{equation}
Eq.~\eqref{eq:app_hw_AD_two_intervals} identifies the theoretical
value of the slope as $L_z=(1-\gamma)^2$.

Because Eq.~\eqref{eq:app_hw_affine} has two unknown quantities, $L_z$
and $O_z$, two measurements are sufficient to determine them. We
prepare the qubit in $|0\rangle$, for which $z_{\rm init}=+1$, and in
$|1\rangle$, for which $z_{\rm init}=-1$, and record the corresponding
final expectation values $Z_+$ and $Z_-$. Substitution into
Eq.~\eqref{eq:app_hw_affine} gives
\begin{equation}
Z_+=L_z+O_z,
\qquad
Z_-=-L_z+O_z,
\end{equation}
and hence
\begin{equation}
L_z=\frac{Z_+-Z_-}{2},
\qquad
O_z=\frac{Z_++Z_-}{2}.
\label{eq:app_hw_Lz}
\end{equation}

The measured $L_z$ still contains SPAM errors. For
each qubit $j$, we therefore divide it by the slope
$L_z^{{\rm ref},(j)}$ obtained from the corresponding idle-free,
pad-free reference:
\begin{equation}
\ell_z^{(j)}
\equiv
\frac{L_z^{(j)}}{L_z^{{\rm ref},(j)}}.
\label{eq:app_hw_ellz}
\end{equation}
This ratio isolates the decay accumulated during the padded idle. We
then average the normalized factors over the three code qubits,
\begin{equation}
\ell_z=\frac{1}{3}\sum_{j=1}^{3}\ell_z^{(j)}.
\label{eq:app_hw_ellz_average}
\end{equation}
Identifying this qubit-averaged factor with $(1-\gamma)^2$ gives
\begin{equation}
\gamma_{\rm hw}=1-\sqrt{\ell_z}.
\label{eq:app_hw_gamma}
\end{equation}
Thus, the nonlinear inversion is applied to the averaged decay factor,
rather than separately to each qubit.

\paragraph{Transverse decay and the coherent bias.}
The transverse
($X$--$Y$) plane is affected by both noise mechanisms of
Appendix~\ref{app:hw_idle}, and their respective PTMs show that they
enter differently. For correlated dephasing, only Pauli strings
containing $X$ or $Y$ are affected---$I$ and $Z$ are invariant---and
the single-qubit transverse action is
[Eq.~\eqref{eq:single_qubit_dephasing_action}]
\begin{align}
\mathcal{E}_Z(X)
&=e^{-\sigma^2/2}\left(\cos\mu\,X+\sin\mu\,Y\right),
\nonumber\\
\mathcal{E}_Z(Y)
&=e^{-\sigma^2/2}\left(-\sin\mu\,X+\cos\mu\,Y\right).
\end{align}
Thus, one interval of dephasing contracts the transverse magnitude by
$e^{-\sigma^2/2}$ and rotates it by the coherent angle $\mu$.
Amplitude damping, by contrast, contracts both transverse components
by $\sqrt{1-\gamma}$ without rotating them [Eq.~\eqref{eq:ad-ptm}]. Composing the two channels therefore gives a
per-interval transverse magnitude $\sqrt{1-\gamma}\,e^{-\sigma^2/2}$
and rotation angle $\mu$. Over the two storage intervals, the
magnitudes multiply and the angles add, so the model predicts a total
transverse magnitude and rotation of
\begin{equation}
\lambda_\perp=(1-\gamma)e^{-\sigma^2},
\qquad
\omega=2\mu.
\label{eq:app_hw_lambda_model}
\end{equation}

To measure the transverse magnitude and rotation, we prepare
$|+\rangle$, with $(r_x,r_y)=(1,0)$, and measure
$(c_x,c_y)$ after the two intervals. We separately prepare
$|{+}i\rangle$, with $(r_x,r_y)=(0,1)$, and measure $(d_x,d_y)$. Both
measurements still include SPAM contributions at this stage. Modeling
the combined, SPAM-contaminated idle as an isotropic contraction by
$\Lambda_\perp$ and a rotation by $\Omega$ gives
\begin{align}
(c_x,c_y)&=\Lambda_\perp(\cos\Omega,\sin\Omega),
\nonumber\\
(d_x,d_y)&=\Lambda_\perp(-\sin\Omega,\cos\Omega).
\label{eq:app_hw_bloch}
\end{align}
We define
\begin{equation}
{\rm co}=\frac{c_x+d_y}{2},
\qquad
{\rm si}=\frac{c_y-d_x}{2},
\end{equation}
so that ${\rm co}=\Lambda_\perp\cos\Omega$ and
${\rm si}=\Lambda_\perp\sin\Omega$. The raw transverse amplitude and
rotation angle extracted from the data are therefore
\begin{equation}
\Lambda_\perp=\sqrt{{\rm co}^2+{\rm si}^2},
\qquad
\Omega={\rm atan2}({\rm si},{\rm co}).
\label{eq:app_hw_Aperp}
\end{equation}

For each qubit, the raw amplitude is normalized by the corresponding
idle-free, pad-free reference:
\begin{equation}
\lambda_\perp^{(j)}
\equiv
\frac{\Lambda_\perp^{(j)}}{\Lambda_\perp^{{\rm ref},(j)}}.
\label{eq:app_hw_lambda_perp}
\end{equation}
The reference phase is likewise subtracted from the measured angle to obtain $\omega^{(j)}$.
We then average the normalized decay factors and corrected rotation
angles over the three code qubits:
\begin{equation}
\lambda_\perp
=\frac{1}{3}\sum_{j=1}^{3}\lambda_\perp^{(j)},
\qquad
\omega
=\frac{1}{3}\sum_{j=1}^{3}\omega^{(j)}.
\label{eq:app_hw_transverse_average}
\end{equation}
Since the total angle accumulated
over the two intervals is $\omega=2\mu$, the per-interval coherent
bias is
\begin{equation}
\mu_{\rm hw}=\frac{\omega}{2}.
\label{eq:app_hw_mu}
\end{equation}

\paragraph{Equivalent width $\sigma_{\rm eq}$.}
A per-interval random
$Z$ rotation with variance $\sigma^2$ damps coherence by
$e^{-\sigma^2/2}$; over two intervals, the variances add, giving a
total factor $e^{-\sigma^2}$. If the entire qubit-averaged transverse
decay $\lambda_\perp$ is attributed to dephasing alone, the
corresponding equivalent width is
\begin{equation}
\sigma_{\rm eq}=\sqrt{-\ln\lambda_\perp},
\label{eq:app_hw_sigeq}
\end{equation}
defined only for $0<\lambda_\perp\leq1$. Since amplitude damping also
shrinks transverse coherence, $\sigma_{\rm eq}$ overestimates the pure
dephasing width whenever $\gamma_{\rm hw}>0$.

\paragraph{Pure dephasing $\sigma_{\rm deph}$.}
Accounting for both mechanisms, the qubit-averaged transverse decay
factorizes as
\begin{equation}
\lambda_\perp
=e^{-\sigma_{\rm deph}^2}\sqrt{\ell_z},
\label{eq:app_hw_factorize}
\end{equation}
where $e^{-\sigma_{\rm deph}^2}$ is the two-interval decay from pure
dephasing, and the second factor is the two-interval amplitude-damping
contribution $(1-\gamma)$ identified in
Eq.~\eqref{eq:app_hw_lambda_model}, which by Eq.~\eqref{eq:app_hw_gamma}
is exactly $\sqrt{\ell_z}$. Solving for the dephasing-only contribution
gives
\begin{equation}
\sigma_{\rm deph}
=\sqrt{-\ln\!\left(\lambda_\perp/\sqrt{\ell_z}\right)}.
\label{eq:app_hw_sigdeph}
\end{equation}

The extracted width satisfies
$\sigma_{\rm deph}\leq\sigma_{\rm eq}$ whenever
$\gamma_{\rm hw}>0$. If the argument of the logarithm exceeds one, the
measured transverse decay is weaker than the contribution inferred from
amplitude damping alone, and no real solution exists. This occurs at
$t_{\rm eff}=16.94\,\mu\mathrm{s}$ in
Table~\ref{tab:hw_calib}, where $\lambda_\perp=0.964$ exceeds
$\sqrt{\ell_z}=0.937$.

\subsection{Global fit and the channel used for training}
\label{app:hw_fit}

\begin{table*}[t]
\centering
\caption{Hardware channel characterization and the resulting training
parameters, from a single representative calibration session. Left:
quantities extracted from the bare-qubit probe of
Appendix~\ref{app:hw_extraction}, pooled over the three code qubits at
the level of the normalized decay ratios, and quoted at the effective
idle $t_{\rm eff}=\tau/2+\Delta/2$ of Eq.~\eqref{eq:hw_teff} with
$\Delta/2=10.938\,\mu$s, which includes the matched pad of the
mid-storage block. $\sigma_{\rm deph}$ at $t_{\rm eff}=16.94\,\mu$s has
no real solution, and that point is excluded from the dephasing fit
only. Right: the global model of Eq.~\eqref{eq:app_hw_fitvalues},
fitted against $t_{\rm eff}$ and evaluated at the programmed storage
time $\tau/2$; these are the channel parameters used for multi-point
training, together with the fixed $\rho_c=0.05$. Rows pair the same
sweep point but different time arguments and are not expected to
coincide. All widths and biases in radians.}
\label{tab:hw_calib}
\begin{ruledtabular}
\begin{tabular}{ccccccccc}
\multicolumn{5}{c}{measured at effective idle $t_{\rm eff}$}
 & \multicolumn{4}{c}{fitted model evaluated at protocol time $\tau/2$} \\
\cline{1-5}\cline{6-9}
$t_{\rm eff}$ ($\mu$s) & $\sigma_{\rm eq}$ & $\sigma_{\rm deph}$
 & $\gamma_{\rm hw}$ & $\mu_{\rm hw}$
 & $\tau/2$ ($\mu$s) & $\sigma_{\rm deph}$ & $\gamma$ & $\mu$ \\
\hline
10.938 & 0.235 & 0.109 & 0.042 & $-0.212$ & 0  & 0.000 & 0.0000 & $+0.125$ \\
12.938 & 0.381 & 0.301 & 0.054 & $-0.441$ & 2  & 0.062 & 0.0081 & $+0.035$ \\
14.938 & 0.471 & 0.389 & 0.068 & $-0.500$ & 4  & 0.111 & 0.0161 & $-0.055$ \\
16.938 & 0.190 & ---   & 0.063 & $-0.789$ & 6  & 0.159 & 0.0241 & $-0.145$ \\
18.938 & 0.608 & 0.544 & 0.071 & $-0.760$ & 8  & 0.208 & 0.0320 & $-0.235$ \\
22.938 & 0.704 & 0.645 & 0.076 & $-1.178$ & 12 & 0.305 & 0.0476 & $-0.416$ \\
26.938 & 0.646 & 0.556 & 0.103 & $-0.917$ & 16 & 0.401 & 0.0629 & $-0.596$ \\
34.938 & 0.956 & 0.873 & 0.140 & $-1.390$ & 24 & 0.594 & 0.0929 & $-0.956$ \\
\end{tabular}
\end{ruledtabular}
\end{table*}

The noise channel parameters are extracted independently at each
measured duration. To obtain a continuous channel for training, we
fit the complete sweep as a function of the physical duration
$t_{\rm eff}$. Table~\ref{tab:hw_calib} lists the extracted values
from one representative session and the fitted parameters used for
training.

The fit functions reflect the expected time dependence of the relevant
noise processes. A constant residual detuning results in a phase that evolves linearly in time, while $\mu_0$ accounts for a constant phase offset. Energy relaxation manifests as an exponential decay in the survival probability. For Gaussian dephasing, broadband noise contributes a term linear in $t$ to the phase variance, while quasi-static detuning fluctuations introduce a term proportional to $t^2$~\cite{Ithier2005,Paladino2014}. We therefore adopt the following model:
\begin{equation}
\begin{aligned}
\mu(t)
  &=\mu_1t+\mu_0,\\
\gamma(t)
  &=1-\exp\left(-\frac{t}{T_1}\right),\\
\sigma_{\rm deph}(t)
  &=\sqrt{at+bt^2}.
\end{aligned}
\label{eq:app_hw_fitforms}
\end{equation}

All eight measurements are included in the fits of $\mu$ and $\gamma$.
At $t_{\rm eff}=16.94\,\mu\mathrm{s}$, the measured decay factors do
not give a real value of $\sigma_{\rm deph}$ under
Eq.~\eqref{eq:app_hw_sigdeph}. This point is therefore excluded only
from the dephasing fit.

With $t$ expressed in $\mu\mathrm{s}$, the fitted functions are
\begin{equation}
\begin{aligned}
\mu(t)
  &=(-0.04508\,t+0.1253)\,\mathrm{rad},\\
\gamma(t)
  &=1-\exp\left(-\frac{t}{246.1}\right),\\
\sigma_{\rm deph}(t)
  &=\left(
    7.29\times10^{-4}\,t
    +5.83\times10^{-4}\,t^2
    \right)^{1/2}\mathrm{rad}.
\end{aligned}
\label{eq:app_hw_fitvalues}
\end{equation}
The standard deviations of the fit residuals are $0.140\,\mathrm{rad}$ for $\mu$, $0.0065$ for $\gamma$, and $0.085\,\mathrm{rad}$ for $\sigma_{\rm deph}$, quantifying the scatter around the fitted curves. The relaxation fit is comparatively
tight, whereas the phase and dephasing fits retain more scatter. In
addition, the training values at $\tau/2\leq8\,\mu\mathrm{s}$ lie below
the measured range and should therefore be interpreted as
model-dependent extrapolations.

The fits use $t=t_{\rm eff}$ because the probe's total duration is
matched to that of the benchmarked circuits (Sec.~\ref{sec:hw_training}),
so that the extracted channel reflects the same control-pulse
scheduling and cross-qubit timing environment as the deployed protocols. For
training, the same fitted functions are evaluated at $t=\tau/2$,
corresponding to the unpadded storage interval the QAE channel itself
is exposed to in the protocol. The measured and training values in
Table~\ref{tab:hw_calib} therefore use different time arguments. Together with the fixed value
$\rho_c=0.05$, these fitted parameters specify the channel used for
multi-point training.

\bibliographystyle{apsrev4-2}
\bibliography{references}

\end{document}